\documentclass[10pt,a4paper]{article}
\newcommand{\metatitle}{The uncomputability of Gaussian network capacity}
\newcommand{\papertitle}{\metatitle}
\usepackage[width=172mm,height=260mm,centering]{geometry}
\usepackage[T1]{fontenc}
\usepackage{lmodern,amsmath,amssymb,amsthm,mathtools,booktabs,microtype,titlesec,enumitem}
\usepackage{tikz}
\usetikzlibrary{arrows.meta,positioning,calc}
\usepackage[hidelinks,pdfauthor={Robin Wydaeghe},pdftitle={\metatitle}]{hyperref}
\usepackage{bookmark}
\pdftrailerid{}
\titleformat{\section}{\large\bfseries}{\thesection.}{.5em}{}
\titlespacing*{\section}{0pt}{11pt plus 2pt minus 2pt}{4pt}
\titleformat{\subsection}[block]{\normalsize\bfseries}{}{0pt}{}
\titlespacing*{\subsection}{0pt}{7pt}{3pt}
\setlist{itemsep=2pt,topsep=4pt}
\allowdisplaybreaks[2]
\newtheorem{theorem}{Theorem}
\newtheorem{lemma}[theorem]{Lemma}
\newtheorem{proposition}[theorem]{Proposition}
\newtheorem{corollary}[theorem]{Corollary}
\theoremstyle{definition}

\theoremstyle{remark}

\newcommand{\R}{\mathbb R}
\newcommand{\E}{\mathbb E}

\newcommand{\C}{\mathbb C}
\newcommand{\tr}{\operatorname{tr}}
\newcommand{\rank}{\operatorname{rank}}
\newcommand{\diag}{\operatorname{diag}}
\newcommand{\TC}{\operatorname{TC}}

\newcommand{\Cov}{\operatorname{Cov}}

\newcommand{\op}{\mathrm{op}}
\newcommand{\fro}{\mathrm{F}}
\newcommand{\ind}{\mathbf{1}}

\newcommand{\KL}{D}

\newcommand{\Span}{\operatorname{span}}

\newcommand{\arxiv}[1]{\href{https://arxiv.org/abs/#1}{arXiv:#1}}
\newcommand{\byline}{\begin{center}
{\LARGE\bfseries\papertitle\par}
\vspace{9pt}
{\large Robin Wydaeghe\par}
\vspace{4pt}
{\small Department of Information Technology, Ghent University--imec, Belgium\par
\href{mailto:robin.wydaeghe@ugent.be}{\texttt{robin.wydaeghe@ugent.be}}\par}
\end{center}}

\begin{document}
\byline
\begin{abstract}
\noindent
We construct a finite Gaussian relay network whose capacity is a
noncomputable real number. One source sends one message to one
destination. Each node has a single antenna. The gains are rational,
the relays are strictly causal and the noises are independent standard
white Gaussian processes. Computing the capacity of this fixed network
to arbitrary precision is Turing equivalent to solving the halting
problem. More generally, the capacities of finite acyclic networks in
this model with unit power at every transmitter are exactly the finite
limits of computable nondecreasing sequences of nonnegative rational
numbers. On the same graph we can obtain every positive such limit
by varying only the link gains, all positive and each with a finite
binary expansion. The sum capacities of scalar Gaussian interference
channels with rational gains and unit powers have exactly the same
range, including zero. One fixed number of users suffices.
Given a relay network with $N$ nodes, one algorithm
can estimate its capacity with a worst-case error of order $N$ bits
per use for unrestricted gains and of order $\log N$ for gains of
magnitude at most one. Both orders are optimal, even if we give the
algorithm an explicit formula for the cut-set bound.
\end{abstract}

\section{Introduction}

In 1936 Turing~\cite{Turing} defined what it means for a real number
to be computable. In 1948 Shannon~\cite[Theorem~17]{Shannon} calculated
the capacity of a channel with additive white Gaussian noise.
For a real Gaussian link with gain $g$, unit transmit power and
unit noise variance, the capacity in bits per use is
\[
                        C=\tfrac12\log_2(1+g^2).
\]
If $g$ is rational we can compute $C$ to any prescribed accuracy.
What happens if we add relays?

Give a programmer the complete description of one finite network,
including every rational gain. The programmer may use any property
of this particular network. The only input to the program is an integer
$m\ge1$. It must halt and return a rational number within $2^{-m}$ of
the capacity. We place no limit on its running time.

We construct a network for which this is impossible. A program can
print a sequence of lower bounds converging to its capacity. No
program can tell us, for every $m$, how far to go in the sequence
to guarantee an error of at most $2^{-m}$.

\subsection{Which numbers are capacities?}

With a rational gain, the capacity of the single link above can never
equal one bit per use. That would require $g=\pm\sqrt3$. With relays
we can obtain exactly one bit and, more generally, every positive
real number that a computer can approach from below.

Consider a finite directed acyclic network with one source, one
destination and one message. At each use a node observes a linear
combination of the current transmissions plus independent standard
Gaussian noise. The gains are rational. Each transmitter sends one
real number per use with average power at most one. A relay can transmit
and receive simultaneously, using only past observations to choose
its next symbol. We require the probability of error to tend to zero.

A real number is \emph{lower semicomputable} if it is the limit of a
computable nondecreasing sequence of rationals. A dyadic rational is
an integer divided by a power of two.

\begin{theorem}\label{thm:range}
The capacities of these networks are exactly the finite nonnegative
lower semicomputable real numbers. There is one finite directed
acyclic graph on which every positive such number occurs as the
capacity with strictly positive dyadic gains on every edge.
\end{theorem}

For zero we may set the gains across a cut to zero. This exception is
necessary. If there is a path of positive gains, we can transmit at
a positive rate by using the links of the path in turn.

For example, number the Turing machines starting at one and let $H$
be the set of indices of machines that halt on empty input. One
possible capacity in bits per use is
\begin{equation}\label{eq:halting}
                           \sum_{j\in H}4^{-j}.
\end{equation}
Its $j$th digit after the base-four point is one if machine $j$ halts
and zero otherwise. To approximate the sum from below, run the
machines in parallel and add each term when its machine stops.
Conversely, once we have found the first $j-1$ digits, subtract
their contribution. The remainder is at most $4^{-j}/3$ if
$j\notin H$ and at least $4^{-j}$ if $j\in H$. Thus sufficiently
accurate approximations to this one capacity decide the halting
problem. An oracle for $H$ can compute the capacity by summing
a finite initial segment.

\subsection{How accurate can an algorithm be?}

For one fixed network and one fixed tolerance a constant program
would suffice. It could simply print a rational number within that
tolerance of capacity. What error can we guarantee if a single
program must work for every network?

Cover and El Gamal~\cite{Cover} proved a converse for the channel
with one relay by cutting the network on either side of the relay.
For general Gaussian networks, Avestimehr, Diggavi and Tse~\cite{ADT}
obtained a gap to the cut-set bound that grows at most linearly
with the number of single-antenna nodes, independently of the gains.
For symmetric Gaussian diamond networks Niesen and Diggavi~\cite{ND}
obtained an additive gap of 1.8 bits per use, independently of both
the gains and the number of relays. In 2012 they asked whether one
could obtain approximations independent of network size for general
networks~\cite[Section~V]{ND}.

Courtade and \"Ozg\"ur~\cite{CO} and Wu and \"Ozg\"ur~\cite{WO}
showed how a linear gap can arise for the cut-set bound itself.
Could some other estimate be uniformly more accurate?
We give a negative answer to the computable additive version of
Niesen and Diggavi's question. An algorithm here must halt on every
finite rational network description in the specified class and return
a rational estimate of capacity.

\begin{theorem}\label{thm:gap}
Let $G(N)\ge1$ be any computable integer bound on the absolute gains
of networks with $N$ nodes, including the source and destination. Put
\[
              F(N)=\min\{N,\lceil\log_2(1+NG(N)^2)\rceil\}.
\]
An algorithm given the network can estimate its capacity to within
$O(F(N))$ bits per use. There is an absolute rational $a>0$ such that
no algorithm can guarantee error at most $aF(N)$ on all sufficiently
large networks. This holds even for acyclic networks of bounded depth
with nonnegative dyadic gains.
\end{theorem}

Without a gain bound the optimal order is $N$. With gains bounded by
one it is $\log N$, even if the gains must come from a suitable fixed
finite set. The assertion concerns one algorithm for all network sizes.
For a fixed size and a fixed finite set of gains there would be only
finitely many networks, so a table would suffice at any one accuracy.

In the networks used for the lower bound, we can give the algorithm
an explicit expression for the cut-set bound $S_2$ in bits per use.
Even under the promise that capacity equals $S_2$ or is at most
$S_2-3aF(N)$, it is undecidable which case holds. In particular,
an oracle returning rational approximations to $S_2$ with any
requested accuracy cannot improve the order of the error. We require
correctness for every valid sequence of answers. On these instances
we can compute such answers ourselves. The proof gives no sharp
numerical value of $a$.

The same set of numbers as in Theorem~\ref{thm:range} occurs as the
sum capacities of scalar Gaussian interference channels with rational
gains. Each sender has its own independent message and one intended
receiver. A single finite number of users suffices for the entire
range. Our constructions use many relays or many users. The
computability questions for the three-node relay channel and the
two-user scalar interference channel remain open.

\subsection{Earlier noncomputability results}
Ruling out a single algorithm for a family of channels leaves open
whether each individual capacity is computable. Elkouss and
P\'erez-Garc\'ia~\cite{ElkoussPG} proved that no algorithm can approximate
the capacity of every information-stable finite-state channel to within
one fifth of a bit per use. Their channels have six bits of memory.
Douglas and Mghirbi~\cite[Corollary~10.7]{DMPFA} used the same channel
construction to show that every lower semicomputable number in $[0,1]$
is the capacity in bits of a finite-state channel with rational
transition probabilities.

Even a single point-to-point Gaussian channel can have a noncomputable
capacity. For a band-limited channel with colored noise, Boche,
Grigorescu, Schaefer and Poor~\cite{Colored} constructed a computable
continuous noise power spectral density for which this holds at every
computable power above a threshold.

Recent results for discrete memoryless channels also illustrate the
distinction. Peng~\cite{Peng} ruled out a uniform approximation to
within one bit for the capacity of a channel with one relay and for
the sum capacity of a one-sided interference channel. In a discrete diamond network, the question of whether capacity
equals the sum of the two noiseless outgoing link rates is equivalent
to a membership test for the broadcast region of the first
hop~\cite[Theorem~5]{DiscreteRelay}.

A single deterministic two-user interference channel can have a
noncomputable sum capacity~\cite{FixedDiscreteIC}. Gray and Etz~\cite[Theorem~11.1]{GrayEtz}
realized every finite nonnegative lower semicomputable number as a sum
capacity by allowing two senders to address multicast groups of
variable size. The same range occurs for the classical capacity of
finite quantum channels with rational Choi matrices~\cite{QuantumRange}.

In our networks one source sends one classical message to one
destination. The relays can remember past observations. The physical
channel is memoryless, with white Gaussian noise and a fixed finite
number of rational gains.

\subsection{The proof}

We first consider several senders with independent messages, each
intended for a different receiver. They can avoid interference by
using orthogonal subspaces of a block of channel uses. The block
length is arbitrary. This makes it possible to use a theorem of
Ji, Natarajan, Vidick, Wright and Yuen~\cite{JNVWY} about projections
in finite but unbounded dimension. In the channels we construct, a
shortfall in the dimensions of the subspaces or a failure of
orthogonality entails a loss in rate, even for non-Gaussian inputs.

A common source can coordinate the signals in different branches.
We put a separate noisy link at the entrance to each branch. The
closer the joint information rate is to the sum of the link
capacities, the smaller the total correlation of their outputs per
use. We prove that a constant times this quantity bounds the gain
from coordination.

A common destination could also use all the observations together.
In the first construction two relays at the end of each branch send
to one receiver. One has the data sent into the branch. The other
has only the intended output of the interference channel. To approach the full
rate of their combined link they have to send almost the same word.
This lets us bound the rate in terms of what one receiver alone can
learn about its intended message.

For the approximation lower bound it suffices to separate two cases
by a gap in rate. We prove this result first. To prescribe a capacity
exactly we have to test arbitrarily long prefixes of a number while
keeping the network fixed. We can still increase the block length.
We use half the dimensions of a space for the first prefix, a quarter
for the next, and so on. In this way we can impose tests on longer
and longer prefixes with a fixed set of matrix equations. The fraction
of dimensions in a signal subspace can then approach a prescribed
limit. By choosing the gains we determine how this fraction enters
the capacity.

\subsection{Codes and units}

Write $X_{v,j}$ for the symbol sent by node $v$ at time $j$ and
$Y_{v,j}$ for its observation. With gain $g_{vu}$ from $u$ to $v$,
\[
              Y_{v,j}=\sum_u g_{vu}X_{u,j}+Z_{v,j}.
\]
The $Z_{v,j}$ are independent standard real Gaussians, independent
of the uniform message. Codes use deterministic measurable functions.
Some converses also allow independent private randomness.
The source encodes without feedback and the destination is silent. The symbol sent by a relay at time $j$ is a measurable
function of its observations through time $j-1$. The destination
estimates the message from its observations through time $n$.
The expected power constraint at each transmitter is
$\E\|X_v^n\|^2\le n$. We also consider the stronger constraint
$\|X_v^n\|^2\le n$ on every trajectory.

In the interference channel each sender encodes its own independent
uniform message without feedback and each receiver estimates the
corresponding message from its own observations. The probability of
any decoding error, averaged over messages and noises, must tend to
zero. A rate tuple is achievable if along a sequence of codes with
$n\to\infty$ the lower limit of $n^{-1}\log M_i$ is at least the
specified rate for each message alphabet of size $M_i$. We take
the supremum of the achievable rates for a single message and of
their sums for interference channels. From now on $\log$ denotes
the natural logarithm and rates are in nats per use unless we specify
bits. The range in Theorem~\ref{thm:range} is unchanged by conversion
between the two units. Both theorems hold under either power constraint.

\section{From finite codes to capacity}\label{sec:enumeration}

Even a code with a large error probability can give a useful lower
bound. We keep the decoder and use the whole code as a finite channel
from messages to estimates.

\begin{lemma}\label{lem:enumerate}
From the rational gains of a finite acyclic Gaussian relay network we
can compute a nondecreasing sequence of rational lower bounds converging
to its capacity. The same holds for the sum capacity of a scalar
Gaussian interference channel with any finite number of users.
In both models the expected power constraint and the energy bound
on every trajectory give the same capacity.
\end{lemma}

\begin{proof}
For a code of length $n$ write $U_i$ for the independent uniform
messages and $\widehat U_i$ for their estimates. There is only one
message in the relay case. We claim that the capacity in question is
the supremum over finite codes of
\begin{equation}\label{eq:enumeration-bound}
 \frac1n\sum_i I(U_i;\widehat U_i).
\end{equation}
One direction follows from Fano's inequality. For joint error $e$ and
message alphabets $\mathcal U_i$ we have
$I(U_i;\widehat U_i)\ge(1-e)\log|\mathcal U_i|-\log 2$.

For the other direction reset the code, including all relay memories,
after every $n$ uses. Take $B$ blocks, with $B$ divisible by all
alphabet sizes. Draw each outer codeword independently and uniformly
from the sequences in which each message symbol occurs equally often.
In the relay network the expected energy of each transmitter for
any such word is exactly $B$ times its mean energy per block. In the interference
channel the same holds since each sender uses only its own sequence.
Concatenation preserves a ceiling on every trajectory.

In the random ensemble the empirical law of the transmitted symbols
and their estimates converges in probability to the one-block law.
Indeed each position has this law, and two distinct positions sample
without replacement at each sender. Their joint law therefore tends to
the product law, so each empirical frequency has vanishing variance.
Receiver $i$ looks for a unique word with joint empirical law close to
that of $(U_i,\widehat U_i)$.
A wrong word is independent of the estimate sequence. Given this
sequence, the probability of joint empirical law $Q$ is at most
\[
 (B+1)^{|\mathcal U_i|}\exp\{-B I_Q(U_i;\widehat U_i)\}.
\]
Indeed the conditional multinomial count is at most
$\exp\{B H_Q(U_i\mid\widehat U_i)\}$ and the total count is at least
$\exp\{B H(U_i)\}/(B+1)^{|\mathcal U_i|}$.
There are only polynomially many joint empirical laws. Continuity and
a union bound give vanishing average joint error at rates per block
strictly below the positive mutual informations. Use a single word
for a zero rate. Some deterministic choice of the codebooks does at
least as well as the average.

The same construction converts a code with expected power constraints
into one with an energy bound on every trajectory. Append
$\lceil\delta B\rceil$ silent uses, with $\delta>0$. Silence each
transmitter before its total energy would exceed $nB+\lceil\delta B\rceil$.
In the original code, condition on a balanced outer word. In the relay network the blocks
corresponding to each fixed inner message are independent with the
same law and finite mean energy. Each group has the same size, so by
the weak law the total energy divided by $B$ converges in probability
to the mean energy of one inner block, at most $n$. This bound is
uniform over the order of the symbols. For interference transmitters
the total energy is already fixed by the counts. Couple the original
and modified codes with the same noises up to the first change.
The probability of any change tends to zero by a union bound.
Let $\delta$ decrease to zero after taking $B$ to infinity.

It now suffices to search for lower bounds under expected powers.
Enumerate rational source words and finite tables for relay actions
and decoding. The tables partition the available observations into
boxes with rational endpoints, allowing unbounded end intervals.
Relay outputs are rational and use only earlier observations.
Refine the tables to common intervals in each coordinate. Given the
messages and an interval for every observation, all transmitted words
are fixed. The probability of this event conditional on the messages
is a product of computable Gaussian interval probabilities.
Thus the expected energies and \eqref{eq:enumeration-bound} are
computable. Test strict expected power inequalities in parallel.

To prove density, append one silent use to an arbitrary code. This
gives one unit of energy slack at each transmitter. Approximate the
decoders in probability by tables. Then replace transmitters in
reverse topological order, so each still has its original observation
law when we reach it. Approximate each action in mean square under
this law by a rational table on the available observations. This is
possible since rational boxes generate the Borel sets.

For old and new words $X,X'$ on the same observations, the change in
total variation of the joint law of messages and observations is at
most $(\sum_h|h|)\E\|X-X'\|$, summing over outgoing gains. Indeed,
couple the observations in topological order up to the first
disagreement. At identical histories a receiver on link $h$ sees two
standard Gaussian shifts at distance $|h|\,\|X-X'\|$, which bounds
their total variation. All downstream actions already use bounded
tables. Their expected energies thus change arbitrarily little, as
do the estimate probabilities. The current energy converges by mean
square approximation. We can therefore preserve strict expected
power slack at each of the finitely many steps.

The mutual informations are continuous on these finite alphabets.
The silent use costs a factor $n/(n+1)$, which tends to one along a
reliable sequence. Taking running maxima of rational lower estimates
of \eqref{eq:enumeration-bound}, starting at zero, proves the lemma.
\end{proof}

Theorem~\ref{thm:range} and the example~\eqref{eq:halting} also
classify the possible Turing degrees. We can replace $H$ in that
example by any computably enumerable set. Conversely, for any lower
semicomputable $x$ the set of rationals strictly below $x$ is
computably enumerable and has the same degree as $x$. We can
approximate $x$ by bisection with an oracle for this set. If $x$
is irrational, successive approximations to $x$ decide each rational
comparison. If $x$ is rational, both the set and $x$ are computable.
Thus the capacity degrees are exactly the computably enumerable degrees.

There is an important distinction between the two directions of the
classification. We just gave a uniform procedure for obtaining lower
bounds from a network. There can be no algorithm that, given an index
of any program printing nondecreasing rational lower bounds with a finite
positive limit, always returns a network of that capacity.
Indeed, start a program at one and simulate a given machine. If it
halts after $s$ steps, increase the output to $s+2$. A network for
the limit would give a computable upper bound on the possible
halting time, by the source cut. This would decide halting.

\subsection{Two computable estimates}

We next prove the upper guarantee in Theorem~\ref{thm:gap}.
For a set $S$ containing the source and excluding the destination,
consider $I(X_S;Y_{S^c}\mid X_{S^c})$ in one use. The cut-set bound
is the supremum, over joint input laws, of the minimum of these
quantities over $S$. We take $\E X_v^2\le1$ at every node in this
supremum, even for codes with an energy bound on every trajectory.

The source cut gives an upper bound of
$\tfrac12\log_2(1+NG(N)^2)$ bits per use. Returning zero already
suffices for the logarithmic guarantee.

For the other estimate use independent standard Gaussian inputs.
For each cut with crossing matrix $B$ and $m=|S|$, compute
$\tfrac12\log_2\det(I+BB^{\mathsf T})$ and take the minimum over
cuts. This is the independent-input calculation studied by Parvaresh
and Etkin~\cite{PE}. For any input covariance $K$ on $S$, dropping
the conditioning and using the Gaussian entropy bound gives at most
$\tfrac12\log_2\det(I+BKB^{\mathsf T})$. Replacing $K$ by $I+K$
and using $B^{\mathsf T}(I+BB^{\mathsf T})^{-1}B\preceq I$ bounds the
increase over the independent-input value by
$\tfrac12\log_2\det(I+K)\le m/2$, since $\tr K\le m$.

For the reverse inequality use noisy network coding
\cite[Theorem~2, (10), and Section~V.A]{NNC},
\cite[Sections~II.D and VI, (3) and (13)]{KOE}.
Only the relays quantize their observations, adding independent
standard Gaussian noises. The destination uses its original observation.
On each cut, doubling the noise variance at the quantized receivers
reduces the signal term by at most $(N-m)/2$ bits. The compression
term is at most $m/2$ bits, since given all inputs each relay quantizes
only unit noise. Thus the absolute error of the minimum is at most
$N/2$ bits before numerical rounding. The power argument in
Lemma~\ref{lem:enumerate} applies here too. We can compute the minimum
by enumerating cuts and round the answer to within one bit.

\section{How subspaces enter the capacity problem}\label{sec:core}

Over two uses of a channel, one sender can transmit $(x,x)$ and the
other $(y,-y)$. If the gains stay fixed, adding the two received
samples cancels the second signal. Subtracting them cancels the first.

More generally, two senders can use complementary orthogonal
subspaces of $\R^n$.
One can transmit on a fraction $\rho$ of the dimensions and the
other on the remaining fraction. If the first sender has average
power $p$, direct gain one and noise variance $r$, its rate in nats
per use can approach
\[
                 \frac{\rho}{2}\log\left(1+\frac{p}{r\rho}\right).
\]
The choice of subspace is immaterial for this pair alone. Now put
several such pairs on the same channel. Add a link from the first
sender in one pair to the first receiver in another. If their
subspaces are orthogonal, that receiver can remove the interference
by projection. We can specify which subspaces should be orthogonal
by choosing which links to include.

There are two difficulties with this argument as a converse. A sender
can use any distribution on $\R^n$. There is no prescribed subspace,
and the two senders of a pair may both use all $n$ dimensions. Also,
when we put the channel inside a relay network, a single source can
give the senders dependent data. The next estimate accounts for both
possibilities.

\subsection{Two senders at each vertex}

Orient the edges of a finite simple graph $(V,E)$, once each.
At vertex $i$ let $A_i,B_i$ be the words of the two senders.
Their respective receivers observe $V_i,Y_i$, where
\begin{equation}\label{eq:channel}
 \begin{aligned}
 L_i&=B_i+\sqrt{\xi}\sum_{j\to i} A_j,&
 N_i&=\sqrt t L_i+G_r,& V_i&=A_i+N_i,\\
 && W_i&=A_i+G_1,& Y_i&=B_i+W_i .
 \end{aligned}
\end{equation}
Each noise $G_s$ is a fresh Gaussian vector with covariance $sI_n$.
The variance $r$ is slightly below one. We use this normalization
temporarily to separate the choice of powers from that of the cross gains.

Let $T$ be a desired signal-to-noise ratio on an active dimension.
Choose positive numbers $c_i,z_i$ with $c_i/r$ and $z_i$ close to $T$.
If $P_i$ is the orthogonal projection used by the first sender,
the intended input covariances are $c_iP_i$ and $z_i(I-P_i)$.
To compare inputs at the same power we subtract a multiple of the
energy of each word from twice the information in the whole block. We choose the multipliers by tangency to
$\log(1+x/r)$ at $c_i$ and to $\log(1+x)$ at $z_i$. Thus
\[
 \alpha_i=\frac1{r+c_i},\qquad \beta_i=\frac1{1+z_i},\qquad
 \phi(x)=\log(1+x)-\frac{x}{1+x},\qquad
 a_i=\phi(c_i/r),\quad b_i=\phi(z_i).
\]
On a dimension free of interference the remaining amount is $a_i$
or $b_i$, according to which sender uses it.

Write $X$ for the tuple of all $k=2|V|$ individual words. For any
tuple $M$ let $\TC(M)$ denote its total correlation, the relative
entropy of its law with respect to the product of its marginal laws.
It is zero for independent components. Define
\begin{align}
 \mathcal S(X)&=2\sum_i\big[h(V_i)-h(N_i)+h(Y_i)-h(W_i)\big]
       -\sum_i\big[\alpha_i\E\|A_i\|^2+\beta_i\E\|B_i\|^2\big],
       \label{eq:score}\\
 \mathcal R(P)&=\sum_i\big[a_i\tr P_i+b_i(n-\tr P_i)\big]
                -\lambda\sum_{j\to i}\tr(P_iP_j).
       \label{eq:rank}
\end{align}
Here $\tr$ is the ordinary trace. The last term measures the overlap
between subspaces, since $\tr(P_iP_j)=\|P_iP_j\|_{\fro}^2$,
where $\|\cdot\|_{\fro}$ is the Frobenius norm.

For independent centered Gaussian inputs with the intended covariances and
$P_iP_j=0$ on every edge, the interference at each receiver lies
entirely outside the signal subspace. In this case
$\mathcal S(X)=\mathcal R(P)$. We need an upper bound valid for
all input laws.

\begin{lemma}\label{lem:heat}
Fix a bound on the degrees. For sufficiently small $\xi>0$ and $t>0$
let $.49\le (1-r)/t\le .51$, $0<T\le .01$ and
\[
               |c_i/r-T|,\ |z_i-T|\le t^2T .
\]
There is an absolute $c_{\rm e}>0$ such that with
$\lambda=c_{\rm e}t\xi T^2$ we have
\begin{equation}\label{eq:heat}
       \mathcal S(X)\le \max_P\mathcal R(P)+K\TC(X)
\end{equation}
for all joint input laws of finite second moment, independent of the noises. The maximum is over
real orthogonal projections in dimension $n$. The constant $K$ may
depend on the degree bound and on $\xi,t,T$, but is independent of
the graph size, the choices of $c_i,z_i$ and the block length.
\end{lemma}

We prove the lemma in the appendix. The point of the two different
cross gains within a pair is easiest to see for Gaussian inputs.
At fixed total variance on a dimension, the energy-adjusted sum has
an upper bound that is strictly convex in the first sender's share.
Its maximum is therefore at one of the two endpoints. The loss
away from the endpoints also bounds the error we make in passing
from arbitrary covariances to projections. To treat other input laws
we compare the entropies as we add Gaussian noise. We have to retain
part of the loss in this comparison. An additive error per use,
however small, would change the set of numbers we can realize exactly.

\subsection{From dimensions to rates}

Write $\tau=\tr/n$ and fix target rank fractions $\rho_i\in(0,1)$.
Set the two power budgets to $p_i=\rho_i c_i$ and $q_i=(1-\rho_i)z_i$.
The target rates of the individual senders at $i$ are
\begin{equation}\label{eq:rates}
     \frac{\rho_i}{2}\log(1+c_i/r),\qquad
     \frac{1-\rho_i}{2}\log(1+z_i).
\end{equation}
Write $C_*$ for their sum over all vertices and put
\[
 B(P)=\sum_i(a_i-b_i)(\tau P_i-\rho_i)
                         -\lambda\sum_{j\to i}\tau(P_iP_j).
\]

Suppose $B(P)\le -2b$ for all dimensions and projections, where
$b\ge0$. Let $M_l$ determine the word of sender $l$ and write $Z_l$
for its intended output, $1\le l\le k$. The labels may have any joint law
on standard Borel spaces, independent of the channel noises. Under
the expected power constraints we have
\begin{equation}\label{eq:labels}
           \sum_l I(M_l;Z_l)\le n(C_*-b)+K'\TC(M).
\end{equation}
To see this, add the energy terms back in~\eqref{eq:heat} and divide
by two. For example $a_i+\alpha_i c_i=\log(1+c_i/r)$.
The difference between $I(M_l;Z_l)$ and the corresponding entropy
difference in~\eqref{eq:score} is the information $M_l$ has about
the interference plus noise after we subtract its own word.
It is at most the total correlation of the labels involved in that
output. In the chain rule for total correlation, order the labels
once and enlarge each set of predecessors to all earlier labels.
Thus the sum of these local costs is at most the largest number of
outputs involving any one label times $\TC(M)$. Also
$\TC(X)\le\TC(M)$ by data processing. This proves~\eqref{eq:labels}
with the same uniformity as in Lemma~\ref{lem:heat}. Independent
private randomization can be included in the labels.

For independent messages, Fano's inequality now bounds the sum
capacity by $C_*-b$. Conversely, suppose there are projections in
a sequence of dimensions with $\tau P_i\to\rho_i$ and
$\tau(P_iP_j)\to0$ on all edges. Then all the rates in~\eqref{eq:rates}
are simultaneously achievable in the limit. Use independent Gaussian
inputs on the two subspaces at each vertex, with variances
$p_i/\tau P_i$ and $q_i/(1-\tau P_i)$ on their respective dimensions.
Project the observations onto the intended subspaces. The second
receiver has no interference. At the first receiver the remaining
interference covariance has trace divided by $n$ at most
\[
                  t\xi\sum_{j\to i}\frac{p_j}{\tau P_j}\tau(P_iP_j).
\]
This tends to zero, so the rate loss tends to zero by
$\log(1+x)\le x$. For each fixed set of projections, code over
independent repetitions of the whole block and treat interference as
noise. Independent random codebooks give the marginal Gaussian channel
at each receiver in the ensemble average. Back off the powers slightly
and replace words of excessive energy by zero. The probability of any
such replacement tends to zero by the law of large numbers. A union
bound and averaging give deterministic codes with a common length and
the required power caps.

Finally give both senders unit power and both receivers unit noise
variance. The five types of nonzero gain in~\eqref{eq:channel} become
\begin{equation}\label{eq:physical}
  \sqrt{p_i/r},\quad \sqrt{tq_i/r},\quad
  \sqrt{t\xi p_j/r},\quad \sqrt{p_i},\quad \sqrt{q_i}.
\end{equation}
We choose $\sqrt t,\sqrt\xi,\sqrt r$ dyadic in the indicated open
ranges. Taking $p_i/r$ and $q_i/r$ to be squares of positive dyadics
then makes every gain dyadic.

\section{From halting to orthogonality}\label{sec:games}

Can we choose subspaces so that specified pairs are orthogonal?
If we can take all the subspaces to be zero, the answer is always
yes. Suppose we group the subspaces into lists and require
each list to give an orthogonal decomposition of the whole space.
We allow any finite positive dimension. To see why this problem
is undecidable, we interpret each list as the possible answers
to a question in a nonlocal game.

For the approximation bound we need more than undecidability of
exact orthogonality. One failed test among many could have a negligible
effect on the rate. We need a loss proportional to the number of
vertices, with bounded degree so that Lemma~\ref{lem:heat} applies
uniformly. We first bound the number of possible answers, then the
number of comparisons involving each question. Only the proof of the
subspace constraints uses quantum strategies. The senders and receivers
in our networks use ordinary classical codes.

A referee draws two questions $(x,y)$ and sends one to each of two
players. The players answer without communicating. They win if their
answers $(a,b)\in\mathcal A\times\mathcal B$ belong to a specified
set $\Omega_{xy}$. All four alphabets are finite.
A measurement is a family of positive semidefinite matrices summing
to the identity. It is projective if the matrices are orthogonal
projections. We allow zero projections. We may discard questions of zero
marginal probability and extend strategies to them arbitrarily.

In a finite-dimensional tensor product strategy, the players share
a unit vector $\psi\in H_A\otimes H_B$ over $\C$. They choose
measurements $A_x$ on $H_A$ and $B_y$ on $H_B$, one for each of
their own questions. The probability of $(a,b)$ given $(x,y)$ is
$\langle\psi,(A_{x,a}\otimes B_{y,b})\psi\rangle$.

\begin{theorem}[{Ji et~al.
\cite[Theorem~12.6 and Definitions~5.8--5.11]{JNVWY}}]\label{thm:games-j}
From a Turing machine we can compute in polynomial time a description
of a two-player game with the following properties.
If the machine halts on empty input, some finite-dimensional tensor
product strategy wins with certainty. It has $H_A=H_B$, projective
measurements and
\[
 (P\otimes I)\psi=(I\otimes P)\psi
 \quad\text{for every projection in either player's measurements}.
\]
Moreover $A_{x,a}$ and $B_{y,b}$ commute whenever $(x,y)$ has positive
probability. If the machine never halts, every finite-dimensional
tensor product strategy wins with probability at most $1/2$.
\end{theorem}

In the halting case we can dispense with the vector $\psi$.
Write $\psi=\sum_i t_i u_i\otimes v_i$ in Schmidt form with
$t_i>0$. Each $P$ in the theorem leaves $H=\Span\{u_i\}$ invariant.
Indeed, the right side of the displayed identity lies in $H\otimes H_B$,
so taking its component along $v_i$ in the second factor gives
$t_iPu_i\in H$. For any losing pair on questions of positive probability,
\[
 (A_{x,a}B_{y,b}\otimes I)\psi
   =(A_{x,a}\otimes B_{y,b})\psi=0,
\]
since the squared norm is the probability of that answer pair.
Thus $A_{x,a}B_{y,b}$ vanishes on $H$. Restrict the measurements to
$H$ and replace every complex entry $u+iv$ by
$\left(\begin{smallmatrix}u&-v\\v&u\end{smallmatrix}\right)$.
This preserves products and normalized ranks and takes adjoints to
transposes. It also preserves the normalized trace of the product
of two projections, since this trace is real. For each
supported pair $(x,y)$ we now have a real projective measurement
\begin{equation}\label{eq:games-joint}
       (A_{x,a}B_{y,b})_{(a,b)\in\Omega_{xy}}
       \qquad\text{with marginals } A_x, B_y .
\end{equation}

For the converse we will use strategies on a common space of
dimension $d$ with answer probabilities
\begin{equation}\label{eq:games-trace}
     \tau(E_{x,a}F_{y,b}),\qquad \tau=\tr/d .
\end{equation}
Indeed, share $d^{-1/2}\sum_i e_i\otimes e_i$ and use the measurements
$E_x$ and $F_y^\top$ in this basis. For projections $P,Q$ we have
$\tau(PQ)=\|PQ\|_2^2$, where $\|T\|_2^2=\tau(T^*T)$ defines the normalized Hilbert--Schmidt norm.
Thus each losing pair contributes the squared norm of a product,
even if the two projections do not commute.

Here we can simply list the entire game, since there is no restriction
on the running time.
The sampler uses a finite uniform random seed and the decision is
deterministic~\cite[Definitions~4.5, 4.17 and 5.29--5.33]{JNVWY}.
We can therefore list the question pairs with their rational
probabilities. The decision procedure has a uniform time bound over
all auxiliary inputs for this game. Its maximum running
time bounds the answer lengths and can itself be found by trying
successive time bounds $t$. To check a bound it suffices to simulate
$t$ steps on all input prefixes of length $t+1$, including strings
ending sooner, since no computation can read beyond these prefixes.
This gives a finite list of all winning pairs.

\subsection{Four answers}

A large answer alphabet would give us many orthogonality conditions
at each subspace. For a reduction to a constant number of answers
with efficient verification, see Taller and Vidick~\cite[Corollary~5.1]{TV}.
We only need a bound on the loss for projective measurements
under~\eqref{eq:games-trace}. This lets us give a direct proof with
four answers, at the expense of many more questions.

\begin{lemma}\label{lem:games-four}
Given a Turing machine, we can compute a nonempty list of equally
likely tests, each with two questions and four possible answers to
each. If the machine halts, some real projective measurements
win every test under~\eqref{eq:games-trace}. Otherwise every family
of complex projective measurements in any finite dimension loses
with probability at least $10^{-4}$ under~\eqref{eq:games-trace}.
\end{lemma}

\begin{proof}
Draw $e=(x,y)$ as in Theorem~\ref{thm:games-j} and write
$\Omega=\Omega_{xy}$. If any supported $e$ has $\Omega$ empty, we
can output one test that always rejects, by~\eqref{eq:games-joint}.
Otherwise we encode a winning pair $s\in\Omega$ by the bits $f(s)$
for all functions $f\colon\Omega\to\mathbb F_2$. This is the long
code of Bellare, Goldreich and Sudan~\cite{BGS}. We denote the
question asking for this bit by $U_e(f)$.

The identity $f(s)+(f+z)(s)=z(s)$ lets us check any bit of this
description. We use it to check the two answers separately and
also to check that the bits describe a single pair. For the latter
check we give each pair a random color. A single pair has exactly
one color, whereas a set of pairs can have an odd number of
members in several colors.

The referee chooses one row of the table uniformly and draws the
entries in the first column independently and uniformly. Each row
specifies a question, a bit to read from its answer and a function
$z$ on $\Omega$. We use $[4]=\{1,2,3,4\}$.
\[
\begin{array}{llll}
 \toprule
 \text{Choice} & \text{Question} & \text{Bit from answer } k & z(a,b)\\
 \midrule
 \varphi\colon\mathcal A\to\mathbb F_2
   & X_x(\varphi) & k\in\mathbb F_2 & \varphi(a)\\
 \theta\colon\mathcal B\to\mathbb F_2
   & Y_y(\theta) & k\in\mathbb F_2 & \theta(b)\\
 c\colon\Omega\to[4],\quad j\in[4]
   & C_e(c) & \ind_{k=j},\quad k\in[4]
   & \ind_{c(a,b)=j}\\
 \bottomrule
\end{array}
\]
Independently draw $f$ uniformly. The first player sees $e$, the
chosen row, the entries drawn and $f$. This player reports two
bits, the answers to $U_e(f)$ and $U_e(f+z)$. Their sum modulo two
predicts the bit in the third column. The referee sends the second player
either $U_e(f)$, $U_e(f+z)$ or the question in the selected row,
each with probability $1/3$. The referee checks agreement on the
corresponding bit, at both positions if the queried question occurs
twice.
In particular $C_e(c)$ does not reveal $j$, and $X_x(\varphi)$
does not reveal $y$. For a one-bit answer ignore the extra bit.
All probabilities are rational, so we obtain equally likely tests
by clearing denominators. The players do not see the test index.

When the machine halts, the first player measures~\eqref{eq:games-joint}
and evaluates the two functions at the outcome. The second player
uses the same measurement for $U_e$ and $C_e$ and the appropriate
marginal for $X_x$ and $Y_y$. On each test both measurements group
the outcomes of a common projective measurement, and inconsistent
answers have product zero.

Conversely, fix any projective measurements for the tests. We will
use them to answer the original questions $x$ and $y$. First fix
$e$ and let $\nu_e$ be the conditional probability of losing.
Represent a bit $b$ by $(-1)^b$. Thus a bit measurement gives a
self-adjoint unitary, the difference of its two projections.
Write $U(f)$ for the sign of $U_e(f)$ and $V$ for
the sign of the bit in the third column. In the last row,
$V=I-2C_{e,j}(c)$, where $C_{e,j}(c)$ is the projection for color $j$.

Both bits in the first player's answer come from one measurement.
Their signs $D_1,D_2$ therefore commute and $D_1D_2$ is the sign
of their sum. Under~\eqref{eq:games-trace} the squared distance between signs is
four times the probability of disagreement, by expanding the square.
Hence the expected sum of the three squared distances between
\[
      (U(f),U(f+z),V)\qquad\text{and}\qquad (D_1,D_2,D_1D_2)
\]
is at most $12\nu_e$, since the referee chooses each position
with probability $1/3$. Compare $VU(f)$ to $(D_1D_2)D_1=D_2$,
one factor at a time, and then compare $D_2$ to $U(f+z)$.
By unitarity and the triangle inequality,
\begin{equation}\label{eq:games-shift}
      \E\|VU(f)-U(f+z)\|_2^2\le 36\nu_e .
\end{equation}

How can we recover a pair from the signs $U(f)$? For an honest
measurement the sign on the subspace for $s$ is $(-1)^{f(s)}$,
so its Fourier coefficient at $\{s\}$ is exactly the projection
onto that subspace. We will show that even for arbitrary
measurements most of the squared norm lies on singletons if the
loss is small. For $S\subseteq\Omega$ put
\[
 \chi_S(f)=(-1)^{\sum_{s\in S} f(s)},\qquad
 R_S=\E_f\,\chi_S(f)U(f).
\]
The $R_S$ are self-adjoint contractions with $\sum_S R_S^2=I$
by orthogonality of the characters and $U(f)^2=I$.
Translation by $z$ multiplies the coefficient at $S$ by $\chi_S(z)$.
Since $V$ is independent of $f$, Parseval's identity turns the
left side of~\eqref{eq:games-shift} into the average over the three
rows of
\begin{equation}\label{eq:games-rows}
      \E\sum_S\|(V-\chi_S(z)I)R_S\|_2^2 .
\end{equation}
Denote the three quantities by $d_X,d_Y,d_C$. Their sum is at most
$108\nu_e$.

For a fixed $S$ and coloring $c$, let $b_j$ be the parity of the
number of elements of $S$ with color $j$. For any reported color
$k$, the four bits $\ind_{k=j}$ have exactly one entry equal to one.
If $b$ does not have this property, then
\[
 \frac14\sum_{j=1}^4
  \|(I-2C_{e,j}(c)-(-1)^{b_j}I)R_S\|_2^2
  =\sum_{k=1}^4\sum_{j=1}^4
     (\ind_{k=j}-b_j)^2\|C_{e,k}(c)R_S\|_2^2
  \ge \|R_S\|_2^2.
\]
Here we used orthogonality of the four color projections.
Every even set $S$ fails this test of its parities. For odd
$|S|\ge3$, reveal the colors of all but two elements of $S$. If one class so far
has odd size, the last two elements can land in two distinct even
classes, with probability $3/8$. If three classes have odd size,
the last two can have the same color, with probability $1/4$.
In both events three classes end up odd. Averaging over the
coloring and summing gives $d_C\ge\tfrac14
\sum_{|S|\ne 1}\|R_S\|_2^2$. Writing $R_s$ for $R_{\{s\}}$, we obtain
\begin{equation}\label{eq:games-single}
        \sum_{s\in\Omega}\|R_s\|_2^2\ge 1-4d_C .
\end{equation}

The first two rows now give measurements for the original game.
Write $X_x(\varphi),Y_y(\theta)$ also for the corresponding signs
and put
\[
 T_{x,a}=\E_{\varphi}(-1)^{\varphi(a)}X_x(\varphi),\qquad
 T_{y,b}'=\E_{\theta}(-1)^{\theta(b)}Y_y(\theta).
\]
These are self-adjoint contractions. Again by Parseval,
$\sum_a T_{x,a}^2\preceq I$ and $\sum_b (T_{y,b}')^2\preceq I$,
since these sums use only the singleton coefficients. Complete
each family of squares to a measurement by adding the positive
remainder to one outcome. Each measurement depends only on the
player's own original question.

For $s=(a,b)$, the sign $\chi_{\{s\}}(z)$ in the first row is
$(-1)^{\varphi(a)}$. Multiply the difference in~\eqref{eq:games-rows}
by this sign and average in $\varphi$. Jensen's inequality, and the
same argument for the second row, give
\[
 \sum_{s=(a,b)\in\Omega}\|(T_{x,a}-I)R_s\|_2^2\le d_X,\qquad
 \sum_{s=(a,b)\in\Omega}\|(T_{y,b}'-I)R_s\|_2^2\le d_Y .
\]
By contractivity,
\[
 \sum_{s=(a,b)\in\Omega}
     \|T_{x,a}T_{y,b}'R_s-R_s\|_2^2\le 2(d_X+d_Y).
\]
Let $w$ be the probability of winning the original game with the
completed measurements under~\eqref{eq:games-trace}. Completing a
measurement adds positive matrices, and $R_s$ is a contraction.
Thus
\[
 w\ge\E_e\sum_{s=(a,b)\in\Omega}\tau(T_{x,a}^2(T_{y,b}')^2)
  \ge\E_e\sum_{s=(a,b)\in\Omega}\|T_{x,a}T_{y,b}'R_s\|_2^2 .
\]

Put $\nu=\E_e\nu_e$. Apply the triangle inequality to the tuples
$(T_{x,a}T_{y,b}'R_s)_{e,s}$ and $(R_s)_{e,s}$, with weights
given by the law of $e$. Using~\eqref{eq:games-single} and
$d_X+d_Y+d_C\le108\nu_e$, we get, for $\nu\le 10^{-4}$,
\[
       \sqrt w\ge\sqrt{1-432\nu}-\sqrt{216\nu}>0.8 .
\]
This contradicts Theorem~\ref{thm:games-j} if the machine never halts.
\end{proof}

\subsection{Copies of a question}

A question can occur in many of the tests. We give each occurrence
its own measurement and require agreement between certain pairs of
copies. Comparing all pairs would give each copy many neighbors.
We choose a few comparisons that control the sum of squared distances
to the mean.

\begin{lemma}\label{lem:games}
Given a Turing machine, we can compute a simple graph on $2M$
vertices, $M\ge1$, of maximum degree at most $65$. Each vertex
$u$ has a side $\kappa_u\in\{0,1\}$ and four answers. The edges
between sides form a perfect matching. Each edge $uv$ has a set
$B_{uv}$ of forbidden answer pairs, in the order $u,v$.
An edge within a side forbids exactly the unequal pairs.

For projective measurements $F_u$ on a common finite-dimensional
space put
\[
   \mathcal L(F)=
   \sum_{uv}\sum_{(a,b)\in B_{uv}}\tau(F_{u,a}F_{v,b}),
\]
counting each edge once. If the machine halts, $\mathcal L(F)=0$
for some real projective measurements. Otherwise $\mathcal L(F)\ge cM$
for all complex projective measurements, with an absolute $c>0$.
\end{lemma}

\begin{proof}
Take one vertex for each question occurrence in the $M$ tests
of Lemma~\ref{lem:games-four}. The player receiving the question
determines the side. The two vertices of each test form a matching
edge with the losing answer pairs forbidden. We regard the two
players' question sets as disjoint.

For each question with $m$ occurrences, choose $32$ permutations
$g$ of its copies such that
\[
       \Big|\bigcup_g gS\Big|>\tfrac32|S|
       \quad\text{whenever }1\le |S|\le m/2 .
\]
This is a finite search. For a fixed $S$ of size $s$
the probability that a uniform permutation sends $S$ into a fixed
set of size $\lfloor 3s/2\rfloor$ is at most $(3s/(2m))^s$.
For independent permutations the probability of failure is at most
\[
 \sum_{1\le s\le m/2}\binom ms\binom m{\lfloor3s/2\rfloor}
         \left(\frac{3s}{2m}\right)^{32s}
 \le \sum_{s\ge1}\left[(2\mathrm e)^{5/2}(3/4)^{32}\right]^s<1 .
\]
We used $\binom mk\le(\mathrm e m/k)^k$ and maximized
$(\mathrm e m/s)^{5/2}(3s/(2m))^{32}$ at $s/m=1/2$.
Join $u$ to each $gu$, omitting loops and repetitions, and forbid
unequal answers. This adds at most $64$ neighbors per vertex.
A perfect strategy for the tests uses the same measurement at
every copy of a question, so the new edges cost nothing.

For vectors $f_u$ in any finite-dimensional Hilbert space, with
mean $\bar f$ over the $m$ copies of one question, we claim that
\begin{equation}\label{eq:games-variance}
      \sum_u\|f_u-\bar f\|^2
       \le 512\sum_{uv}\|f_u-f_v\|^2 ,
\end{equation}
where the sum on the right is over its comparison edges. At least
$|S|/2$ distinct edges leave each set of at most half the copies,
since that many distinct images lie outside $S$. For a nonnegative
scalar function $h$ supported on at most half the copies, integrate
this bound over the level sets of $h^2$. By Cauchy--Schwarz,
\[
  \tfrac12\sum_u h_u^2
    \le \sum_{uv}|h_u^2-h_v^2|
    \le \left(128\sum_u h_u^2\sum_{uv}(h_u-h_v)^2\right)^{1/2},
\]
using the degree bound $64$. For a real function subtract a median
and apply this estimate to the positive and negative parts.
Their squared differences on each edge sum to at most the original
squared difference. Replacing the median by the mean only decreases
the sum of squared deviations. Summing over real coordinates
proves~\eqref{eq:games-variance}.

Now choose a copy of each question whose tuple $F_u=(F_{u,a})_a$
is closest to the mean in the sum of squared matrix norms.
Use that copy's measurement $\widehat F_u$ at all occurrences of
this question. The sum of squared distances to the chosen tuple
is at most twice the sum for the mean. Indeed, the increase is $m$
times the squared distance of the chosen tuple to the mean.
On a comparison edge,
\[
       \sum_a\|F_{u,a}-F_{v,a}\|_2^2
          =2\sum_{a\ne b}\tau(F_{u,a}F_{v,b}).
\]
Thus if $L_0,L_1$ are the matching and comparison contributions
to $\mathcal L(F)$, then
\[
     \sum_{u,a}\|\widehat F_{u,a}-F_{u,a}\|_2^2
        \le 2048 L_1 .
\]
In each losing product on a matching edge replace the two factors
one at a time. The sum of squared errors from changing the first
factor is bounded by the squared change at its endpoint, since
$\sum_b\|T F_{v,b}\|_2^2=\|T\|_2^2$ for every $T$. The same holds
for the second factor. Each endpoint occurs just once, so the total
loss of the chosen measurements on the $M$ tests is at most
$3(L_0+2048L_1)$ by the inequality $(a+b+c)^2\le3(a^2+b^2+c^2)$.
If the machine never halts, Lemma~\ref{lem:games-four} bounds this loss below by
$10^{-4}M$. We can therefore take $c=10^{-4}/6144$.
\end{proof}

\section{Subspaces of equal dimension}\label{sec:packing}

The answer subspaces of a projective measurement may have very unequal dimensions.
For the channel construction we want to give the same power to many
senders. We arrange for their subspaces to have equal dimension by
putting each answer in one copy of the space and its orthogonal
complement in another. A few additional subspaces can then record the
dimensions of selected answers.

Let $x$ range over a finite set of questions, each with a finite
nonempty set of answers. For each pair $xy$ of distinct questions
that we compare, let $B_{xy}$ be the nonempty set of forbidden answer
pairs. We omit pairs of questions without a forbidden pair.
We fix an order for each such pair of questions and count it once.
As in Lemma~\ref{lem:games}, the loss of a family of projective
measurements $F$ is
\[
  \mathcal L(F)=
  \sum_{xy}\sum_{(a,b)\in B_{xy}}\tau(F_{xa}F_{yb}).
\]
We may select $d$ answers $b_1,\ldots,b_d$, each specified together
with its question. For the approximation bound $d=0$. For exact
capacities we will use the ranks of the selected answers.

We form a simple graph $(V,E)$. A set $V_0$ of its vertices is
partitioned into cliques of size $L$. Write $\mathcal Q$ for this
collection of cliques. For any assignment of real orthogonal
projections $P_i$ to the vertices in a common finite dimension, put
\begin{equation}\label{eq:packing-defect}
 D(P)=\sum_{Q\in\mathcal Q}\Big\|I-\sum_{i\in Q}P_i\Big\|_2^2
       +\sum_{ik\in E}\tau(P_iP_k).
\end{equation}
The edge term is $\|P_iP_k\|_2^2$. Expanding the first sum gives
\begin{equation}\label{eq:packing-identity}
 \sum_{i\in V_0}(\tau P_i-1/L)
   =-D(P)+\sum_{ik\in E}(1+2e_{ik})\tau(P_iP_k),
\end{equation}
where $e_{ik}=1$ if $i,k$ belong to the same clique in $\mathcal Q$
and $e_{ik}=0$ otherwise. Suppose $\rho_i=1/L$ and $a_i-b_i=\eta>0$
on $V_0$. If $3\eta\le\lambda$,
the rank terms on $V_0$ and all the edge terms in $B(P)$ sum to at most
$-\eta D(P)$. Thus we lose rate even for mutually orthogonal subspaces
if they fail to span the whole space in a clique.

Give each answer $(x,a)$ a color in $\{1,\ldots,L-1\}$. Answers to
the same question must have different colors, as must the two answers
in each forbidden pair. For a fixed finite system we can always give
every answer a different color.

\begin{lemma}\label{lem:packing}
Given such a coloring, we can construct a graph with $L(L+1)$ vertices
of $V_0$ per question and additional vertices $W_{\ell j}$ for
$\ell\in\mathbb Z/L\mathbb Z$ and $1\le j\le d$.
Every family of real projective measurements $F$ gives projections $P$ with
\begin{equation}\label{eq:packing-lift}
 D(P)=\mathcal L(F),\qquad
 \tau P_i=1/L\quad(i\in V_0),\qquad
 \tau P_{W_{\ell j}}=\tau F_{b_j}/L .
\end{equation}
Conversely, from arbitrary real projections $P$ we can recover real projective
measurements $F$ in the same dimension with
\begin{equation}\label{eq:packing-recovery}
 \mathcal L(F)\le C D(P),\qquad
 \sum_\ell\tau P_{W_{\ell j}}\le\tau F_{b_j}+C D(P)
 \quad(1\le j\le d).
\end{equation}
The constant $C$ depends only on $L$ and the largest number of
neighbors of a question. If $d=0$, these two parameters also bound the
maximum degree of the graph.
\end{lemma}

\subsection{The graph}

For each question $x$ make a clique of $L$ vertices called anchors,
one for each $\ell\in\mathbb Z/L\mathbb Z$. Make $L$ more cliques of
size $L$ for this question. Clique $\ell$ contains one vertex for each
answer and enough new vertices to fill the clique. These are all the
cliques in $\mathcal Q$. We use $C_{x\ell}$ and $P_{xa}^\ell$ for the
projections at the anchor and answer vertices, respectively. We also
use these symbols to name the vertices.

If $(x,a)$ has color $h$, join $P_{xa}^\ell$ to all anchors of $x$
except $C_{x\ell}$ and $C_{x,\ell+h}$. Join each extra vertex of
clique $\ell$ to $C_{x\ell}$. Between neighboring questions $x,y$,
join anchors with different indices. For every $(a,b)\in B_{xy}$ join
$P_{xa}^\ell$ to $P_{yb}^\ell$ for every $\ell$.

Finally, if $b_j=(x,a)$, join $W_{\ell j}$ to all anchors of $x$
except $C_{x\ell}$ and to all vertices of clique $\ell$ at $x$
except $P_{xa}^\ell$. These two sets of edges will restrict its range
to the part of the answer in the indicated anchor.

\begin{proof}[Proof of \eqref{eq:packing-lift}]
Take $L$ copies of the measurement space. At every question let
$C_{x\ell}$ project onto copy $\ell$. Put $F_{xa}$ on copy $\ell$
and $I-F_{xa}$ on copy $\ell+h$ to form $P_{xa}^\ell$, zero elsewhere.
The answer projections in clique $\ell$ are orthogonal. Each has
the rank of one copy and their sum acts as the identity on copy $\ell$. Divide the remaining space equally among the extra vertices.
Put $F_{b_j}$ on copy $\ell$ alone for $W_{\ell j}$.

All clique sums equal the identity. The only possible edge overlaps
are between forbidden answers. The colors differ, so only copy $\ell$
contributes to the overlap of $P_{xa}^\ell$ and $P_{yb}^\ell$.
Its normalized trace is $\tau(F_{xa}F_{yb})/L$. Summing over $\ell$
proves the formula.
\end{proof}

\subsection{Recovering the answers}

A change of order $\varepsilon$ in a projection changes its normalized
rank by at most order $\varepsilon^2$. Indeed, for projections $P,Q$,
\begin{equation}\label{eq:rank-change}
 |\tau P-\tau Q|\le\tau P+\tau Q-2\tau(PQ)=\|P-Q\|_2^2
\end{equation}
since $\tau(PQ)\le\min(\tau P,\tau Q)$.

\begin{lemma}\label{lem:packing-repair}
Let $R_1,\ldots,R_m$ be projections with
$\|I-\sum_i R_i\|_2\le\varepsilon$ and
$\|R_iR_j\|_2\le\varepsilon$ for $i\ne j$.
There are mutually orthogonal projections $\widehat R_i$ summing to
$I$ with
\[
 \|\widehat R_i-R_i\|_2=O_m(\varepsilon),\qquad
 |\tau\widehat R_i-\tau R_i|=O_m(\varepsilon^2).
\]
\end{lemma}

\begin{proof}
For $0\le X\le I$ let $[X]$ be its spectral projection on $[1/2,1]$.
This is a nearest projection to $X$ in two-norm. To minimize
$\tau X^2+\tau((I-2X)P)$ over projections $P$, use an eigenbasis of
$X$ and note that the diagonal entries of $P$ are in $[0,1]$.
We also have
\begin{equation}\label{eq:packing-rounding}
 \|[X]-X\|_2^2\le\tau(X-X^2)
\end{equation}
by the corresponding scalar inequality. Process the projections in
order. Let $Q$ project onto the complement of the ranges already
chosen. By induction and the pairwise bounds,
$\|(I-Q)R_i\|_2=O_m(\varepsilon)$. Use $[QR_iQ]$ for the next projection.
It is supported on $Q$ and its distance to $R_i$ is at most
$2\|QR_iQ-R_i\|_2\le4\|(I-Q)R_i\|_2$. After the last step the
projection onto the unused space has norm $O_m(\varepsilon)$ by
the sum hypothesis. Add it to the last projection and
apply~\eqref{eq:rank-change}.
\end{proof}

\begin{proof}[Proof of \eqref{eq:packing-recovery}]
Write $r_x^2$ for the part of $D(P)$ within question $x$, including its
vertices $W_{\ell j}$, and $r_{xy}^2$ for the edge sum between $x$
and $y$. These terms partition $D(P)$. In the local estimates the
constants depend only on $L$.

Fix $x,\ell,a$ and abbreviate $A=C_{x\ell}$, $P=P_{xa}^\ell$,
$B=C_{x,\ell+h}$. We first show that
\begin{equation}\label{eq:packing-leakage}
 \|(I-A)PA\|_2=O(r_x).
\end{equation}
Expand $I-A$ by the anchor clique. Every term except $BPA$ is
$O(r_x)$ in norm by the edges at $P$. To bound $BPA$, insert the sum
of clique $\ell$ between $B$ and $A$ in $BA$. The error and $BA$
itself have norm at most $r_x$. Every other answer is adjacent to
$B$ and every extra vertex is adjacent to $A$. This proves
\eqref{eq:packing-leakage}.

Set $R_{xa}^\ell=[APA]$. By \eqref{eq:packing-rounding} and
\eqref{eq:packing-leakage},
\[
 \|R_{xa}^\ell-PA\|_2+\|R_{xa}^\ell-AP\|_2=O(r_x).
\]

For each $x$ the projections $R_{xa}^\ell$, taken over all $\ell,a$,
sum to $I$ up to $O(r_x)$ in norm. Indeed, compress each clique sum
by its anchor, discard the extra vertices using their edges to that
anchor, and use the anchor clique sum. Products for distinct $\ell$
have norm at most $r_x$ by the anchor edges. At the same $\ell$ use
$AP$ for the first factor and $P'A$ for the second. The edge between
the two answers gives a bound of order $r_x$.

Apply Lemma~\ref{lem:packing-repair} to this list and set
$F_{xa}=\sum_\ell\widehat R_{xa}^\ell$. These projections form a
measurement. For $(a,b)\in B_{xy}$,
\[
 \|F_{xa}F_{yb}\|_2=O(r_x+r_y+r_{xy}).
\]
To see this, first undo the repairs at cost $O(r_x+r_y)$.
For different indices use the edge between the anchors, since each
unrepaired projection lies in its own anchor. For equal indices use
$C_{x\ell}P_{xa}^\ell$ and $P_{yb}^\ell C_{y\ell}$ and the forbidden
edge. Squaring and summing proves the loss bound, since the number of
terms at each question is bounded in terms of $L$ and its degree.

For $b_j=(x,a)$ write $W=P_{W_{\ell j}}$ and
$\widehat R=\widehat R_{xa}^\ell$. Expand the two clique sums at $W$.
All their vertices except $A$ in the first clique and $P$ in the
second are adjacent to $W$. Therefore
\[
 \|(I-\widehat R)W\|_2\le\|(I-P)W\|_2+\|(I-A)W\|_2+
                       \|PA-\widehat R\|_2=O(r_x).
\]
It follows that $\tau W\le\tau\widehat R+\|(I-\widehat R)W\|_2^2
=\tau\widehat R+O(r_x^2)$.

Sum over $\ell$ to obtain \eqref{eq:packing-recovery}.
\end{proof}

\subsection{A gap in the sum of squared errors}

\begin{corollary}\label{lem:packing-gap}
From the graph on $2M$ vertices in Lemma~\ref{lem:games} we can compute
a graph of bounded degree with $2ML(L+1)$ vertices, all in $V_0$, where
$L=9$. If the machine halts, $D(P)=0$ is possible with $\tau P_i=1/L$
at every vertex. Otherwise $D(P)\ge c|V|$ for all projections, for an
absolute $c>0$.
\end{corollary}

\begin{proof}
Use each of the $2M$ question occurrences as a separate question.
Number the four answers from $0$ to $3$. On side $\kappa\in\{0,1\}$ give
answer $a$ the color $1+4\kappa+a$. Across sides the color sets are
disjoint. On the same side only unequal answers can be forbidden.
Apply Lemma~\ref{lem:packing} with $d=0$. Each question has at most $65$
neighbors, so the loss bound is uniform in $M$.
\end{proof}

\section{Choosing the powers}\label{sec:prices}

We use the same two powers at every vertex of the graph in
Corollary~\ref{lem:packing-gap}. By~\eqref{eq:packing-identity},
a small positive value of $a_i-b_i$ then suffices to turn the
loss in the game into a loss in sum rate.

\begin{proposition}\label{prop:gap}
From a Turing machine we can compute a scalar Gaussian interference
channel with $k$ users and a vector of target rates of sum $C_*$.
There are only two individual target rates, both computable and
strictly between $0$ and $(\log 2)/2$. The gains belong to a fixed
finite set of dyadics in $[0,1]$.
If the machine halts, the target vector belongs to the capacity region.
Otherwise, at every length $n$ and for all joint input labels as
in~\eqref{eq:labels},
\[
        \sum_{l=1}^k I(M_l;Z_l)\le n(C_*-\varepsilon k)+K\TC(M)
\]
for fixed $\varepsilon>0$ and $K<\infty$ independent of the machine.
\end{proposition}

\begin{proof}
Use Corollary~\ref{lem:packing-gap} and orient the edges arbitrarily.
Here $V=V_0$ and $\rho_i=1/L$ throughout. Fix $T$ in $(0,.01)$ and
choose $\xi,t$ sufficiently small for Lemma~\ref{lem:heat}. We can
take $t$ arbitrarily small. Use identical powers at all vertices.
The function $\phi$ is strictly increasing on $(0,\infty)$, so we
can choose $c_i/r,z_i$ in the required open intervals with
$0<\eta=a_i-b_i<\lambda/3$. The dyadic choices
in~\eqref{eq:physical} are dense. All nonzero gains are less than one
since the active ratios are small. These choices involve only fixed
constants and can be made once for the whole family.

If the machine halts, the subspace construction gives both rates
in~\eqref{eq:rates} at every vertex. Otherwise $D(P)\ge c|V|$ for
a fixed $c>0$. Hence $B(P)\le-\eta c k/2$, and~\eqref{eq:labels}
gives the claim with $\varepsilon=\eta c/4$.
\end{proof}

\section{One source and one destination}\label{sec:gates}

One source can split a message into $k$ independent parts and send
them through an interference channel. It can also give the transmitters
correlated data. Moreover, a single destination could use all $k$
outputs together. How do we keep the gap in Proposition~\ref{prop:gap}?

We put one noisy link before each transmitter. Correlation between
the data on different links reduces the amount of information they
can carry together. At the other end we add the signals of two
relays. One can decode the data from a broadcast before the
interference channel. The other has only the corresponding output
of the channel. To attain nearly the full rate of the link on which
their signals add, the two relays must transmit nearly identical
words. This lets us bound the rate in terms of the mutual information
between the data and that one output.

Fix a small $T>0$ and take $t$ sufficiently small for this $T$.
Index the $k$ individual users by $i$. In this section $\gamma_i$ is the
target rate of user $i$, $A_i$ its input label and $V_i$ its received
word. Write $C_*=\sum_i \gamma_i$. We use the two conclusions of
Proposition~\ref{prop:gap}. If the machine halts, independent messages
can achieve the vector $(\gamma_i)$ in closure. If it never halts, then
at every length $n$ and for any tuple of labels $A=(A_i)$ independent
of the interference-channel noises,
\begin{equation}\label{eq:gates-gap}
 \sum_i I(A_i;V_i)\le n(C_*-\varepsilon k)+K\TC(A)
\end{equation}
whenever the inputs are functions of their respective labels and
satisfy the expected power bounds. Here $\varepsilon>0$ and $K\ge0$
are independent of the machine. The two target rates lie strictly
between $0$ and $(\log 2)/2$.

Fix a rational $0<\theta<\varepsilon$. Choose dyadics $0<h_i<1$ with
\[
 \gamma_i-\theta< d_i=\tfrac12\log(1+h_i^2)<\gamma_i,
 \qquad S=\sum_i d_i .
\]
We can find one gain for each of the two targets by testing growing
finite lists of dyadics to increasing precision. The ordinary cut-set
bound of our network is $S$ in both cases. Its capacity satisfies
\begin{equation}\label{eq:gates-answer}
 \begin{aligned}
 C_{\rm net}&=S &&\text{if the machine halts},\\
 C_{\rm net}&\le S-\varepsilon_{\rm net} k &&\text{if it never halts},
 \end{aligned}
 \qquad \varepsilon_{\rm net}=\frac{\varepsilon-\theta}{K+5}.
\end{equation}

\subsection{Sending the message}

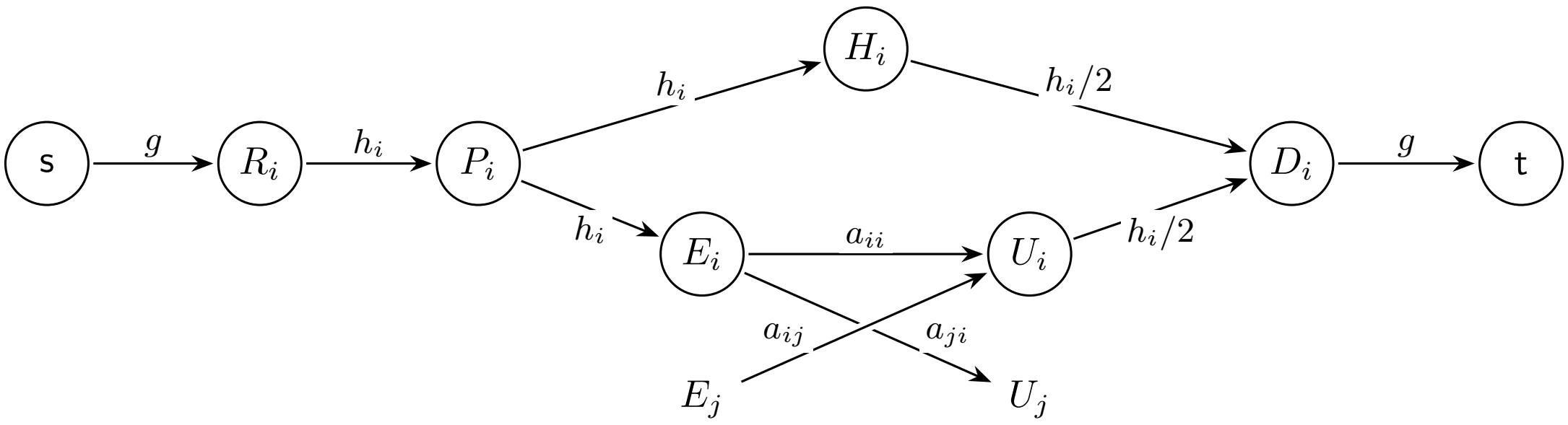
\begin{figure}[htbp]
\centering
\begin{tikzpicture}[x=1cm,y=1cm,>=Stealth,
  station/.style={circle,draw,line width=.58pt,minimum size=7.6mm,inner sep=0pt,fill=white},
  route/.style={->,line width=.6pt,shorten >=1pt,shorten <=1pt},
  rate/.style={fill=white,inner sep=1.5pt,font=\small}]
\node[station] (s) at (0,0) {$\mathsf s$};
\node[station] (r) at (1.95,0) {$R_i$};
\node[station] (p) at (3.95,0) {$P_i$};
\node[station] (e) at (6,-.83) {$E_i$};
\node[station] (h) at (7.5,1.05) {$H_i$};
\node[station] (u) at (9,-.83) {$U_i$};
\node[station] (d) at (11.4,0) {$D_i$};
\node[station] (t) at (13.5,0) {$\mathsf t$};
\draw[route] (s)--node[rate,above]{$g$}(r);
\draw[route] (r)--node[rate,above]{$h_i$}(p);
\draw[route] (p)--node[rate,above]{$h_i$}(h);
\draw[route] (p)--node[rate,below]{$h_i$}(e);
\draw[route] (e)--node[rate,above]{$a_{ii}$}(u);
\draw[route] (h)--node[rate,above]{$h_i/2$}(d);
\draw[route] (u)--node[rate,below]{$h_i/2$}(d);
\draw[route] (d)--node[rate,above]{$g$}(t);
\node at (6,-2.16) (ej) {$E_j$};
\node at (9,-2.16) (uj) {$U_j$};
\draw[route] (e)--node[pos=.71,rate,above right=-1pt]{$a_{ji}$}(uj);
\draw[route,preaction={draw,white,line width=3pt,-}] (ej)--node[pos=.29,rate,above left=-1pt]{$a_{ij}$}(u);
\end{tikzpicture}
\caption{One of the $k$ branches between the common source and destination.
The coefficient from $E_j$ to $U_i$ is $a_{ij}$. The two diagonal links
illustrate possible interference from and to other branches. Only links
with nonzero coefficient are present. The same transmission from $P_i$
reaches $E_i$ and $H_i$. If $H_i$ and $U_i$ transmit the same word, their
signals add at $D_i$ with total gain $h_i$.}
\label{fig:relay}
\end{figure}

The network has a source $\mathsf s$, a destination $\mathsf t$ and
six relays $R_i,P_i,E_i,H_i,U_i,D_i$ per user.
Figure~\ref{fig:relay} shows the connections. The links out of
$\mathsf s$ and into $\mathsf t$ have gain $g=2^{\lceil k/2\rceil}$.
The links from the $E_j$ to the $U_i$ form the interference channel.
Each $R_i$ sends to $P_i$ at gain $h_i$. In turn $P_i$ broadcasts
to $E_i$ and $H_i$ at this same gain. Each of $H_i$ and $U_i$ sends
to $D_i$ at gain $h_i/2$.

Suppose the machine halts. Split the message into independent indices
of rates just below $d_i$. All $R_i$ decode the whole message since
\[
 \tfrac12\log(1+g^2)>\tfrac k2\log 2>S.
\]
Each $R_i$ sends only its own index to $P_i$, which sends a single
codeword for that index to both $E_i$ and $H_i$. The $E_i$ send the
indices through the interference channel. While $U_i$ decodes its
index, $H_i$ waits. Then $H_i$ and $U_i$ send the same codeword, so
the gain at $D_i$ is $h_i$. Finally the $D_i$ take equal turns
transmitting to $\mathsf t$. The rate during turn $i$ is less than
$kd_i<\tfrac12\log(1+g^2)$ even if we use only unit power in each turn.

For a packet sent in interval $b$, the relays $R_i,P_i,E_i$ transmit
in intervals $b+1,b+2,b+3$, respectively. Both $H_i$ and $U_i$
transmit in $b+4$, and $D_i$ transmits in $b+5$. Thus all operations
are strictly causal. Fix the number of packets and the rate backoffs.
Use a sufficiently long reliable interference code from the sequence
approaching $(\gamma_i)$. We can restrict the message sets to the required
integer sizes without increasing average error. Indeed independent
uniform subsets of those sizes preserve the error on average.
Use the same block length $n$ for all other codes, with
$\lfloor n/k\rfloor$ uses per turn at the destination. The strict
rate margins allow for this rounding. Every codeword has energy at
most its length, even after an error.

Use the same messages and noises in an experiment in which the relays
always forward the correct indices. A first error in the actual
network is also an error in this experiment. For a fixed number of
packets the sum of the error probabilities in the experiment tends
to zero along the chosen lengths. We can now increase
the number of packets to make the five extra intervals negligible
and let the backoffs tend to zero.

\subsection{What the two relays have in common}

If two relays send independent centered signals of power one over
links of gain $a/2$, the received signal power is $a^2/2$. If they
send the same word it is $a^2$. The closer the rate is to the
capacity at this full power, the less the transmitted words can
differ. We quantify this for a single observation at $D_i$.

\begin{lemma}\label{lem:predict}
Let $H,U\in\R^n$ have expected squared norms at most $n$ and let
$N$ be an independent standard Gaussian vector. For $0<a\le1$ put
\[
 D=\tfrac a2(H+U)+N,\qquad d=\tfrac12\log(1+a^2),\qquad
 \delta=d-\frac{h(D)-h(N)}n .
\]
Then $\delta\ge0$ and
\[
 \max\{h(D\mid H),h(D\mid U)\}-h(N)\le 2n\delta,
 \qquad n(d-5\delta)\le I(H;U).
\]
\end{lemma}

\begin{proof}
Put $e=a^2\E\|H-U\|^2/(4n)$. By the parallelogram identity the
signal in $D$ has power at most $a^2-e$. Gaussian maximal entropy
therefore gives
\[
 \delta\ge\tfrac12\log\frac{1+a^2}{1+a^2-e}
       \ge\frac{e}{2(1+a^2)}\ge\frac e4 .
\]
Given $H$, predict $D$ by $aH$. The error has power $1+e$, so
$h(D\mid H)-h(N)\le(n/2)\log(1+e)\le 2n\delta$.
The same holds given $U$. Since $h(D\mid H,U)=h(N)$, the chain
rule gives
\[
 h(D)-h(N)=I(H;D)+I(U;D\mid H)
 \le I(H;U)+I(H;D\mid U)+I(U;D\mid H).
\]
The last two terms are each at most $2n\delta$.
\end{proof}

Now consider any network code of length $n$, message set $\mathcal M$
and error probability $p_e$. Put
\[
 R=\frac{(1-p_e)\log|\mathcal M|-\log 2}{n}.
\]
Let $M$ consist of the message, the source's private randomness
and the noises and private randomness of all the $R_i$. Take $A_i$
to be the observation at $P_i$ together with the private randomness
of $P_i$ and the noise and private randomness of $E_i$. Thus $A_i$
determines the input to the interference channel. All information
from the source passes through $A$. Given $M$ the labels are
independent, and each $I(M;A_i)$ is at most $nd_i$ by the Gaussian
link bound. Fano's inequality and the chain rule for relative entropy
give
\[
 nR\le I(M;A)=\sum_i I(M;A_i)-\TC(A)\le nS-\TC(A).
\]
In particular, the transmission to $P_i$ counts only once even though
$P_i$ can pass its information to two relays.

Write $H_i,U_i$ also for the transmitted words and $D_i$ for the
observation with noise $N_i$. Let $\delta_i$ be as in
Lemma~\ref{lem:predict} with $a=h_i$, and put $\delta=\sum_i\delta_i$.
All the $N_i$ are independent of the inputs to this layer. Giving the
destination all the $D_i$ and using subadditivity gives
\[
 nR\le\sum_i [h(D_i)-h(N_i)]=n(S-\delta).
\]
The relay $H_i$ uses only $A_i$ and fresh private variables.
The relay $U_i$ uses only its observation $V_i$ and private randomness.
Thus $H_i,A_i,V_i,U_i$ form a Markov chain in that order, even when
the labels are dependent. Lemma~\ref{lem:predict} now gives
\[
 n(S-5\delta)\le\sum_i I(H_i;U_i)\le\sum_i I(A_i;V_i).
\]
If the machine never halts, apply~\eqref{eq:gates-gap} with the
expected powers of the original code. Since both $\delta$ and $\TC(A)/n$ are at
most $S-R$, we have
\[
 (5+K)(S-R)\ge 5\delta+K\TC(A)/n
       \ge S-C_*+\varepsilon k\ge(\varepsilon-\theta)k .
\]
This proves~\eqref{eq:gates-answer} by taking reliable codes.

\subsection{The cut-set bound}

The cut just before the $D_i$ has value at most $S$ for every joint
input law, by the same power bound as in Lemma~\ref{lem:predict}.
For the reverse inequality we use one joint law for all cuts.
Take independent standard Gaussian transmissions except that $H_i$
and $U_i$ transmit the same Gaussian for each $i$.

Call the source side of a cut the left side. We condition on all
right inputs. If some $R_i$ is on the right, its observation alone
gives more than $S$. The same holds for the destination's observation
if some $D_i$ is on the left. Otherwise all $R_i$ are on the left
and all $D_i$ on the right. Select one right observation per user
by taking the first applicable row of the table.
\[
 \begin{array}{ll}
  \text{Position of the relays} & \text{Observation}\\ \midrule
  P_i\text{ on the right} & P_i\\
  E_i\text{ or }H_i\text{ on the right} & \text{one of these on the right}\\
  U_i\text{ on the left} & D_i\\
  U_i\text{ on the right} & U_i
 \end{array}
\]
In the first three rows the selected observation contributes $d_i$.
These observations use disjoint groups of inputs independent of
all the interference inputs. In particular we count $D_i$ only
when both members of the identical pair are on the left.

It remains to bound the joint contribution of the selected
interference outputs. At every graph vertex the two senders have
the same respective powers $p,q$ before normalization. Let
$\rho=1/L$ be the common rank fraction. The two signal-to-noise
ratios in~\eqref{eq:rates} are $x=p/(\rho r)$ and $y=q/(1-\rho)$.
Write $\ell_v$ for the indegree of vertex $v$. With independent Gaussian
inputs, the rate for the first sender treating all others as noise
and the rate for the second given all first senders satisfy
\begin{equation}\label{eq:gates-margins}
 \begin{aligned}
 \tfrac12\log\left(1+\frac{p}{r+tq+t\xi \ell_v p}\right)
     &>\tfrac{\rho}{2}\log(1+x),\\
 \tfrac12\log(1+q)&>\tfrac{1-\rho}{2}\log(1+y).
 \end{aligned}
\end{equation}
Indeed $\log(1+bu)>b\log(1+u)$ for $0<b<1$ and $u>0$ by strict
concavity. For $b=\rho,1-\rho$ the margin has a positive minimum
on $T/2\le u\le 2T$. Both $x,y$ lie in this interval. Since $\ell_v$
is bounded and $r$ tends to one as $t$ tends to zero, we can take
$t$ small enough for the first inequality uniformly in the graph.

Expand the cut information for these outputs first in the left
inputs of the first type and then in those of the second type.
Each term for a selected sender is at least the information in its
own observation. Indeed the inputs of all senders are independent,
so conditioning on other inputs can only increase this information.
For the second type all first inputs are now known. Thus each selected
output accounts for at least its target rate by~\eqref{eq:gates-margins},
and hence for at least $d_i$. Every cut has value at least $S$.

The additional restrictions on $t$ are strict, so we can still
make all the gains in~\eqref{eq:physical} dyadic. Together with
$h_i$ and $h_i/2$ they belong to a fixed finite subset of $(0,1)$.

\subsection{Bounded gains}

Only the two ends of the network use large gains. Replace the links
from $\mathsf s$ to the $R_i$ by a layer of $m=2^k+4$ relays.
Each receives from $\mathsf s$ and sends to every $R_i$. Add a
second such layer in place of the links from the $D_i$ to
$\mathsf t$. Each relay in it receives from every $D_i$ and sends
to $\mathsf t$. All new gains are one.

Each new relay forwards half its observation one interval later.
There is a single transmitter at the entrance to each layer
at any one time, since the $D_i$ take turns. The signal gains add
to $m/2$, and the noise variance at an output is $1+m/4$. Thus the
signal-to-noise ratio is
\[
 \frac{m^2}{m+4}>2^k .
\]
This suffices for both ends. The $R_i$ can have correlated noises,
but we need only a union bound over their errors.
To enforce the power constraint on every realization, a relay sends
zero if the word it would forward has norm above $\sqrt n$.
For fresh standard Gaussian noise $Z$ we have
$\Pr\{\|x+Z\|>2\sqrt n\}\to0$ uniformly in $\|x\|\le\sqrt n$, by
concentration of $\|Z\|^2/n$ and $\langle x,Z\rangle/n$. Include this event in the first-error bound
for the fixed network.

The first layer is upstream of the $P_i$ and the second downstream
of the $D_i$. Including the first layer's randomness in $M$ leaves
both converse bounds unchanged. For the cut-set bound use independent
standard Gaussian transmissions at the added relays. If some $R_i$
is on the right and $j$ first-layer relays are on the right, those
relays and $R_i$ together contribute
\[
 \tfrac12\log(1+j)+\tfrac12\log(1+m-j)
 \ge\tfrac12\log(1+m)>S .
\]
The two terms use independent inputs. If some $D_i$ is on the left,
the right relays of the second layer and the destination give at
least the same bound. The earlier argument applies to all remaining cuts.
The cut before the $D_i$ still gives $S$.

The original network had $6k+2$ nodes. With the new layers it has
$2m+6k+2$ nodes and gains in a fixed finite dyadic subset of $[0,1]$.
The same gap $\varepsilon_{\rm net} k$ is linear in the original size and
logarithmic in the new size.

\subsection{An arbitrary bound on the gains}

Fix a computable integer bound $G(N)\ge1$ as in
Theorem~\ref{thm:gap}. We prove the lower bound with
$F(N)=\min\{N,\lceil\log_2(1+NG(N)^2)\rceil\}$.
Start with $k_0$ users from Proposition~\ref{prop:gap}. We can take
any number of disjoint copies of their interference channel.
The same codes work in parallel, and~\eqref{eq:gates-gap} adds over
copies because total correlation dominates the sum of the total
correlations within disjoint groups.

Choose $N$ as large as desired with $F(N)\ge32k_0$. This search
terminates even if $G$ oscillates since $F(N)\ge\log_2(1+N)$.
Choose the number of copies to give
\[
 k=k_0\left\lfloor\frac{F(N)}{16k_0}\right\rfloor,
 \qquad \frac{F(N)}{32}\le k\le\frac{F(N)}{16}.
\]
If $G(N)\ge 2^{\lceil k/2\rceil}$, the original network has at most
$N$ nodes. Otherwise $16k\le F(N)\le\log_2 N+k+3$, so even the
network with two extra layers fits in $N$ nodes.

If there are spare nodes, replace the link $P_1$ to $H_1$ by parallel
paths of length two, one through each spare node. Both hops have
gain $h_1$. All new relays can decode the index, and one forwards
it while $H_1$ would otherwise wait. Their independent noises and
randomness can be included in $A_1$ without changing the total correlation. For the cut argument,
when $P_1$ is on the left and $H_1$ on the right, use the observation
at any new relay on the right. If all are on the left, the observation
at $H_1$ gives at least $d_1$. Thus the depth stays bounded and
both~\eqref{eq:gates-answer} and the cut-set value $S$ are unchanged.

In bits per use the cut-set bound is $S_2=S/\log 2$ and the
separation is at least $\varepsilon_{\rm net} F(N)/(32\log 2)$.
Fix a positive rational $a<\varepsilon_{\rm net}/(96\log 2)$.
Suppose an algorithm had error at most $aF(N)$ for every $N\ge N_0$.
Search only over $N\ge N_0$. Compute $S_2$ to within $aF(N)/4$.
Its estimate exceeds the capacity estimate by more than $3aF(N)/2$
exactly when the machine never halts, since in that case the gap is
greater than $3aF(N)$. This would decide halting. The same $a$
works for every $G$.

\section{An exact capacity for one message}\label{sec:exact}

In the halting case the interference channel in Figure~\ref{fig:relay}
supports the rates $\gamma_i$ in closure. We chose the capacity $d_i$ of
the combined link to $D_i$ just below $\gamma_i$, so the two relays
can send the same word at rates approaching $d_i$. We now want the
capacity to depend strictly on $C=\sum_i\gamma_i$, even when we
cannot compute the individual rates.

We choose a combined link of capacity $d$ \emph{above} every
$\gamma_i$. The relay that decodes the interference channel must now
learn an extra $d-\gamma_i$ nats per use to agree with its partner.
We give it this information over links that also carry data to the
destination. The larger $C$ is, the more we can send to the destination.

\begin{proposition}\label{prop:exact}
Fix $k\ge1$, $0<T<1/(40k)$, $0\le C_0\le 3kT/4$ and $0\le K<\infty$.
On a neighborhood of $C_0$ there is a computable analytic function
$U$ with $U'>0$ and $0<U(C)=O(k^2T)$ for which the following holds.

Let a rational scalar Gaussian interference channel with $k$ users
admit rates $(\gamma_i)_{i=1}^k$ in its closed region with power at
most one on every codeword. Suppose $0<\gamma_i<3T/4$ and
$C=\sum_i\gamma_i$ is in this neighborhood. Assume that
\begin{equation}\label{eq:exact-core}
 \sum_i I(A_i;V_i)\le nC+K\TC(A_1,\ldots,A_k)
\end{equation}
at every length $n$ whenever the input labels $(A_i)$ are jointly
independent of the channel noises and each transmitted word is a
function of its own label with expected energy at most $n$. Here
$V_i$ is the intended output of user $i$.

For every positive dyadic $g$ there is a one-message relay network
of capacity
\[
           U(C)+D(g),\qquad D(g)=\tfrac12\log(1+g^2).
\]
Omitting the branch of gain $g$ gives capacity $U(C)$.
For fixed $k$ and fixed positions of the nonzero interference gains,
the edges are the same for all $T,C_0,K$. All added gains can be
positive dyadics.
\end{proposition}

\subsection{The network}

Arrange $m$ copies of the interference channel in rows, with
one column per user. In row $t$ and column $i$ we have a cell
$(t,i)$. We take $m=k$ because in the converse we will count each
column bound once per row and each row bound once per column.
In each cell we
use two Gaussian links of positive dyadic gains $e$ and $d_g$, with capacities
$a=\tfrac12\log(1+e^2)$ and $d=\tfrac12\log(1+d_g^2)$ in $(T,2T)$.
Put
\[
 S=mk(a+d),\qquad G=kd-C,\qquad G_0=kd-C_0 .
\]
We also use one common link of gain $b$ and capacity
$w=\tfrac12\log(1+b^2)$. We will choose $b$ and two other positive
gains $\lambda,\mu$ below.

The links of capacities $a,d$ have receiving relays $A_{ti},B_{ti}$
in each cell. The common link has receiving relay $W$. The source
broadcasts the entire message to the $2mk+1$ separate transmitters
of these links. Each receiving relay gets one noisy observation and
can broadcast a decoded index to several relays. We use its letter
also for its observation. All connections for which we give no gain
have sufficiently large positive integer gains.

The encoder of user $i$ in copy $t$ receives only $A_{ti}$.
Relays $H_{ti}$ and $L_{ti}$ each receive $A_{ti},B_{ti}$.
The relay transmitting $X$ receives all the $B$'s and $W$, while the
one transmitting $Y$ receives only $W$. Relay $J$ receives $\lambda X$
and a broadcast from $W$ in the same observation. Relay $U_{ti}$ receives
its intended interference channel output $V_{ti}$ with the broadcasts
from $W,J$ and all $B_{si}$ for $s\ne t$ added to it. Each observation
contains one independent standard Gaussian noise.

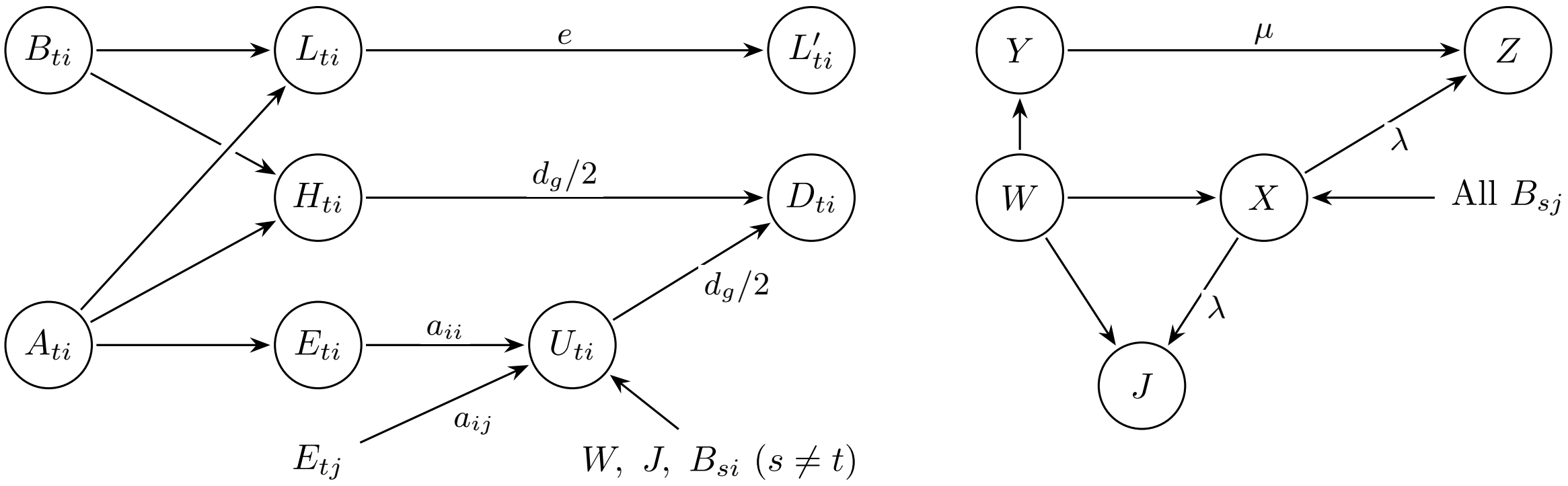
\begin{figure}[htbp]
\centering
\begin{tikzpicture}[x=1cm,y=1cm,>=Stealth,
  station/.style={circle,draw,line width=.58pt,minimum size=8.5mm,inner sep=0pt,fill=white},
  route/.style={->,line width=.6pt,shorten >=1pt,shorten <=1pt},
  rate/.style={fill=white,inner sep=1.5pt,font=\small}]
\node[station] (a) at (0,0) {$A_{ti}$};
\node[station] (b) at (0,2.9) {$B_{ti}$};
\node[station] (h) at (2.65,1.45) {$H_{ti}$};
\node[station] (l) at (2.65,2.9) {$L_{ti}$};
\node[station] (e) at (2.65,0) {$E_{ti}$};
\node[station] (u) at (5.15,0) {$U_{ti}$};
\node[station] (d) at (7.5,1.45) {$D_{ti}$};
\node[station] (lp) at (7.5,2.9) {$L'_{ti}$};
\draw[route] (b)--(l);
\draw[route] (a)--(h);
\draw[route] (b)--(h);
\draw[route,preaction={draw,white,line width=4.5pt,-}] (a)--(l);
\draw[route] (a)--(e);
\draw[route] (e)--node[rate,above]{$a_{ii}$}(u);
\draw[route] (h)--node[rate,above]{$d_g/2$}(d);
\draw[route] (u)--node[pos=.55,rate,below right=-1pt]{$d_g/2$}(d);
\draw[route] (l)--node[rate,above]{$e$}(lp);
\node (others) at (2.65,-1.15) {$E_{tj}$};
\draw[route] (others)--node[rate,below right=1pt]{$a_{ij}$}(u);
\node (rest) at (6.6,-1.15) {$W,\ J,\ B_{si}\ (s\ne t)$};
\draw[route] (rest)--(u);
\node[station] (w) at (9.55,1.45) {$W$};
\node[station] (y) at (9.55,2.9) {$Y$};
\node[station] (x) at (11.95,1.45) {$X$};
\node[station] (j) at (10.75,-.4) {$J$};
\node[station] (z) at (14.35,2.9) {$Z$};
\node (allb) at (14.35,1.45) {All $B_{sj}$};
\draw[route] (w)--(y);
\draw[route] (w)--(x);
\draw[route] (w)--(j);
\draw[route] (allb)--(x);
\draw[route] (x)--node[rate,below right=-1pt]{$\lambda$}(j);
\draw[route] (x)--node[rate,below right=-1pt]{$\lambda$}(z);
\draw[route] (y)--node[rate,above]{$\mu$}(z);
\end{tikzpicture}
\caption{One cell (left) and the shared relays (right). The encoder
$E_{ti}$ sends to $U_{ti}$ with gain $a_{ii}$. As in
Figure~\ref{fig:relay}, we show a possible interfering signal from
another encoder $E_{tj}$ in the same row. Relay $U_{ti}$ receives
the broadcasts from every $B$ in its column except its own $B_{ti}$.
All $B$ relays in the network transmit to $X$. Each group of incoming
arrows at a relay gives one noisy sum. Unlabeled gains are large.
We omit the initial links and the links to the destination.}
\label{fig:cell}
\end{figure}

The destination receives data from separate relays with observations
\[
 D_{ti}=d_g(H_{ti}+U_{ti})/2+N_{ti},\qquad
 L'_{ti}=eL_{ti}+N'_{ti},\qquad Z=\lambda X+\mu Y+N_Z ,
\]
where a relay on the right denotes its transmitted word. There is only
one $Z$ relay. All these relays transmit to the same scalar destination.
Figure~\ref{fig:cell} shows how the relays are connected.
These are all the links, apart from the optional branch.

\subsection{One parity for each column}

Split the source message into independent binary strings. We describe
their limiting rates in nats. In each cell send $\gamma_i$ through $A_{ti}$
to the interference encoder and $d-\gamma_i$ through $B_{ti}$ as a string
$F_{ti}$. Fill the unused rates $a-\gamma_i$ and $\gamma_i$ on these two links
with separate data for $L_{ti}$. Relay $H_{ti}$ thus knows the rate-$d$
message consisting of the interference index and $F_{ti}$. Relay $U_{ti}$
can decode the index. To recover $F_{ti}$ it knows the other strings in
column $i$ and needs only their sum with $F_{ti}$ modulo two. Concatenate
these sums over the $k$ columns to obtain a string $F$ of rate $G$.

For example, with two copies the first relay in a column knows
$F_{2i}$ and the second knows $F_{1i}$. Given $F_{1i}\oplus F_{2i}$,
both can recover their missing string. The same calculation works
with any number of copies. Although we have $m$ copies, the required
rate is $G$, not $mG$.

\subsection{Two uses of the same transmission}

We send part of $F$ directly through $W$. Write the rest as $F_1$.
Each $U_{ti}$ will know a fresh message $M_1$ of the same length
through $W$. The destination can recover $F_1$ from the messages
carried by the $D_{ti}$. Thus one transmission of $F_1\oplus M_1$
can give the relays $F_1$ and the destination $M_1$.

After subtraction of the broadcast from $W$, relay $J$ observes
$\lambda X$ plus noise. The relay at $Z$ observes $\lambda X+\mu Y$
plus noise. If $X$ uses a fraction $p$ of its power for the binary
sum and the rest for a copy of the signal sent by $Y$, the two
relevant rates are
\[
 j(p)=\tfrac12\log(1+\lambda^2p),\qquad
 f(p)=\tfrac12\log(1+\lambda^2+\mu^2+2\lambda\mu\sqrt{1-p}).
\]
We will send the sum at rate $j(p)$ and both signals together at
rate $f(p)$ to $Z$. The common link must then carry $G-j(p)$ of
the parity data and $f(p)$ of fresh data. We choose the split $p_*$
to use its entire capacity. Our proposed value for the relay network
without the extra branch is
\begin{equation}\label{eq:exact-root}
 U(C)=S+f(p_*),\qquad j(p_*)+w-f(p_*)=G,\qquad 0<j(p_*)<G.
\end{equation}
We first describe the code assuming an interior solution.

Put $j=j(p_*)$ and $f=f(p_*)$. Divide $F$ into $F_0,F_1$ of rates
$G-j,j$. Take independent fresh messages $M_1,Q$ of rates $j,f-j$.
The common link sends $(F_0,M_1,Q)$, of total rate $G+f-j=w$.
The relay sending $X$ knows $F$ from the $B$'s. It sends
$P=F_1\oplus M_1$ so that the relays with $M_1$ can recover $F_1$
and the destination with $F_1$ can recover $M_1$. With independent
unit-variance Gaussian codebooks $x,y$ transmit
\[
 X=\sqrt{p_*}\,x(P)+\sqrt{1-p_*}\,y(Q),\qquad Y=y(Q).
\]
Relay $J$ knows $Q$, subtracts its signal and decodes $P$. The relay
at $Z$ decodes $Q$ first, treating the independent word $x(P)$ as
noise. Its rate ceiling is
\[
 \tfrac12\log\left(1+\frac{(\lambda\sqrt{1-p_*}+\mu)^2}
                                {1+\lambda^2p_*}\right)=f-j .
\]
The relay at $Z$ then decodes $P$ at the same ceiling $j$ as relay $J$. Each $U_{ti}$
can now recover $F$ from $W,J$ and send the same word as $H_{ti}$.
Hence $D_{ti}$ and $L'_{ti}$ convey rates $d$ and $a$. From these
messages the destination calculates $F_1$, so $P$ also gives it $M_1$.
It receives $S+f$ in total.

\subsection{Power and timing}

Take rates $a'<a,d'<d$ and core rates $r_i<\gamma_i$ approaching their
limits. Use integer lengths obtained by rounding down $na'/\log 2$,
$nd'/\log 2$ and $nr_i/\log 2$ and taking differences. The strings
in a column have equal lengths. Take a rate just below $j$ for $P,M_1$
and one below $f-j$ for $Q$. Make the latter reduction larger than the
change in the rate of $F$ and the rounding errors. This leaves strict
slack at $W$ and $F_0$ still has positive length. Scale the two Gaussian
codebooks down by a fraction small enough to preserve the strict rate inequalities.
The expected decoding errors tend to zero by Gaussian random coding.
In the first decoding step at $Z$, averaging over the independent codebook
$x$ gives exactly Gaussian noise. Replace every transmitted word of
energy above $n$ by zero. The intended $X,Y$ words exceed this limit with
vanishing probability in the ensemble. The same argument applies to
the ordinary Gaussian links. We may therefore fix deterministic codebooks
obeying the energy bound even after earlier errors.

All large gains can be finite positive integers. For a common upper
bound $B$ on the rates sent over these links, take $0<\zeta<\exp(-B)$.
A maximal $\zeta\sqrt n$-separated set in the ball of radius $\sqrt n$
has at least $\zeta^{-n}$ points by covering volume. At each receiver,
choose the large gains in reverse decoding order. Each gain times
$\zeta$ must exceed $2(2+\sum_l |h_l|)$, where the sum runs over
all signals left after that decoding step. Nearest-neighbor decoding
and subtraction then work whenever the noise norm is at most
$2\sqrt n$. This holds for every combination of bounded incoming words.
On correct subtraction the residuals at $U_{ti}$ and $J$ contain
the original Gaussian noises. We bound the probability of a decoding
error in these residuals without conditioning on correct subtraction.
We can choose the large gains from upper bounds on the interference
gains and the total rate.

Use successive blocks of $n$ channel uses. For a packet sent by the
source in block zero, the initial transmitters use block one and
$A,B,W$ broadcast in block two. The core encoders and $X,Y$ transmit
in block three. Relay $J$ broadcasts in block four, $H,U,L$ transmit
in block five, and the final relays send to the destination in block
six. Other packets follow at intervals of one block. For example, $J$
removes the concurrent broadcast from $W$ and uses the stored $Q$
from block two. Likewise, in block three each $U_{ti}$ subtracts the concurrent
broadcasts for other packets and stores $V_{ti}$. To recover its own
packet it uses the broadcasts from block two and the transmission of
$J$ in block four. In blocks two and four the same large gains
allow $U_{ti}$ to decode the broadcasts in the presence of the
other packets. The destination separates the transmissions in
block six by the same rule. Table~\ref{tab:messages} gives the
resulting schedule.

\begin{table}[htbp]
\centering
\caption{Transmissions for one packet after successful decoding of
the preceding blocks. The source sends the packet in block zero.
The initial transmitters send their respective indices in block one.}
\label{tab:messages}
\small\par\medskip
\begin{tabular}{clll}
\toprule
Block & Relay & Available data for this packet & Transmission\\
\midrule
2 & $A_{ti},B_{ti}$ & Own incoming index & Broadcast of that index\\
2 & $W$ & $F_0,M_1,Q$ & Broadcast of all three strings\\
3 & Encoder $(t,i)$ & Index from $A_{ti}$ & Interference codeword\\
3 & $X$ & All $B$ indices and $W$ & Superposition of $x(P)$ and $y(Q)$\\
3 & $Y$ & $W$ & $y(Q)$\\
4 & $J$ & Stored $Q$ and $\lambda X+N_J$ after subtraction & Broadcast of $P$\\
5 & $H_{ti}$ & $A_{ti},B_{ti}$ & Word for index and $F_{ti}$\\
5 & $U_{ti}$ & $V_{ti}$, other $B$'s in column $i$, $W,J$ & Same word as $H_{ti}$\\
5 & $L_{ti}$ & Remaining data from $A_{ti},B_{ti}$ & Word of rate approaching $a$\\
6 & $D_{ti}$ & Interference index and $F_{ti}$ & Both strings to the destination\\
6 & $L'_{ti}$ & Data from $L_{ti}$ & Remaining data to the destination\\
6 & $Z$ & $Q,P$ from block three & Both strings to the destination\\
\bottomrule
\end{tabular}
\end{table}

As in Section~\ref{sec:gates}, fix the number of packets and the error
tolerance first. Choose one sufficiently long reliable interference
code, restrict each alphabet by averaging over subsets and use its
length on all the other links. In bounding the first error, evaluate
each decoder with the original messages and noises and all preceding
indices correct. Count failures to subtract broadcasts separately.
Let the error and the rate reductions tend to zero and the number of
packets tend to infinity. With $B$ packets, the factor $B/(B+6)$ in the rate tends to one.

\subsection{Converse}

Consider arbitrary relay operations over $n$ uses. Let $M$ include the
message, the source randomness and all noises and coins through the
initial transmitters. Given $M$, the observations $A,B,W$ are independent.
Append each relay's private forwarding seed to its observation and the
local noise and seed at the corresponding core encoder to each $A_{ti}$.
Write $J$ for $\lambda X+N_J$ with the forwarding seed appended. Given
$W$, this determines the actual broadcast from $J$. Use the Fano bound
$R=((1-p_e)\log|\mathcal M|-\log 2)/n$ as in Section~\ref{sec:gates}
and put
\[
 p=\frac1n\E\|X-\E[X\mid W]\|^2,\qquad
 T_1=\frac{\TC(A,B,W)}n,\qquad
 T_2=\frac{\TC(A,B,(W,J))}n .
\]
In total correlations we count
every entry of $A,B$ separately and group $W,J$ only in $T_2$.

The initial observations and the link to $J$ give
\begin{equation}\label{eq:exact-entrance}
 R\le S+w-T_1,\qquad T_2-T_1=I(A,B;J\mid W)/n\le j(p).
\end{equation}
Indeed, $nR\le I(M;A,B,W)$, which by conditional independence equals
the sum of the individual mutual informations with $M$ less $nT_1$.
For the second bound use the Gaussian
entropy maximum conditional on $W$ and average the residual power.
Also $X$ and $Y$ are independent given $W$, so
$\E\langle X,Y\rangle\le n\sqrt{1-p}$ by Cauchy--Schwarz.
Thus $h(Z)-h(N_Z)\le nf(p)$.

Put
\[
 \delta_{ti}=d-\frac{h(D_{ti})-h(N_{ti})}{n},\qquad
 \delta=\sum_{t,i}\delta_{ti},\qquad \Delta=S+f(p)-R .
\]
Giving the destination all the final observations yields
$0\le\delta\le\Delta$. Since $d_g<1$, Lemma~\ref{lem:predict} gives
\begin{equation}\label{eq:exact-predict}
 h(D_{ti}\mid H_{ti})-h(N_{ti})\le 2n\delta_{ti},\qquad
 n(d-5\delta_{ti})\le I(H_{ti};U_{ti}).
\end{equation}

The first bound in~\eqref{eq:exact-entrance} allows $T_1$ to be
as large as $w-f(p_*)=G-j(p_*)>0$ even at the proposed rate.
Indeed, $W$ carries part of the parity of the $B$ messages.
To use~\eqref{eq:exact-core} we need a bound on the dependence among
the interference inputs alone that tends to zero with $\Delta$.

Give the destination $A,B,H,L$
as well as the final observations. Since $H,L$ have only $A,B$ and
fresh private randomness, $I(M;H,L\mid A,B)=0$. Given $L$, the
observations $L'$ convey no further information. Given $H$, the first
inequality in~\eqref{eq:exact-predict} bounds the contribution from $D$.
Indeed, conditional subadditivity bounds the joint output entropy from
above. Given also $M$, it is at least the joint entropy of the final
noises, as we see by conditioning further on all final inputs. Hence
\begin{align*}
 nR &\le I(M;A,B,H,L,D,L',Z)\\
    &\le I(M;A,B)+2n\delta+nf(p)\\
    &\le nS-\TC(A,B)+2n\delta+nf(p).
\end{align*}
Consequently
\begin{equation}\label{eq:exact-third}
 \TC(A,B)/n\le \Delta+2\delta\le 3\Delta .
\end{equation}

Write $A_t$ for row $t$, $E=(B,W,J)$ and
$O_{ti}=(W,J,(B_{si})_{s\ne t})$. Apart from private randomness,
the two relays in a cell have access to $(A_{ti},B_{ti})$ and
$(V_{ti},O_{ti})$, respectively. Hence
\begin{align*}
 I(H_{ti};U_{ti})&\le I(A_{ti},B_{ti};V_{ti},O_{ti})\\
 &\le I(B_{ti};O_{ti})+I(A_{ti};E)+I(A_{ti},E;V_{ti})\\
 &= I(B_{ti};O_{ti})+I(A_{ti};V_{ti})+I(E;A_{ti},V_{ti})\\
 &\le I(B_{ti};O_{ti})+I(A_{ti};V_{ti})+I(A_t;E).
\end{align*}
For the second inequality, expand first in $O_{ti}$ and use that $E$
contains both $B_{ti}$ and $O_{ti}$. The last step uses the Markov chain
$E\to A_t\to(A_{ti},V_{ti})$.

Each $I(B_{ti};O_{ti})$ is bounded by the total correlation of column
$i$ of $B$ and the pair $(W,J)$. The sum of these column bounds,
one per column, is at most $\TC(B,(W,J))$ by conditional subadditivity
given $(W,J)$. Also
\[
 \TC(B,(W,J))+\sum_t I(A_t;E)\le nT_2,\qquad
 \sum_t\TC(A_t)\le\TC(A,B)
\]
by the chain rule. Each column bound occurs $m$ times and each row
bound $k$ times. Thus $m=k$ makes both multiplicities equal. Summing and applying
\eqref{eq:exact-core} separately in each row gives
\[
 n(mkd-5\delta)\le nmC+K\TC(A,B)+nmT_2 .
\]
We used only unconditional expected powers for the core words.
Write $\alpha=m/(m+5+3K)$. Substitution of~\eqref{eq:exact-entrance} and~\eqref{eq:exact-third}
now gives
\[
 m[G-w+f(p)-j(p)]\le(m+5+3K)\Delta .
\]
Thus $R\le S+f(p)-\alpha[G-w+f(p)-j(p)]_+$.
\subsection{Choice of the gains}

We can now specify the three gains. We want the last upper bound
to increase up to $p_*$ and decrease thereafter. Choose positive dyadics with
\[
 G_0<\lambda^2<1.1G_0,\qquad
 \frac{\mu}{\lambda}<\min\{1/10,\alpha/2\},\qquad
 |w-G_0-f(1/2)+j(1/2)|<G_0/100 .
\]
Here $0<G_0<1/20$. If $|C-C_0|<G_0/100$, the unique root in
\eqref{eq:exact-root} lies between $1/3$ and $2/3$, since
$j'>0.45G_0$ and $f$ decreases. Also $j(2/3)<0.37G_0$.
On $[0,2/3]$,
\begin{equation}\label{eq:exact-slope}
 |f'|/j'\le\sqrt{3}\,\mu/\lambda<\alpha .
\end{equation}
For larger $K$ we can take smaller $\mu$ and keep the number of copies
fixed. Monotone inversion computes $p_*$ from $C$ with the
chosen dyadics. The implicit function theorem gives
$U'(C)=-f'(p_*)/(j'(p_*)-f'(p_*))>0$. The stated size follows from
$S<4k^2T$ and $f(p_*)=O(G_0)$. We only use positivity of the derivative
at each fixed $T$.

The upper bound on $R$ increases up to $p_*$ by~\eqref{eq:exact-slope}.
Thereafter it decreases with $f$. Its maximum is $U(C)$, as required.

For the optional branch the source sends the complete message to
one more transmitter. A separate relay observes its signal at gain $g$
and forwards to the destination. Count this noisy observation at the
entrance and again in each of the two bounds using the final observations.
In each bound its contribution is at most $nD(g)$ by its fresh noise.
This replaces $S$ by $S+D(g)$ throughout the converse. Independent data
on the branch attain the increase. This proves Proposition~\ref{prop:exact}.

\section{From a set of ranks to an exact capacity}\label{sec:criterion}

Proposition~\ref{prop:exact} reduces our task to finding an
interference channel with the right sum capacity. We will choose
this sum by varying the powers on a fixed graph.
For this we use the extra vertices in
Lemma~\ref{lem:packing}. Let $\mathcal K\subset[0,1]^d$ be nonempty, compact
and convex and write $h_{\mathcal K}(s)=\max_{p\in\mathcal K}s\cdot p$.
Suppose that for each $p\in\mathcal K$ there are real projective
measurements whose selected normalized ranks tend to $p_j$
simultaneously with vanishing loss. Suppose also that every family
of real projective measurements satisfies
\begin{equation}\label{eq:support-input}
  \sum_j s_j\tau F_{b_j}
       \le h_{\mathcal K}(s)+C\|s\|_1\mathcal L(F)
       \qquad(s\ge0).
\end{equation}
We choose the direction $s$ by setting the
powers on the extra vertices.

\begin{proposition}\label{prop:prices}
Fix the graph of Lemma~\ref{lem:packing} for such a system.
Use $\rho_i=1/L$ and $a_i-b_i=\eta\in(0,\lambda/3)$ on $V_0$.
On $W_{\ell j}$ use $\rho_i=p_j/L$ and $a_i-b_i=s_j$, where
$p\in\mathcal K$ has positive coordinates, $s\ge0$ and
$s\cdot p=h_{\mathcal K}(s)$. If $\|s\|_1$ is sufficiently small
and the hypotheses of Lemma~\ref{lem:heat} hold, the rates
in~\eqref{eq:rates} are simultaneously achievable in closure.
Their sum $C_*$ equals the sum capacity and~\eqref{eq:labels} holds
with $b=0$.
\end{proposition}

\begin{proof}
The projections in~\eqref{eq:packing-lift} give the required limiting
ranks and vanishing overlaps. Conversely, by~\eqref{eq:packing-recovery}
and~\eqref{eq:support-input}, the additional terms in $B(P)$ sum to
at most $C'\|s\|_1 D(P)$. Take $C'\|s\|_1\le\eta$ and use~\eqref{eq:packing-identity}.
The remaining terms are at most $-\eta D(P)$. Thus $B(P)\le0$.
Apply~\eqref{eq:labels} and the subspace codes of
Section~\ref{sec:core}.
\end{proof}

Consider a program that lists rational points in the unit cube.
We will obtain every point of their closed convex hull as a limit of
normalized ranks, up to a common scale. For each nonnegative choice
of weights we will bound the weighted sum by the support function
of the scaled set plus the loss term in~\eqref{eq:support-input}.
Smaller ranks outside the set are harmless. We will place the outputs of many
programs at points of one convex set, each with its own supporting
direction. We can then select a program by changing the powers
while keeping the questions and the graph fixed.

To see the issue even in one dimension, let a program print
nondecreasing lower bounds on a number in $[0,1]$. A finite binary
prefix specifies a dyadic interval. We can wait until some printed
number belongs to it. This is a halting test, so we can express it by
a game. But we need to test prefixes of \emph{every} length with one
fixed finite system of questions. We first express the test for one
word by a short list of matrix equations. We then put the equations
for all lengths into matrices acting on successively smaller subspaces.

\section{Testing a word with a short list of equations}\label{sec:seed}

The game in Theorem~\ref{thm:games-j} can have exponentially many
questions and answers. To keep the number of equations polynomial
in the input length, we use one projection for each bit of an answer.
How do we specify which question the player is answering?

Following~\cite[Section~3]{SeedRegister}, we give each possible
random seed of the referee a matrix block. The blocks have equal
size, so the normalized trace averages over the referee's random
seed. Within each block we can test the two answers together.
Each player, however, receives only one question. That player's
answer projections must therefore agree in all blocks that give
the same question.

\begin{lemma}\label{lem:seed}
Fix a computably enumerable language $W$ of binary words. On unary
input $1^m$ we can print in polynomial time and logarithmic work
space a list of equations $f(T_1,\ldots,T_L)=0$ on projections.
Up to relabelling the variables, each $f$ belongs to a fixed finite
set of noncommutative polynomials with integer coefficients.
Each has degree at most three and uses at most four variables.
For a word $u$ of length $m$ add the equations
\[
                        T_i=u_i I,\qquad 1\le i\le m .
\]
If $u\in W$, the equations have an exact solution in real matrices of
some positive finite size. If $u\notin W$, then for any choice of
real or complex projections in positive finite dimension, some
residual has normalized Hilbert--Schmidt norm at least $1/p(m+2)$.
The polynomial $p$ depends only on the construction for $W$.
\end{lemma}

We adapt the proof of~\cite[Theorem~3.1]{SeedRegister} to the two
question sets of Theorem~\ref{thm:games-j}. We use projections for
all variables, including those for the permutations of the seed.

\subsection{Which seeds give the same question?}

In polynomial time we can construct a machine that writes $u$ and
runs a fixed procedure that halts exactly on words of $W$. We need two details of the construction
in Theorem~\ref{thm:games-j} beyond the winning probabilities.
Ji et~al.\ construct an indexed family of games for this machine
and evaluate it at one fixed index, independent of $u$ and $m$.
At that index the sampler and the decision procedure both run in
time polynomial in $m+2$, uniformly over their auxiliary
inputs~\cite[Lemma~12.5, (194)--(195), and proof of Theorem~12.6]{JNVWY}.
The questions $x(z),y(z)$ are computed from one uniform binary string
$z$ by a nine-stage sampler~\cite[Theorem~12.1, Figure~16 and
Definitions~4.17 and~5.31--5.33]{JNVWY}.

Fix one player. At each stage the previous outputs determine a block
of seed coordinates and a binary linear map on that
block~\cite[Lemma~4.6 and Definition~4.14]{JNVWY}. The output occupies
the same coordinates in the question. The blocks are disjoint and
exhaust the seed. We can recover them from the question alone.
We know the first block, so we can read its output, which tells us
where to read the next one, and so on. Thus the set of seeds giving
a question, its \emph{fibre}, is a product of affine solution sets,
one per block.

To move between seeds in a fibre we need a basis of each kernel.
We can query the sampler for the previous outputs, the indicator of
the next block and the image of any vector in that block. Since the
indicator has one entry per seed bit, the seed length is polynomially
bounded. We pad the seed to a common length $r=r(m)$ by adding unused
bits to the first block with zero output.

We compute each basis by querying the images of the coordinate
vectors and using binary elimination in a fixed order. Extend the
vectors by zero outside their block and pad each basis with zero
vectors to length $r$. Write $w_\gamma(z)$ for the resulting vectors,
where $\gamma$ specifies the player, stage and position in the list.
On each fibre for that player the vectors are constant and span its
direction space. Even if we change any subset of the bits in the
current block, its vectors stay the same since the earlier outputs
do not change.

We also need a common answer length. In~\cite[Definition~5.33]{JNVWY}
the maximum length is the worst running time $t$ of the decision
procedure at this index. Given a polynomial bound $h=h(m)$ on $t$,
we use $h$ bits for the answer and $\lceil\log_2(h+1)\rceil$ bits
for its length. We read an invalid length as zero and run the decision
procedure on the decoded strings.
Truncating either decoded string to its first $t$ bits cannot affect
the decision. In the tape encoding of~\cite[Section~3.1]{JNVWY} each
bit occupies two cells before the end marker, so even the first cell
changed by truncation lies beyond the reach of the head in $t$ steps.
Thus we can group outcomes by their truncated answers without
changing the score. Conversely every legal answer has an encoding.

\subsection{Equations for the seed and the answers}

A reflection is a self-adjoint unitary. We write each reflection as
$I-2T$ for a projection variable $T$. To distinguish the seed blocks
and move between them we use reflections $Z_i,X_i$ with the Pauli
relations
\begin{equation}\label{eq:seed-pauli}
 [Z_i,Z_j]=[X_i,X_j]=0,\qquad
 X_iZ_j=(-1)^{\mathbf 1_{\{i=j\}}}Z_jX_i,\qquad 1\le i,j\le r .
\end{equation}
In the intended solution $Z_i$ has sign $(-1)^{z_i}$ on block $z$
and $X_i$ flips bit $i$. Thus the projection for $Z_i$ gives bit $z_i$.

We use one projection for each bit of the two encoded answers.
A Boolean circuit computes the referee's decision from the word,
seed and answers. A second circuit computes all bits $C_{\gamma i}$
of $w_\gamma(z)$ from the word and seed alone. Both computations
include the construction of the game from the word. Represent each
wire by a projection and require the input bits, seed bits, answer
bits and circuit wires to commute in pairs. Use $0,I,I-P,PQ$
for the constants, negation and conjunction, with one equation per
gate. Set the decision bit equal to $I$.

To impose agreement on a fibre we translate the seed by each
$w_\gamma(z)$. For each $\gamma$ introduce reflections
$L_{\gamma i}$ and impose
\begin{equation}\label{eq:seed-translate}
 L_{\gamma 0}=I,\qquad
 L_{\gamma i}=(I-C_{\gamma i}+X_iC_{\gamma i})L_{\gamma,i-1},\qquad
 [L_{\gamma r},P]=0 ,
\end{equation}
where $1\le i\le r$ and $P$ ranges over the answer bits of that
player. In the seed register the partial product flips coordinate
$j$ precisely when $j\le i$ and $w_\gamma(z)_j=1$. These flips leave
the choice of vector unchanged, so applying the partial product
twice restores the seed. Thus each intermediate permutation is a
reflection. The question can change at an intermediate step, but
the full product adds a kernel vector and preserves the question.

The middle equation in~\eqref{eq:seed-translate} uses four projections
and has degree three after substitution of the reflections. All
other equations have degree at most two. To print them from $1^m$
we leave the word bits as inputs. For the two polynomial-time
computations we use fixed single-tape machines with designated output
cells. After halting each machine keeps its configuration. We print
a circuit for each successive configuration up to the polynomial
time bound. Each cell, including a possible head and state, depends
on three adjacent cells at the preceding time. Time, position and
gate indices need only logarithmic space, as do the loops that print
the commutators and~\eqref{eq:seed-translate}.

If $u\in W$, take a copy of the space in~\eqref{eq:games-joint} for
each seed $z$ and use the two measurements for $x(z),y(z)$ there.
Encode each outcome and sum the projections over outcomes with a
given bit equal to one. The sums commute on this block, so we can
evaluate both circuits in a joint eigenbasis. Every joint outcome
with nonzero projection wins. Since the controls are scalar on each
block and the full permutation preserves the player's question, the
last commutator in~\eqref{eq:seed-translate} vanishes. This gives
the required real solution.

\subsection{Rounding the projections}

To recover equal seed blocks and commuting bits from approximate
equations we use the finite-group averaging argument
of~\cite[Lemmas~3.2--3.4]{SeedRegister}. This is a form of stability
of approximate representations~\cite{GowersHatami}.

\begin{lemma}\label{lem:seed-repair}
For projections $P_1,\ldots,P_s$ on a common real or complex space
of finite dimension, there are commuting projections $P'_i$ on the
same space with
\[
 \max_i\|P_i-P'_i\|_2
 \le C s^2\max_{i,j}\|[P_i,P_j]\|_2
\]
for an absolute constant $C$. The same estimate holds with any common
normalization of the norms.
\end{lemma}

\begin{proof}
Let $G$ be a finite group. Suppose the unitaries $U_g$, $g\in G$,
on a space $H$ of dimension $d$ satisfy
$\|U_gU_h-U_{gh}\|_2\le\eta$ for all $g,h$.
On $\ell^2(G)\otimes H$ let $\lambda_g$ translate the first coordinate
on the left. Define an isometry $V$ and a projection $P$ by
\[
             (Vv)_h=|G|^{-1/2}U_h^*v,\qquad P=VV^* .
\]
At coordinate $gh$ the difference $\lambda_gV-VU_g$ has block
$|G|^{-1/2}(U_h^*-U_{gh}^*U_g)$. Thus in unnormalized Frobenius norm
\[
  \|\lambda_gV-VU_g\|_{\fro}\le\eta\sqrt d,\qquad
  \|\lambda_gP\lambda_g^*-P\|_{\fro}\le 2\eta\sqrt d .
\]
Round the mean $D$ of the translates of $P$ at $1/2$ to obtain
an invariant projection $Q$. This gives a nearest projection to
$D$, since in an eigenbasis of $D$ the squared distance to a
projection $F$ is $\tr(D^2)+\sum_i(1-2D_{ii})F_{ii}$. Comparing
with $P$ and using $\tr(PQ)\le\min(d,\rank Q)$ gives
\begin{equation}\label{eq:seed-invariant}
 \|Q-P\|_{\fro}\le4\eta\sqrt d,\qquad
 |\rank Q-d|\le\|Q-P\|_{\fro}^2\le16\eta^2 d .
\end{equation}

For $G=\mathbb F_2^s$ take $U_g$ to be the ordered product of the
reflections $I-2P_i$ selected by $g$. Sorting two such words takes
at most $s^2$ interchanges, so we can take
$\eta=4s^2\max_{i,j}\|[P_i,P_j]\|_2$. The translations are commuting
reflections, so we can add common eigenlines in $Q^\perp$ or remove
them from $Q$ to obtain an invariant projection $Q'$ of rank $d$.
The change in Frobenius norm is $\sqrt{|\rank Q-d|}$. Replace the
singular values of $Q'V:H\to\operatorname{ran}Q'$ by one to get an
isometry $J$ onto that range. Since $|1-a|\le |1-a^2|$ for $a\ge0$,
\[
 \|J-Q'V\|_{\fro}\le\|I-V^*Q'V\|_{\fro}
                  \le\|P-Q'\|_{\fro} .
\]
Thus $\|J-V\|_{\fro}=O(\eta\sqrt d)$ and
$\|J^*\lambda_gJ-U_g\|_2=O(\eta)$. For the coordinate generators take
$P'_i$ to be the negative spectral projections of the exact
reflections $J^*\lambda_gJ$.
\end{proof}

\subsection{One measurement per question}

\begin{proof}[Conclusion of the proof of Lemma~\ref{lem:seed}]
Let $e$ be the largest residual norm, including the input equations.
In this proof $a\lesssim b$ means $a\le p_1(m+2)b$ for a fixed
polynomial $p_1$ that may change from line to line. In particular
we can sum polynomially many uniform bounds of this form. First
set the input bits to the bits of $u$. Replacing one factor at a
time changes each polynomial by $O(e)$.

Apply the group argument again, now to the signed Pauli words
$U_{c,a,b}=(-1)^c X^aZ^b$, with products in index order,
$c\in\mathbb F_2$ and $a,b\in\mathbb F_2^r$. The group law adds the
three indices and adds $b\cdot a'$ to the sign index when the second
word has indices $(c',a',b')$. Sorting the product using
\eqref{eq:seed-pauli} gives multiplication error $\eta\le4r^2e$.
We may assume $4r^2e\le1/8$, since otherwise the desired bound holds.
The central sign acts as $-I$ on the range of $V$ and all its
translates, since changing $c$ negates $U_{c,a,b}$. It acts as $-I$
on the range of $Q$ in~\eqref{eq:seed-invariant} as well. On this
space the translations for the generators satisfy~\eqref{eq:seed-pauli}
exactly.

Embed the original matrices by $D\mapsto VDV^*$. By the bounds for
$\lambda_g V-VU_g$ and $Q-P$, replacing each Pauli generator by
$\lambda_g Q$ changes it by $O(\eta\sqrt d)$ in Frobenius norm.
Compressing the other matrices to $Q$ gives the same bound since
they are contractions. Use $Q$ for the identity and restore the
scalar input bits. The new dimension lies between $3d/4$ and $5d/4$.
Replacing one factor at a time gives normalized error $\lesssim e$
in each equation. The compressed $L_{\gamma i}$ remain contractions.

The joint eigenspaces of the exact $Z_i$ are indexed by their signs
$(-1)^{z_i}$. Each $X_i$ exchanges the spaces whose labels differ in
bit $i$, so all these spaces have equal dimension. If we identify
each space with the one at zero by $X^z$, every $X_i$ acts as an
ordinary bit flip. The squared norm of a block diagonal matrix is
therefore the mean over seeds of the squared normalized norms of
its blocks.

Make each answer bit and circuit wire $D$ block diagonal by
successively averaging $D$ with $Z_iDZ_i$. Since each averaging
operator is a contraction, the triangle inequality bounds the
total change by the sum of the individual changes on the original
$D$, namely $\tfrac12\sum_i\|[Z_i,D]\|_2\lesssim e$. The resulting
self-adjoint matrices have idempotence defects $\lesssim e$.
Round at $1/2$, using
$|\mathbf 1_{\{a\ge1/2\}}-a|\le2|a^2-a|$. Then apply
Lemma~\ref{lem:seed-repair} within each seed block to the rounded
projections. The root mean square over blocks of the largest
commutator norm is bounded by the square root of the sum of the
global squared commutator norms. There are only polynomially many
pairs. Thus the change in global norm and all the new residual
norms are $\lesssim e$. The seed and input bits stay fixed since they
are already scalar on each block.

Diagonalize the commuting bits within each block. On a basis vector,
a failed gate or decision equation has absolute error at least one.
The fraction of vectors on which any such equation fails is at most
the sum of the squared residual norms, hence $\lesssim e^2$. On
all other vectors the two answers win and every control has its true
value. If we choose the resulting projective measurements separately
at each seed, the average rejection probability is $\lesssim e^2$.
Also $\|C_{\gamma i}-C^0_{\gamma i}\|_2\lesssim e$, where
$C^0_{\gamma i}$ is the true diagonal control.

So far the measurements can depend on the entire seed. To bound
their variation on a fibre, fix $\gamma$ and suppress it in the
notation. Let $W_i$ be the intended permutation after step $i$
of~\eqref{eq:seed-translate} and $R_i$ the residual of that step.
Then
\[
 \|L_i-W_i\|_2
 \le \|R_i\|_2+2\|C_i-C_i^0\|_2+\|L_{i-1}-W_{i-1}\|_2 .
\]
Since $L_{i-1}$ is a contraction, replacing $C_i$ by $C_i^0$ changes
the update by at most $2\|C_i-C_i^0\|_2$. With this control the
update is a permutation, so it preserves the norm of the previous
error. Summing from $W_0=I$ gives $\|L_r-W_r\|_2\lesssim e$.
By the last equation
in~\eqref{eq:seed-translate}, $\|[W_r,P]\|_2\lesssim e$ for every
answer bit $P$ of this player.

Write $P(z)$ for one answer bit on the common block space and $q(z)$
for that player's question. Averaging $P$ with its conjugate by a
full permutation replaces $P(z)$ by the mean at $z$ and
$z+w_\gamma(z)$. Performing one such average for each $\gamma$
of this player gives $\E[P\mid q]$. Indeed, on a fibre a uniform
binary combination of the spanning vectors is uniform on the
direction space. Each average changes the original $P$ by half the
corresponding commutator norm.
The same triangle inequality as for the $Z_i$ therefore gives
$\|P-\E[P\mid q]\|_2\lesssim e$.

The average $\E[P\mid q]$ may fail to be a projection. To keep the
measurement projective we choose one representative seed for each
attained question and use its entire measurement. Draw each
representative uniformly in its fibre, independently of the referee.
If $P'(q)$ denotes the corresponding bit, then
\[
 \E\|P(z)-P'(q(z))\|_2^2
       =2\E\|P(z)-\E[P\mid q](z)\|_2^2
\]
by conditional independence. Here the norms are on one block and the
expectations include the referee's seed. Summing over the bits of
both players, we may fix representatives for which the total mean
squared change is $\lesssim e^2$.

To compare entire measurements, let $A,A'$ be two projective
measurements indexed by bit strings. They admit the coupling
$\Pr(a,a')=\tau(A_a A'_{a'})$. Writing $A^{(i)}$ for the sum of the
projections with bit $i$ equal to one, we have
\[
 \sum_a\|A_a-A'_a\|_2^2
 =2\Pr(a\ne a')
 \le 2\sum_i\Pr(a_i\ne a'_i)
 =2\sum_i\|A^{(i)}-A'^{(i)}\|_2^2 .
\]
By~\eqref{eq:games-trace} the square root of the rejection
probability at a seed is the Hilbert space norm of the array
$(A_a B_b)$ over the losing pairs. Its change is at most
\[
 \left(\sum_a\|A_a-A'_a\|_2^2\right)^{1/2}
 +\left(\sum_b\|B_b-B'_b\|_2^2\right)^{1/2}.
\]
Indeed, change one measurement at a time, extend each squared sum to
all pairs and use $\sum_b\|D B_b\|_2^2=\sum_a\|A'_aD\|_2^2=\|D\|_2^2$.
Taking root mean squares over seeds proves that the resulting tensor
product strategy has rejection probability at most $p_0(m+2)^2 e^2$
for some fixed polynomial $p_0$. For $u\notin W$ this probability
is at least $1/2$ by Theorem~\ref{thm:games-j}. This gives the claimed
inverse polynomial bound.
\end{proof}

\section{Testing every prefix with finitely many equations}\label{sec:clocks}

Lemma~\ref{lem:seed} gives us a different list of equations for
each word length. How can we test all lengths with a single finite
list? Since we can choose the matrix dimension, we can store
successive prefixes on different subspaces. We give half the space
to the first prefix, a quarter to the second, and so on. We stop
after finitely many levels. The squared error from stopping is
proportional to the fraction of the space at the last level.

At level $n$ we run a program that prints the equations for the
corresponding prefix length. We mark the level by $2^{-n}$ for two
reasons. Counting the doublings needed to reach one gives $n$.
With clock increments proportional to $2^{-n}$ we also have twice
as many steps for the computation at each successive level. We adapt the
levels and bit representation of Douglas and Mghirbi~\cite[Section~5.2]{DM}
and their method of storing and testing the equations on a
level~\cite[Section~5.3, Lemma~5.4]{DM}. We give the estimates here
for normalized Hilbert--Schmidt norms.

\subsection{Equations at one level}

Fix a computably enumerable language $W$ of binary words and a positive
integer $d$. We read $d$ numbers in $[0,1]$ in base $b=2^k$, with
$k\ge 1$. Each digit consists of $k$ bits, most significant first.
We read the first bit of each number, then the second bit of each
number, and so on. At level $n\ge 0$ we use $n+1$ digits of each
number, or $m=dk(n+1)$ bits in all. Bit $r$ of coordinate $j$ in
digit $\ell$ has index
\[
 i(\ell,j,r)=dk\ell+d(r-1)+j,
 \qquad 0\le\ell\le n,\quad 1\le j\le d,\quad 1\le r\le k .
\]

We represent the bits on this level by contractions $X_1,\ldots,X_m$
and test that they are self-adjoint idempotents that commute in pairs.
We also use $dk$ projections $T_{n,j,r}$ for the bits of the last
digit of each number. We test
\[
                    T_{n,j,r}=X_{i(n,j,r)} .
\]
We use these last digits to express the numbers as normalized ranks.

The commuting bits can specify a different word on each joint
eigenspace. On each such space we want to test the equations of
Lemma~\ref{lem:seed} with that word as input. As the word gets longer
the number $L$ of projection variables can grow. To store them in
a fixed number of matrices, we use the construction of Douglas and
Mghirbi~\cite[Section~5.3, Lemma~5.4]{DM}.

Take two projections $E,D$ and a unitary $J$. In the intended solution
$D$ is block diagonal with the $L$ projections down the diagonal,
$E$ projects onto the first block and $J$ shifts the blocks cyclically.
Thus $Z_i=J^{1-i}DJ^{i-1}$ has the $i$th projection on the first block.
We test the equations
\begin{equation}\label{eq:clocks-pack}
\begin{aligned}
 &\sum_{i=1}^{L}J^{i-1}EJ^{1-i}=I,  && [E,Z_i]=0 \quad (1\le i\le L),\\
 &f(Z_1,\ldots,Z_L)E=0,            && (Z_i-X_i)E=0 \quad (1\le i\le m).
\end{aligned}
\end{equation}
Here $f$ runs over the polynomials of Lemma~\ref{lem:seed} before we
specify the input bits. We also test that each $X_i$ commutes with
$E,D,J$. In an exact solution, restrict to a joint eigenspace of the
bits with word $u$. The sum in~\eqref{eq:clocks-pack} shows that the
first block occupies a fraction $1/L$ of that space. On this block
the last equation sets $Z_i=u_i I$ for $i\le m$, as required.
We call the equations of this subsection the \emph{equations at
level $n$}.

\begin{lemma}\label{lem:clocks}
For each $W,d,k$ there is a finite list of rational noncommutative
polynomial equations in contractions and their adjoints, with $d$
distinguished projections $R_1,\ldots,R_d$. Fix a finite-dimensional
assignment. We divide all traces by the original ambient dimension.
In particular $\|B\|_2^2=\tau(B^*B)$ uses this divisor even for a
rectangular block matrix $B$. Let $\delta^2$ be the sum of the
squared two-norms of the residuals of the finite list. Put
$\eta_n=C_{k,d}D_*^{n+1}\delta$, where $D_*$ is an absolute constant
and $C_{k,d}$ may also depend on $W$.

There are orthogonal level projections $E_n$ and, on each $E_n$,
matrices of the indicated types that satisfy the equations at
level $n$ to within $\eta_n$ in two-norm. The identity on this level
is $E_n$.

There is a map $M_n$ of operator norm at most $\sqrt 2$ from two copies
of $E_{n+1}$ to $E_n$. Its two Gram matrices are within $\eta_n$ of
the corresponding identities in two-norm. Writing $X_i^{(n)}$ for
the bits on the different levels, we have
\[
 \big\|X_i^{(n)}M_n-M_n\diag(X_i^{(n+1)},X_i^{(n+1)})\big\|_2
 \le \eta_n \qquad (1\le i\le dk(n+1)).
\]
There are projections $F_{n,j}\le E_n$ such that
\begin{align}
 2\tau E_0&=1+O(\delta^2), \qquad
 \tau R_j=2\tau F_{0,j}+O(\delta^2),\label{eq:clocks-root}\\
 b\tau F_{n,j}
   &=\sum_{r=1}^k 2^{k-r}\tau T_{n,j,r}
           +2\tau F_{n+1,j}+O(\eta_n^2).\label{eq:clocks-rank}
\end{align}

Conversely, let $p\in[0,1]^d$ have digit streams whose interleaved
prefix of length $dk(n+1)$ belongs to $W$ for every $n\ge0$.
There are finite real matrices with $\delta\to0$ and
$\tau R_j\to p_j$ for all $j$.
\end{lemma}

The factor two in~\eqref{eq:clocks-rank} accounts for the change in
dimension. If the level dimensions halve exactly and the bits are
scalars, division by $\tau E_n$ gives the ordinary recursion for a
base-$b$ expansion. With the original trace divisor, each iteration
multiplies the contribution of the next level by $2/b$. Since $D_*$
is independent of $k$, we can choose $b>2D_*^2$. The weighted errors
$(2/b)^n\eta_n^2$ are then summable even after multiplication by a
polynomial in $n$.

To keep the error quadratic when comparing ranks, we use the
following bound. For a rectangular matrix $B$ and projections $P,P'$
on its domain and range spaces,
\begin{equation}\label{eq:clocks-gram}
 |\tau P-\tau P'|
 \le 4\big(\|B^*B-P\|_2^2+\|BB^*-P'\|_2^2\big).
\end{equation}
Indeed, the two Gram matrices have the same number of eigenvalues at
least $1/2$. For the first Gram matrix let $P_1$ be the corresponding
spectral projection. If $P_1$ has larger rank than $P$, the intersection
of its range with the kernel of $P$ has dimension at least the rank
difference. On that intersection $B^*B-P$ has norm at least $1/2$ on
each unit vector. Interchanging $P_1$ and $P$ gives the other case.
The same argument for $BB^*$ proves~\eqref{eq:clocks-gram}.

\subsection{Level projections}

In the proof of Lemma~\ref{lem:clocks} we use projections, signs
(self-adjoint unitaries), unitaries and positive contractions as
auxiliary variables. We can impose these conditions on contractions
and round the results with error $O(\delta)$. A positive contraction
can be written as $Y^*Y$ for a contraction $Y$. For a unitary impose
$Y^*Y=I$ and round the singular values to one, using
$|s-1|\le |s^2-1|$ for $s\ge0$. For a projection impose $Y^*=Y=Y^2$,
take the Hermitian part and round at $1/2$, using
$|\ind_{x\ge1/2}-x|\le2|x^2-x|$ for real $x$. A sign is twice a
projection minus the identity. Replacing one factor at a time
changes a fixed polynomial by at most a constant times the sum of
the changes in its variables. We keep the distinguished projections
exact throughout.

We want one matrix $A$ whose eigenvalue on level $n$ is $2^{-n}$.
Let $Q$ be the projection for level zero and put $S=I-Q$. With a
positive contraction $A_0$ and unitaries $W_0,W_1$, put
\[
 A=Q+\tfrac12 S A_0 S, \qquad V_s=W_s S \quad(s=0,1),\qquad
 V=[\,V_0\ V_1\,].
\]
The two maps $V_0,V_1$ should take two copies of level $n+1$ onto
complementary halves of level $n$. Thus each map doubles the
eigenvalue of $A$. We impose
\begin{equation}\label{eq:clocks-level}
 V^*V=\diag(S,S),\qquad VV^*=I,\qquad AV_s=2V_s A \quad(s=0,1).
\end{equation}
A block equation always means one equation per entry.
By~\eqref{eq:clocks-gram}, $2\tau S=1+O(\delta^2)$, so the same is
true of $2\tau Q$.

Rounding the spectrum of $A$ to the nearest points of
$\mathcal D=\{0,1,1/2,1/4,\ldots\}$ changes $A$ by only $O(\delta)$
in two-norm. To see this, let $g$ be the distance to $\mathcal D$.
In an eigenbasis of $A$, the Lipschitz bound
$|g(x)-g(2y)|\le|x-2y|$ gives, entry by entry,
\[
 \|g(A)V_0-V_0g(2A)\|_2\le\|AV_0-2V_0 A\|_2 .
\]
On $S$ the spectrum of $A$ lies in $[0,1/2]$, where $g(2x)=2g(x)$.
Since $V_0$ is isometric on $S$ and $g(A)Q=0$, we have
\[
 2\|g(A)\|_2=\|V_0g(2A)\|_2
 \le \|g(A)\|_2+O(\delta).
\]
Thus $\|g(A)\|_2=O(\delta)$. We can use the rounded $A$ in all
equations with a change of $O(\delta)$ in each residual.
Let $E_n$ be the spectral projection of the rounded $A$ at $2^{-n}$.
In particular $E_0=Q$. We leave the zero eigenspace unused.

We call a variable local if we impose that it commute with $A$.
The distance from $2^{-n}$ to the rest of $\mathcal D$ is at least
$2^{-n-1}$. Thus for a local variable $Y$,
\[
 \|[E_n,Y]\|_2=O(2^n\delta),\qquad
 \|E_n V_s-V_s E_{n+1}\|_2=O(2^n\delta).
\]
For the second bound use the last equation of~\eqref{eq:clocks-level}
in the same eigenbasis. At each contributing entry, exactly one of
the row eigenvalue and twice the column eigenvalue equals $2^{-n}$.
Substituting these estimates in~\eqref{eq:clocks-level} shows that
\[
 M_n=E_n V\diag(E_{n+1},E_{n+1})
\]
has both Gram errors $O(2^n\delta)$. Its operator norm is at most
$\sqrt2$.

Compress each local variable to $E_n$. By the first commutator
bound we can insert $E_n$ between successive factors in any fixed
product of local variables with error $O(2^n\delta)$. Thus the
compressions have the required types up to this error. Round them
as above, leaving positive contractions unchanged. Each fixed
equation on local variables now has error at most
\begin{equation}\label{eq:clocks-local}
                       e=C_{k,d}2^n\delta
\end{equation}
on the level, with $A=2^{-n}I$. We allow the constant to increase
by fixed factors in the proof.

\subsection{Reading the bits}

The bits of a prefix must agree on all levels where they occur.
For each of the $dk$ pairs $j,r$ take two local signs $B_{j,r}$ and
$C_{j,r}$, with one local unitary $U_0$ common to all pairs.
Require these matrices and their adjoints to commute with $V_0,V_1$.
On each level define, omitting $j,r$ on the right,
\begin{equation}\label{eq:clocks-bits}
 B(\ell)=U_0^\ell B U_0^{-\ell},\qquad
 X_{i(\ell,j,r)}=\tfrac12\big(I-CB(\ell)CB(\ell)\big).
\end{equation}
This contraction is zero when the two signs commute and the identity
when they anticommute. We can represent any finite bit string by
choosing between these two cases at successive shifts.

For each factor $Y$ in~\eqref{eq:clocks-bits}, including adjoints,
commutation with $V_s$ gives
$Y^{(n)}M_n=M_n\diag(Y^{(n+1)},Y^{(n+1)})$ to within $O(e)$.
Indeed, we may remove the intervening level projections, commute $Y$
past $V_s$ and reinsert the projections, each time with error $O(e)$.
Moving the factors of~\eqref{eq:clocks-bits} one at a time gives
the claimed intertwining of the bits with error $O((n+1)e)$.

For the other variables we take local projections $T_{j,r},E,D$
and a local unitary $J$. Their rounded compressions to level $n$
give the matrices $T_{n,j,r},E,D,J$ of the lemma.

\subsection{From bits to ranks}

If a binary fraction starts with bit $x$ and the remaining bits
represent $z$, its value is $(x+z)/2$. To take this average with
normalized ranks, we compare two copies of one projection with two
projections representing $x$ and $z$. For coordinate $j$ use local
projections $F_j^1,\ldots,F_j^{k+1}$. Their ranks represent the
successive fractions as we remove the $k$ bits of the current digit.
For each $j$ and $1\le r\le k$ use a fresh $2\times2$ matrix $B'$ of
local contractions and impose
\[
 (B')^*B'=\diag(F_j^r,F_j^r),\qquad
 B'(B')^*=\diag(T_{j,r},F_j^{r+1}).
\]
After removal of all $k$ bits the remaining fraction begins with
the next digit. We therefore impose
\[
             F_j^{k+1}=V\diag(F_j^1,F_j^1)V^* .
\]
Write $F_{n,j}^r$ for the rounded compressions and
$F_{n,j}=F_{n,j}^1$. Applying~\eqref{eq:clocks-gram} on level $n$ gives
\[
             2\tau F_{n,j}^r=\tau T_{n,j,r}+\tau F_{n,j}^{r+1}+O(e^2).
\]
In the equation for $F_j^{k+1}$ the compressed right side is within
$O(e)$ of $M_n P M_n^*$, where $P=\diag(F_{n+1,j},F_{n+1,j})$.
This follows by moving $E_n$ past $V_s$ and using the rounding bounds
on level $n+1$. Since $(M_nP)^*M_nP$ is within $O(e)$ of $P$,
\eqref{eq:clocks-gram} gives
$\tau F_{n,j}^{k+1}=2\tau F_{n+1,j}+O(e^2)$.
Substitution through the $k$ bits proves~\eqref{eq:clocks-rank}.

Finally, for each $j$ use a row $Y_j$ of two contractions and impose
\[
 Y_j^*Y_j=\diag(QF_j^1Q,QF_j^1Q),\qquad Y_jY_j^*=R_j .
\]
Since $QF_j^1Q$ is within $O(\delta)$ of $F_{0,j}$, another application
of~\eqref{eq:clocks-gram} gives~\eqref{eq:clocks-root}.

\subsection{A clock for the computation}

It remains to impose the equations at level $n$. Both their number
and the lengths of their words grow with $n$. Following Douglas and
Mghirbi~\cite[Section~5.3, Lemma~5.4]{DM}, we use a fixed program to print
these equations one term at a time. A unitary advances the clock by
one step. The same finite list of equations describes the change in
the program state and the computation at each step.

Given $n$ in unary, the program takes polynomial time and logarithmic
work space in $n+2$. We already have these bounds for the list in
Lemma~\ref{lem:seed}. To insert the powers of $J$ and $U_0$ it
suffices to count out the indices. For the other equations we use
loops over one or two indices. After substituting~\eqref{eq:clocks-bits}
we clear denominators and write each polynomial as a sum of signed
words in the local matrices and their adjoints. Only a bounded number
of bit expressions occur in a product.
We can therefore write the factors of each word in reverse order,
so that successive left multiplications give the word in its original
order. The program writes the equations for a given input length.
It never waits for a word to appear in the enumeration of $W$.

For this computation we can use a fixed number of nonnegative
integer counters with unit changes and tests for zero. For example,
store the two sides of the work tape as two stacks, each encoded by
nonzero digits in a fixed base. Pushing and popping use multiplication
and division with remainder by the base. We can do both by repeated
unit changes with spare counters. Since there are $O(\log(n+2))$
digits, the counter values and the running time are polynomial in
$n+2$. Two further counters can record the distances to the ends of
the unary input.

To find $n$ we start a positive contraction $Z$ at $2^{-n}$ and
count the doublings until $Z=1$. Allow $T=L_0 2^n$ steps at level $n$.
Choose a fixed integer $L_0$ so that $T$ exceeds all counter values,
the total number of letters and terms the program prints, and the
running time by at least two. The running time includes the initial
count and all output operations. Such an $L_0$ exists since $2^n$
eventually exceeds any fixed polynomial. After the last operation the
program idles.

All new variables in the program are local. Put $a=A/L_0$, so that
$a=I/T$ on the level. With a unitary $U$, a positive contraction $K$
and a projection $H$, impose
\begin{equation}\label{eq:clocks-clock}
                 U^*KU=K+a-H,\qquad KH=(I-a)H .
\end{equation}
In an exact cycle $K$ takes the values $0,1/T,\ldots,(T-1)/T$
and $H$ marks the last one. Write $Y^+=U^*YU$ for the next value
of a variable. Require all letters in the polynomials that the program prints to commute
with $U$.

We store a counter of value $v$ as a positive contraction with value
$v/T$. For each register $C$ tested for zero, including $I-Z$, introduce
a projection $P$ indicating zero and a positive contraction $B$.
Impose
\begin{equation}\label{eq:clocks-flag}
                 CP=0,\qquad (C-a-B)(I-P)=0 .
\end{equation}
The second equation requires $C$ to be at least $1/T$ on the
nonzero branch of an exact test. This holds for our counters and
also for $I-Z$ before the last doubling. Use projections $P_q$ for
the finitely many program states
$q$, with sum $I$ and pairwise zero products. Require the counters,
$Z$, the test projections, the state projections, $K$ and $H$ to
commute in pairs.

For each instruction in state $q$ we write one transition for each
possible answer to its test. Let $S'$ be the product of $I-H$, $P_q$
and the factor $P$ or $I-P$ for that answer, omitting the last factor
for an unconditional instruction. If the next state is $q'$, impose
\[
                       (I-P_{q'}^+)S'=0 .
\]
Impose all updates with the same right factor $S'$. For example, the
equations for incrementing a counter and doubling $Z$ are
$(C^+-C-a)S'=0$ and $(Z^+-2Z)S'=0$, respectively. A decrement uses
$-a$ in place of $a$, and each unchanged register has update
$(C^+-C)S'=0$. The step after $H$ starts in the initial state with
zero counters and $Z=A$. Thus we impose $(I-P_{\rm init}^+)H=0$,
$C^+H=0$ for the counters and $(Z^+-A)H=0$.

Two more contractions $B_1,B_2$ store the current word and the
partial sum of the polynomial divided by $T$. Initialize them to
$I,0$ on the step after $H$. A new word starts with $B_1^+=I$.
For a letter $Y$ the update is $B_1^+=YB_1$, and a signed term gives
$B_2^+=B_2\pm aB_1$. At the end of each polynomial test $B_2=0$ and
reset it by $B_2^+=0$. Each update and test has right factor $S'$.
Unused registers keep their values. Division by $T$ keeps all partial
sums contractive. This completes the finite list.

\subsection{Error over a cycle}

We now bound the residuals of the equations at level $n$ in terms
of the error $e$ in~\eqref{eq:clocks-local}. Work in $E_n$ and
write $Y_t=U^{-t}YU^t$. Each translated equation has the same error.
We follow the intended computation starting just after the clock
returns to zero. At time $t$ let $S_t$ be the translate of the
product $S'$ for the intended transition. Define contractions
\[
       \xi_1=H,\qquad \xi_{t+1}=S_t\xi_t \qquad(1\le t<T).
\]
We first estimate register errors on $\xi_t$ and only then bound
how much the successive factors change $H$. This order prevents an
error in one decision from entering the next decision as a register
error.

Let $C$ be a counter, $Z$ or $K$. Write $v_t$ for its intended
scalar value and $d_t=\|(C_t-v_t I)\xi_t\|_2$ for the error.
Initially $d_1=O(e)$, using both clock equations for $K$. An update
with coefficient $c_t$ on the old register satisfies
\[
                         d_{t+1}\le |c_t|d_t+O(e).
\]
Indeed, apply the translated update to $\xi_t$ and move $C_t$ past
$S_t$ using the tested commutations. For $K$ the term $H_t S_t$
vanishes, so its intended value is $(t-1)/T$. The only coefficients
larger than one are the $n$ initial doublings of $Z$. Any product of
successive coefficients is therefore at most $2^n\le T$. Summing
the errors gives $d_t=O(T^2e)$ for all these registers.

We next show that each factor of $S_t$ changes $\xi_t$ by at most
$O(T^3e)$. For the state projection this follows with error $O(e)$
from initialization or the preceding next-state equation. For a test
of $C$, suppose first that $v_t\ge 1/T$. By~\eqref{eq:clocks-flag}
and the commutator of $C_t$ and $P_t$,
\[
                v_t\|P_t\xi_t\|_2\le d_t+O(e).
\]
If $v_t=0$, use $I/T+B_t\succeq I/T$ in the second equation to obtain
\[
          T^{-1}\|(I-P_t)\xi_t\|_2\le d_t+O(e).
\]
The same bounds apply to $I-Z$. Finally,
$\|H_t\xi_t\|_2\le T(d_t+O(e))$ for the clock register, since
$(t-1)/T$ is at least $1/T$ away from $(T-1)/T$ for $t<T$.
Telescoping the product of contractions and then summing in time
gives
\begin{equation}\label{eq:clocks-history}
                       \|\xi_t-H\|_2=O(T^4 e).
\end{equation}

Apply the translated output updates to $\xi_t$. Their right factor
$S_t$ gives equations on $\xi_{t+1}=S_t\xi_t$. By~\eqref{eq:clocks-history}
we may replace $\xi_{t+1}$ by $H$ with error $O(T^4e)$. Each translated
letter $Y_t$ is within $O(Te)$ of $Y$ by its commutator with $U$.
Thus the error of $B_1$ on $H$ relative to the intended word grows by
at most $O(T^4e)$ per step, since each left multiplier is contractive.
It is $O(T^5e)$ over the cycle. The error of $B_2$ on $H$ has the
same bound since each addition includes the word error with factor
$1/T$. Multiplying back by $T$ at the zero test gives
$\|fH\|_2=O(T^6e)$ for each polynomial $f$ that the program prints.

To pass from $H$ to the whole level, sum the first equation
of~\eqref{eq:clocks-clock} over $4T$ successive shifts. This gives
\[
 \Big\|\sum_{t=0}^{4T-1}H_t-4I+K_{4T}-K\Big\|_2\le 4Te .
\]
Multiply on the left by $f$. Since
$\|f(K_{4T}-K)\|_2\le2\|f\|_2$ and
$\|fH_t\|_2\le\|fH\|_2+t\|[f,U]\|_2$, we have
\[
 \|f\|_2\le C\big(T\|fH\|_2+T^2\|[f,U]\|_2+T\|f\|_{\op}e\big)
           =O(T^7e).
\]
Here $\|f\|_{\op}\le T$ and $\|[f,U]\|_2\le Te$ by the bounds on
the total numbers of terms and letters. Restoring the denominators
can only decrease the error. Since $T^7e\le C_{k,d}2^{8n}\delta$,
we can choose $D_*$ independently of $k$.

\subsection{Stopping at a finite level}

Fix digit streams as in the lemma and stop at level $N$. Give
level $n$ dimension $h_n=h2^{N-n}$, where we choose $h$ to allow
all the required direct sums and tensor products.
Take $A=2^{-n}I$ on level $n$ and let $Q$ project onto level zero.
Map each level $n+1$ by $V_0,V_1$ onto the two halves of level $n$,
respectively. Each map on $S$ extends to a unitary $W_s$. The only
defect in~\eqref{eq:clocks-level} is that the range of $V$ omits
level $N$, of dimension $h$.

For each $j,r$ take the same ring of $N+1$ two-dimensional tensor
factors on every level, with positions numbered modulo $N+1$.
Let $U_0$ shift each ring forward by one, and take on the ring for
$j,r$ the matrices
\[
 C_{j,r}=\begin{pmatrix}0&1\\1&0\end{pmatrix}
 \ \text{at position }0, \qquad
 B_{j,r}=\prod_{\ell:\,x_{\ell,j,r}=1}
                 \begin{pmatrix}1&0\\0&-1\end{pmatrix}_{\!-\ell},
\]
where $x_{\ell,j,r}$ is the required bit, $0\le\ell\le N$, and the
subscript denotes the position. The two displayed matrices anticommute
on the same factor and commute on different factors. Thus
\eqref{eq:clocks-bits} gives exactly $x_{\ell,j,r}I$. Choose the maps
between levels to act identically on all these common tensor factors.
Set $T_{j,r}$ at each level to its required scalar bit.

Each of the finitely many prefixes belongs to $W$. Choose its exact
real solution from Lemma~\ref{lem:seed} and place the projections down
the diagonal of $D$ as in~\eqref{eq:clocks-pack}. On a separate factor
of dimension $T$ use the cyclic shift for $U$, with $H$ at time zero
and $K$ equal to $(t-1)/T$ at times $1\le t\le T$. At each time
store the actual state, counters, flags, words and divided partial
sums. For a positive scalar under test take the slack $B$ in
\eqref{eq:clocks-flag} equal to that scalar minus $1/T$, and take it
zero otherwise. The last, idle configuration occurs at time $T$,
which is time zero on the cycle. The equations at each level and
those for the program then hold exactly.

For each coordinate let $t_{N+1,j}=0$. Working backwards through
the levels, put
\[
 t_{n,j}^{k+1}=t_{n+1,j},\qquad
 2t_{n,j}^r=x_{n,j,r}+t_{n,j}^{r+1}\quad (r=k,\ldots,1),\qquad
 t_{n,j}=t_{n,j}^1 .
\]
Choose $F_j^r$ on level $n$ of rank $h_n t_{n,j}^r$. For $F_j^{k+1}$
use the image of the two copies of $F_{n+1,j}$ under $V$, or zero
at the last level. By the recursion the two diagonal projections
in each pair of Gram equations have equal rank. Choose a partial
isometry between their ranges separately on every level. All its
entries are contractions. By taking a common multiple we can choose
$h$ to clear the finitely many rank denominators and accommodate
all tensor factors and list dimensions. The maps between levels
only have to respect the common rings.

The total dimension is $h(2^{N+1}-1)=2h_0-h$. The two copies of
the root projection have total rank at most $2h_0$. For the last
row $Y_j$ take a partial isometry whose initial space is as much
of their direct sum as fits in the ambient space, and put $R_j=Y_jY_j^*$.
At most $h$ dimensions are missing for each $j$. Together with the
last level of~\eqref{eq:clocks-level} this gives
$\delta^2=O(2^{-N})$. Since $t_{0,j}$ is the truncated expansion
of $p_j$ and $2h_0/(2h_0-h)\to1$, we have $\tau R_j\to p_j$.
This proves Lemma~\ref{lem:clocks}.

\section{Limits of normalized ranks}\label{sec:body}

Suppose we want the pair of normalized ranks of two projections
to range, in the limit, over the diagonal of the unit square.
Each rank separately can approach any value in $[0,1]$. To enforce
equality we must test the two coordinates together. We use the
same idea for a general convex set.

As before, $h_{\mathcal K}(s)=\max_{p\in\mathcal K}s\cdot p$ is
the support function of a compact set $\mathcal K$.

\begin{lemma}\label{lem:body}
Let $\mathcal K\subset[0,1]^d$ be the closed convex hull of a nonempty
computably enumerable set of rational points. There is a finite list
of rational noncommutative polynomial equations in contractions and
their adjoints, with $d$ distinguished projections $R_1,\ldots,R_d$.
For any finite-dimensional assignment let $\delta^2$ be the sum of
the squared two-norms of the residuals. Then
\begin{equation}\label{eq:body-support}
 \sum_{j=1}^d s_j\tau R_j
 \le h_{\mathcal K}(s)+C\|s\|_1\delta^2
 \qquad(s\in\R^d)
\end{equation}
with one constant $C$ independent of the dimension and of $s$.
For every $p\in\mathcal K$ there are finite real assignments with
$\delta\to0$ and $\tau R_j\to p_j$ for all $j$.
\end{lemma}

By convex separation, \eqref{eq:body-support} says that the vector
of normalized ranks is within $C\delta^2$ of $\mathcal K$ in maximum
norm. Gray and Etz give simultaneous bounds of this kind for Bell
functionals~\cite{GEjoint} and for polynomials in linear combinations
of projections~\cite[Theorem~1.1]{GEclock}. Here we need a single
projection for each coordinate.

\subsection{Subspaces for finite words}

A binary word with the same number of bits for each coordinate
specifies a closed dyadic cube when read in the interleaved order of
Lemma~\ref{lem:clocks}. Admit the word if its cube contains one of
the enumerated points. This defines a computably enumerable language
$W$, since we can test whether each rational point belongs to the
cube as it appears. Every prefix of an admitted word is also admitted
if it ends after a complete round of coordinates.

Apply Lemma~\ref{lem:clocks} to $W$, choosing $k$ so that
$b=2^k>2D_*^2$. The language is independent of this choice.
Group the bits into digits in $\mathcal A=\{0,\ldots,b-1\}^d$.
At level $n$ we have a word of $n+1$ such digits. We use the error
bound $\eta_n=C_{k,d}D_*^{n+1}\delta$ of the lemma. Below, $P(n)$
denotes a polynomial bound that may change from line to line.
Its coefficients may depend on $W,d,k$.

Fix a level $n$. Take the Hermitian part of each $X_i$ and round at
$1/2$. By the self-adjointness and idempotence tests the change is
$O(\eta_n)$ in two-norm. The resulting projections and the first
block projection $E$ in~\eqref{eq:clocks-pack} commute in pairs up
to $O(\eta_n)$. By Lemma~\ref{lem:seed-repair} we can replace them
on this same space by commuting projections
$\widehat X_1,\ldots,\widehat X_m,\widehat E$. Since $m=dk(n+1)$,
each change is at most $P(n)\eta_n$.

Write $\Pi_{n,u}$ for the joint projection of the $\widehat X_i$
corresponding to the word $u$. We call the fraction of the ambient
dimension assigned to $u$ its \emph{mass}. Thus
\[
 \mu_n(u)=\tau\Pi_{n,u},\qquad
 \sum_{u\in\mathcal A^{n+1}}\mu_n(u)=\tau E_n .
\]
We continue to divide all traces by the original dimension.

For projections $B,B'$ we have
$|\tau B-\tau B'|\le\|B-B'\|_2^2$, by expanding the square and using
$\tau BB'\le\min(\tau B,\tau B')$. Replacing $T_{n,j,r}$
in~\eqref{eq:clocks-rank} by $\widehat X_{i(n,j,r)}$ therefore changes
its trace by at most $P(n)\eta_n^2$. With
$f_n=(\tau F_{n,j})_{j=1}^d$, we obtain
\begin{equation}\label{eq:body-digits}
 \left\| b f_n-\sum_{u=wa} a\,\mu_n(u)-2 f_{n+1}\right\|_\infty
 \le P(n)\eta_n^2 .
\end{equation}
Here $a\in\mathcal A$ is the last digit of $u$ and $w$ is its
prefix of length $n$.

We need two bounds, one on the total mass of forbidden words and
one on the sum of the changes in the prefix masses when we read
one more digit. Summing a uniform estimate for individual words
would introduce a factor $b^{d(n+1)}$. We can bound both sums
directly by grouping matrix entries according to their bits.

Let $(B_i)$ and $(B'_i)$ be two families of commuting projections
with joint projections $\Pi_u$ and $\Pi'_u$ indexed by the same bit
strings. For a map $Y$ between the two spaces,
\begin{equation}\label{eq:body-blocks}
 \left\|Y-\sum_u \Pi_u Y\Pi'_u\right\|_2^2
 =\sum_{u\ne v}\|\Pi_u Y\Pi'_v\|_2^2
 \le\sum_i\|B_iY-YB'_i\|_2^2 .
\end{equation}
Indeed, the block $(u,v)$ occurs on the right once for every bit
where $u$ and $v$ differ.

\subsection{Forbidden words and extensions}

We first prove
\begin{equation}\label{eq:body-forbidden}
              \sum_{u\notin W}\mu_n(u)\le P(n)\eta_n^2 ,
\end{equation}
where we identify a word with its interleaved binary string.
Each projection $Z_i=J^{1-i}DJ^{i-1}$ in~\eqref{eq:clocks-pack}
commutes with $\widehat E$ and all the bits $\widehat X_j$ to
within $P(n)\eta_n$. For $\widehat E$ this follows from the
commutator in~\eqref{eq:clocks-pack}. For $\widehat X_j$ we commute
it past $D$ and the $2(i-1)$ factors of $J$ or $J^*$. The number
$L$ of projections $Z_i$ is polynomial in $n+1$.

Apply~\eqref{eq:body-blocks} to $Z_i$ with the bits $\widehat X_j$
and $\widehat E$ on both sides. Keep the diagonal blocks and round
the resulting positive contraction at $1/2$. This gives a nearest
projection in two-norm, as in the proof of Lemma~\ref{lem:seed-repair}.
Since $Z_i$ itself is a projection, the second change is at most
the first. The new projection $\widehat Z_i$ commutes with
$\widehat E$ and the $\widehat X_j$ and is within $P(n)\eta_n$
of $Z_i$.

We can now restrict the $\widehat Z_i$ to each $\widehat E\Pi_{n,u}$.
There the $\widehat X_i$ are exactly the scalars $u_i I$ specified by
the word. Let $e_u^2$ be the sum of the squared residual norms of
the list of Lemma~\ref{lem:seed} on this subspace, including the
equations $\widehat Z_i=u_i I$ for $i\le m$. Then
\[
                         \sum_u e_u^2\le P(n)\eta_n^2 .
\]
Indeed, replacing one factor at a time in the second line
of~\eqref{eq:clocks-pack} changes each polynomial by at most
$P(n)\eta_n$. There are polynomially many equations and each
residual now splits as an orthogonal sum over the words.

For a forbidden word with $\widehat E\Pi_{n,u}\ne0$, normalizing
the trace on this subspace divides the residual norms by
$\sqrt{\tau(\widehat E\Pi_{n,u})}$. The lower bound in
Lemma~\ref{lem:seed} therefore gives
$\tau(\widehat E\Pi_{n,u})\le P(n)e_u^2$. This also holds for a
zero subspace.

Let $G=\sum_{u\notin W}\Pi_{n,u}$. So far we have bounded the mass
of forbidden words in the first block,
$\tau(G\widehat E)\le P(n)\eta_n^2$. To pass to the whole level,
note that only blocks between admitted and forbidden words
contribute to $[G,J]$. Thus~\eqref{eq:body-blocks} for the bits
$\widehat X_i$ alone gives $\|[G,J]\|_2\le P(n)\eta_n$. Multiply
the first equation of~\eqref{eq:clocks-pack} by $G$, replace $E$ by
$\widehat E$ and commute $G$ through the powers of $J$. This gives
\[
 \sqrt{\tau G}\le L\|G\widehat E\|_2+P(n)\eta_n
               = L\sqrt{\tau(G\widehat E)}+P(n)\eta_n ,
\]
which proves~\eqref{eq:body-forbidden}.

We next compare the mass of each word with the total mass of its
extensions by one digit. Since we take two copies of level $n+1$,
the estimate we need is
\begin{equation}\label{eq:body-transport}
 \sum_{u\in\mathcal A^{n+1}}
 \left|\mu_n(u)-2\sum_{a\in\mathcal A}\mu_{n+1}(ua)\right|
 \le P(n)\eta_n^2 .
\end{equation}
Apply~\eqref{eq:body-blocks} to $M_n$ with the bits $\widehat X_i$
of level $n$ on the left. On the right take the same bit positions
on both copies of level $n+1$, leaving the last digit unspecified.
By Lemma~\ref{lem:clocks} and the bounds on the changes at both
levels, the right side of~\eqref{eq:body-blocks} is at most
$P(n)\eta_n^2$. Here $\eta_{n+1}=D_*\eta_n$. The block diagonal
part of $M_n$ is a direct sum of compressions, so its operator norm
is still at most $\sqrt 2$. Thus each of its two Gram matrices differs
from the corresponding identity by at most $P(n)\eta_n$ in two-norm.
Apply the rank bound~\eqref{eq:clocks-gram} in each block. The two
normalized dimensions are the two terms inside the absolute value
in~\eqref{eq:body-transport}, and the squared errors add.

\subsection{Summing the digits}

The error bounds grow with $n$, but the weight of a digit decreases
faster. To sum the errors with these weights we use the truncation
argument of Gray and Etz~\cite[Section~3]{GEsupport}.

Fix $\|s\|_1\le1$ and put $H=h_{\mathcal K}(s)$. For a word $w$
of length $n$ let $q_w$ be the lower corner of its cube. Thus
$q_{\varnothing}=0$ and $q_{wa}=q_w+b^{-n-1}a$. We measure the gap
$H-s\cdot q_w$ in units of the side length of the cube. In these
units a forbidden cube can be far from the supporting hyperplane.
To bound its contribution by its mass, we truncate the gap to
$[-1,1]$. Put
\[
 r(w)=b^n(H-s\cdot q_w),\qquad
 t(w)=\max\{-1,\min\{1,r(w)\}\}.
\]
We have $t(\varnothing)=H$. For an admitted word $w$, a point of
$\mathcal K$ lies within $b^{-n}$ of $q_w$ in maximum norm, so
$r(w)\ge-1$ even when $s$ has negative entries.

If $wa$ is admitted, then
\begin{equation}\label{eq:body-step}
                    s\cdot a+t(wa)\le b\,t(w).
\end{equation}
Indeed, $r(wa)=b r(w)-s\cdot a$. Both words are admitted, so
neither value is truncated from below. If $r(w)\le1$ this gives
the inequality. Otherwise use $s\cdot a\le b-1$ and $t(wa)\le1$.
For a forbidden child an extra $2b$ on the right always suffices.

Let $A_n=\sum_{u=wa} t(w)\mu_n(u)$, so $A_0=H\tau E_0$.
Since $|t(u)|\le1$, we obtain from~\eqref{eq:body-transport} that
\[
 \left|2A_{n+1}-\sum_u t(u)\mu_n(u)\right|\le P(n)\eta_n^2 .
\]
Multiply~\eqref{eq:body-step} by $\mu_n(wa)$ and sum over all
words $wa$. By~\eqref{eq:body-forbidden} the extra term for
forbidden words is at most $2bP(n)\eta_n^2$.
Substituting~\eqref{eq:body-digits} and the bound on $2A_{n+1}$ gives
\[
 b(s\cdot f_n-A_n)\le 2(s\cdot f_{n+1}-A_{n+1})+P(n)\eta_n^2 .
\]
Divide by $b$ and iterate $N$ times on the same finite assignment.
Since $s\cdot f_n$ and $A_n$ are both bounded by one in absolute
value, the term at level $N$ is at most $2(2/b)^N$ in absolute
value. Letting $N\to\infty$ gives
\[
 s\cdot f_0-H\tau E_0
 \le C\delta^2\sum_{n\ge0}P(n)(2D_*^2/b)^n
 =O(\delta^2).
\]
The bound is uniform in $s$. Equation~\eqref{eq:clocks-root} and
homogeneity now give~\eqref{eq:body-support}.

Conversely, every enumerated point has digit streams whose prefixes
are all admitted. The cubes are closed, so either expansion at
a dyadic boundary works. We use all ones for the binary expansion
of one. Lemma~\ref{lem:clocks} gives simultaneous approximations
for each such point. Under direct sums, normalized ranks and squared
errors are averaged with weights proportional to the dimensions.
For a finite collection of assignments we can first repeat each
one to reach a common dimension, then take copies in any rational
proportions. Approximating finite convex combinations and passing to
the closure completes the proof of Lemma~\ref{lem:body}.

\section{From matrix equations to forbidden pairs}\label{sec:affine}

The loss in Section~\ref{sec:packing} tests only whether two subspaces
are orthogonal. How can we use it to test a matrix product?
For orthogonal matrices $u,v$, the projection onto the vectors
$(uvx,vx,x)$ is
\[
 \frac13\begin{pmatrix}
 I&u&uv\\ u^*&I&v\\ (uv)^*&v^*&I
 \end{pmatrix}.
\]
If we replace $uv$ by $w$ and still require a projection, the
$(1,3)$ block of the idempotence equation gives $2w+uv=3w$, so
$w=uv$. We use this identity to reduce polynomial equations to
affine equations on projections. The three copies of the space
account for the factor $1/3$.

\begin{lemma}\label{lem:affine}
Suppose a nonempty compact set $\mathcal K\subset[0,1]^d$ admits
a finite list of equations as in Lemma~\ref{lem:body}. It suffices
that~\eqref{eq:body-support} hold for $s\ge0$.
There are finitely many questions, forbidden answer pairs and selected
answers $b_1,\ldots,b_d$ such that all real projective measurements
$F$ satisfy
\begin{equation}\label{eq:affine-support}
 \sum_{j=1}^d s_j\tau F_{b_j}
 \le \tfrac13 h_{\mathcal K}(s)+C'\|s\|_1\mathcal L(F) \qquad(s\ge0).
\end{equation}
For each $p\in\mathcal K$ there are such measurements with
$\mathcal L(F)\to0$ and $\tau F_{b_j}\to p_j/3$ for all $j$.
\end{lemma}

For products we use the construction of Douglas and
Mghirbi~\cite[Section~4.2.1]{DMTrace}. For affine equations on
projections we use Duman's constructions~\cite[Sections~4.2 and~8]{Duman}.
In~\eqref{eq:affine-support} we need a rank bound with error quadratic
in the residual norms. In the other direction we must be able to
start with approximate solutions even when the equations have no
exact solution in any finite dimension.

Throughout the proof put $\varepsilon=\sqrt{\mathcal L(F)}$ and write
$U\simeq V$ if $\|U-V\|_2=O(\varepsilon)$. The constants may depend
on the finite system. We can add, multiply and take adjoints in these
relations since all the operator norms are bounded independently of
dimension.

\subsection{Testing an affine equation}

We first show how to impose a rational affine equation $A=0$ on
answer projections. We add questions and forbidden pairs so that
$A\simeq0$ for every family of projective measurements in the
enlarged system. Conversely, if $\|A\|_2\to0$, we can add the new
measurements with additional loss tending to zero, taking equal
copies of the original space as needed.

For a new projection use a binary question and assign the projection
to the yes outcome. To ask jointly for several projections, take the
allowed bit strings as answers and forbid each string against every
inconsistent answer to the individual questions. If $B$ is an
original projection and $M$ the corresponding marginal for yes,
then $B\simeq M$. Indeed, both $B(I-M)$ and $(I-B)M$ are sums of
forbidden products.

Within the joint measurement the marginals commute and products
correspond to intersections. By the same consistency test a new
binary question can record any set of joint answers. Thus we can form
products of commuting projections and sums of mutually orthogonal
projections. For a disjoint sum we allow at most one yes answer in
the joint question. We can also specify the product of commuting
signs by restricting their joint answers to the required parity.

Clear denominators and repeat terms to write
\[
 A=\sum_{u\in\{0,1\}^q}(-1)^{u_1}B_u ,
\]
where $q\ge1$ is large enough and each $B_u$ is a projection from
the equation, $I$ or $0$. The block diagonal matrix $D$ with blocks
$B_u$ is a projection even when the $B_u$ do not commute.
Let $f,g$ be the unit vectors with entries
$f_u=2^{-q/2}$ and $g_u=2^{-q/2}(-1)^{u_1}$. Then
$(f^*\otimes I)D(g\otimes I)=2^{-q}A$. Thus we can test the whole
sum by testing one block of $D$ in a different basis.

To distinguish the coordinate axes and the two lines through $f,g$,
use $q$ pairs of signs $X_i,Z_i$. Require commutation between
different pairs and with the original projections. Within a pair we
need $X_iZ_i\simeq-Z_iX_i$. For this we use the Mermin--Peres square
with $b=X_i$ and $c=Z_i$,
\[
 \begin{pmatrix}
 a&b&ab\\ c&d&cd\\ ac&bd&(ac)(bd)
 \end{pmatrix}.
\]
Ask jointly for each row and each column, requiring row products
$I$ and column products $I,I,-I$. The rows and the first two
columns give the displayed entries up to $\simeq$. The last column
gives $abcd\simeq-acbd$, hence $bc\simeq-cb$.
For an exact realization take the bit flip and $\diag(1,-1)$ for
$b,c$ on one two-dimensional factor and the same two matrices for
$a,d$ on another. The two sign changes cancel in the commutations
on the last row and column. Use separate factors for each square.

Let $E_u$ and $P_v$ be the outcomes of joint questions for the $Z_i$
and for the $X_i$, with bit zero denoting sign $+1$. Form
\[
 D=\sum_u E_u B_u,\qquad P=P_0,\qquad P'=P_{(1,0,\ldots,0)} .
\]
In the realization above the $E_u$ select the coordinate axes on the
$q$ bit factors and $P,P'$ select the lines through $f,g$. In general,
the new projection $D$ agrees with the displayed sum up to $\simeq$.
To impose $PDP'\simeq0$, take a new projection $H$, ask jointly
for $H,D$ and forbid the pairs $(I-H,P')$ and $(H,P)$.
Then $PDP'\simeq PDHP'\simeq PHDP'\simeq0$.

To see why this gives $A\simeq0$, put $X^u=\prod_i X_i^{u_i}$.
Conjugation by $X^u$ changes the indicated $Z_i$ signs, so
\[
 E_u\simeq X^u E_0(X^u)^*,\qquad
 PE_uP'\simeq(-1)^{u_1}PE_0P',\qquad PE_uP\simeq PE_0P .
\]
Summing the last relation gives $PE_0P\simeq2^{-q}P$.
Also $P'\simeq Z_1PZ_1$ and $E_0Z_1\simeq E_0$. Thus
\[
 0\simeq PDP'\simeq PE_0P'A\simeq 2^{-q}PZ_1 A .
\]
Since $Z_1$ commutes with $A$ up to $\simeq$, multiplication by
$Z_1$ on the right gives $PA\simeq0$. Conjugate by products of the
$Z_i$ to get $P_v A\simeq0$ for every $v$, then sum over $v$ to
obtain $A\simeq0$.

Conversely, use the exact squares above and tensor the original
measurements with the identity. All joint questions except the one
for $H,D$ have exact spectral measurements, and
$\|PDP'\|_2\le2^{-q}\|A\|_2$.

How should we choose $H$? The sum of the ranges of $DP'$ and
$(I-D)P'$ contains the range of $P'$ and reduces $D$. However,
a small $\|PDP'\|_2$ gives little control over $P$ on the left
singular vectors of $DP'$ with small singular values. We therefore
let $H$ project onto the sum of the left singular spaces of $DP'$
and $(I-D)P'$ for singular values greater than $t>0$. These spaces
are orthogonal and reduce $D$, so the joint measurement of $H,D$
is exact. Moreover,
\[
 \|(I-H)P'\|_2\le2t,\qquad
 \|PH\|_2\le 2\|PDP'\|_2/t .
\]
The first bound follows by discarding singular values at most $t$.
For the second, invert the singular values above $t$ and use
$P(I-D)P'=-PDP'$. Let $t$ tend to zero slowly enough for both
bounds to vanish. Separate tensor factors for the different equations
give the same conclusion for any finite list and preserve all
original normalized ranks.

\subsection{Multiplication in three subspaces}

\begin{proof}[Proof of Lemma~\ref{lem:affine}]
Write each contraction as $(u+v)/2$ for orthogonal matrices $u,v$
and each projection as $(I+u)/2$ for an orthogonal matrix with
$u^2=I$. For the first substitution we double the space for all
variables together. In singular vector bases replace each singular
value $\sigma$ on the two copies by the two rotations with angles
$\pm\arccos\sigma$. Their average is $\sigma I_2$. Returning to
the original left and right bases gives the two orthogonal matrices.

An adjoint of an orthogonal matrix is its inverse. Expand the
equations into rational linear combinations of words. Include the
empty word $1$, the letters, their formal inverses and all prefixes
needed to build the words. Record each multiplication $uv=w$,
including inverse relations and the squares of the projection letters.
We also use $1\cdot1=1$, $u\cdot1=u$ and $1\cdot u=u$ for every
word on the list.

Take a question with three outcomes $e_1,e_2,e_3$. For each $i<j$
and word $u$, we want an orthogonal map from subspace $j$ to
subspace $i$ as the off-diagonal block of a symmetric matrix $T$.
Write $E=e_i+e_j$ and $D=e_i-e_j$. Introduce projections
$P_{ij}(u),W$ and forbid both against the third outcome. Put
\[
 T=T_{ij}(u)=2P_{ij}(u)-E,\qquad
 3T+4D=5(2W-E).
\]
The second equation is an affine test. The forbidden pairs give
$T^2\simeq E$ and $(2W-E)^2\simeq E$. Since $3^2+4^2=5^2$,
squaring the test leaves $TD+DT\simeq0$. Both diagonal blocks of
$T$ are therefore small. With $X_{ij}(u)=e_iTe_j$ we have
\begin{equation}\label{eq:affine-block}
 T\simeq X_{ij}(u)+X_{ij}(u)^*,\qquad
 X_{ij}(u)X_{ij}(u)^*\simeq e_i,\qquad
 X_{ij}(u)^*X_{ij}(u)\simeq e_j .
\end{equation}

For each relation $uv=w$ we use an affine test to require that
\[
 S=I+T_{12}(u)+T_{23}(v)+T_{13}(w)
\]
equal three times a new projection. The $(1,3)$ block of
$S^2\simeq3S$ gives $X_{12}(u)X_{23}(v)\simeq X_{13}(w)$.
To compare the three matrices for a word we use the maps for
the empty word to bring them all to the first subspace. Put
\[
 J_1=e_1,\qquad J_i=X_{1i}(1)^*\ (i=2,3),\qquad
 U_{ij}(u)=J_i^*X_{ij}(u)J_j .
\]
By~\eqref{eq:affine-block}, $J_iJ_i^*\simeq e_i$ and
$J_i^*J_i\simeq e_1$. Hence $U_{12}(u)U_{23}(v)\simeq U_{13}(w)$.
For the empty word all three matrices agree with $e_1$ up to
$\simeq$, by definition for $12,13$ and by $1\cdot1=1$ for $23$.
The relations $u\cdot1=u$ and $1\cdot u=u$ now show that the three
matrices for $u$ agree up to $\simeq$. Thus $U_u=U_{12}(u)$ acts on
the first subspace and satisfies
\[
 U_u^*U_u\simeq e_1,\qquad U_uU_v\simeq U_w .
\]

In each expanded polynomial equation replace every word $u$ by
$T_{12}(u)$, including $T_{12}(1)$ for the constant term. These are
our last affine tests. Taking their $(1,2)$ blocks and multiplying
by $J_2$ gives the equations on the $U_u$ up to $\simeq$.

On the first subspace, round the generating letters to orthogonal
matrices by replacing every singular value by one, using
$|s-1|\le |s^2-1|$. For each projection letter the resulting matrix
$V$ satisfies $V^2\simeq e_1$. Round it further to the sign of
$(V+V^*)/2$, taking sign $+1$ at zero. On the unit circle the
distance to the nearer sign is at most $|z^2-1|$, so this change too
is $O(\varepsilon)$ in two-norm. The inverse and prefix equations
now give every $U_u$ to this accuracy as a word in the rounded
letters. Thus we recover a single tuple with residuals
$O(\varepsilon)$ in the original ambient norm.

To compare ranks, suppose $Y^*Y\simeq B$ for a projection $B$ in
dimension $N$. Then
\[
 \tau B\le \rank(Y)/N+O(\varepsilon^2).
\]
Indeed, $Y^*Y-B$ acts as minus the identity on the kernel of $Y$
inside the range of $B$. Applying this observation to both Gram
matrices in~\eqref{eq:affine-block} shows that the normalized ranks
of $e_i$ and $e_j$ differ by $O(\varepsilon^2)$, since the rank of
$X_{ij}(u)$ is at most the smaller of their ranks. The three
projections sum to the identity, so $\tau e_i=1/3+O(\varepsilon^2)$.

For the letter $u$ corresponding to $R_j$ we select the yes answer
$b_j$ of a new binary question. With $B=F_{b_j}$ we require
\[
 B\le P_{12}(1),\qquad B\le P_{12}(u)
\]
by forbidding the complementary answers. In the exact model the
two projections are onto the graphs of the identity and $2R_j-I$.
Their intersection consists of the vectors $(z,z,0)$ with
$R_j z=z$. The two inclusions allow the range of $B$ to be any
subspace of this intersection, even the zero subspace. Since
$s_j\ge0$, an upper bound on the selected rank suffices.

For arbitrary measurements the test for the first inclusion gives
 $e_3B\simeq0$ and $J_2e_1B\simeq e_2B$
by~\eqref{eq:affine-block}. The second test gives
$X_{12}(u)e_2B\simeq e_1B$. Thus for
$Y=\sqrt2\,e_1B$ we have
\[
 Y^*Y\simeq B,\qquad U_uY\simeq Y .
\]
Indeed, $Be_1B\simeq Be_2B$ by the first test and $J_2^*J_2\simeq e_1$.
The recovered projection $\widehat R_j$ therefore satisfies
$\widehat R_jY\simeq Y$. Applying the kernel estimate to
$\widehat R_jY$ gives $\tau B\le\tau\widehat R_j+O(\varepsilon^2)$.

All the $\widehat R_j$ belong to the same tuple, so we can
apply~\eqref{eq:body-support} with the normalized trace on the first
subspace and multiply by $\tau e_1$. This restores the ambient
divisor in every squared error. Since $0\le h_{\mathcal K}(s)\le\|s\|_1$
for $s\ge0$, we obtain~\eqref{eq:affine-support}. If the first
subspace is zero the kernel estimates alone suffice.

Finally, start with tuples approaching $p$. Use the actual word
products on three copies of the doubled space as the blocks
$X_{ij}(u)$. The matrices $T=X_{ij}(u)+X_{ij}(u)^*$ and
$(3T+4D)/5$ square to $E$ on their two subspaces, giving the
required projections. The product equations give $S^2=3S$ by block
multiplication. Take $B$ to project onto the whole intersection
described above. Its normalized rank is $\tau R_j/3$. Only the
expanded polynomial equations can have nonzero residuals, and these
tend to zero. The construction for affine equations then gives the
desired measurements with loss tending to zero.
\end{proof}

\section{Realizing a given capacity}\label{sec:grid}

We now construct the networks in Theorem~\ref{thm:range}.
Let $A>0$ be a finite number that we can approximate from below.
We work in nats. A separate Gaussian link of gain $g$ contributes
$D(g)=\tfrac12\log(1+g^2)$. We can choose a dyadic $g$ to supply
most of $A$. The difficulty is to obtain the remaining rate exactly.
We shall let a program that enumerates lower bounds on $A$ determine
one rank fraction in the interference channel. The same graph must work for
every program and every choice of $g$.

\subsection{Selecting a program}

Number the programs by the nonnegative integers. For integers $h\ge16$
and $0\le j<2^{8h}$, let $z_{h,j}$ be the supremum of zero and the
rational outputs of program $\nu_2(h)$ on input $(h,j)$, truncated
at one. Here $\nu_2(h)$ is the exponent of two in $h$. Each program
therefore occurs for arbitrarily large $h$. The integer $j$ will
specify the gain $g=j2^{-7h}$.

We associate a vertical segment with each pair $(h,j)$. We want a
linear functional that takes its maximum at the top of a prescribed
segment, even when we know none of the heights. For this purpose we
place the bases on a paraboloid. Write $j$ in base $2^h$ with eight
digits, including leading zeros, and let $J$ be the vector of digits.
In $\R^8$ put
\[
 x=x_{h,j}=\tfrac12\mathbf 1+2^{-h}e_1+\delta_h J,\qquad
 \delta_h=2^{-2h-2},\qquad y(x)=\tfrac34-\|x\|^2/32 .
\]
Let $\mathcal K$ be the closed convex hull of all the segments
\begin{equation}\label{eq:grid-segments}
 p_{h,j}(z)=(x,y(x)+\varepsilon_h z),\qquad
 0\le z\le z_{h,j},\qquad \varepsilon_h=2^{-5h}.
\end{equation}
This is the closed convex hull of a computably enumerable set of
rational points. Enumerate the bases and the successive upper endpoints
as we run all the programs in parallel. Every coordinate stays in a
fixed closed subinterval of $(0,1)$.

At $p_{h,j}(z_{h,j})$ every vector $(a,1)$ with
\begin{equation}\label{eq:grid-direction}
                      \|a-x/16\|\le\delta_h/64
\end{equation}
supports $\mathcal K$. Indeed, let $x'$ correspond to another pair
$(h',j')$, and put $H=\min(h,h')$ and $d=\|x-x'\|$. Then
$d\ge\delta_H$. For equal $h$ this follows from the spacing of the
digits. For unequal $h$ the first coordinates differ by at least
$(1-5/8)2^{-H}$. At the base point with coordinate $x$ the functional $(x/16,1)$
exceeds its value at the other base by exactly $d^2/32$. Raising the
second point decreases this difference by at most
$\varepsilon_H\le\delta_H^2/64$. A change of direction as
in~\eqref{eq:grid-direction} decreases it by at most $d\delta_h/64$. This proves the assertion.

\subsection{Choosing the gains}

Apply Lemmas~\ref{lem:body}, \ref{lem:affine} and~\ref{lem:packing}
to $\mathcal K$. The selected ranks in Lemma~\ref{lem:affine}
have a factor $1/3$, so the set in Proposition~\ref{prop:prices} is
$\mathcal K/3$. Write $L$ for the number of anchors per question
and $k$ for the number of scalar users, two per vertex. The vertices
in $V_0$ have target rank fraction $1/L$. Each of the nine coordinates
$p_m$ gives $L$ vertices $W_{\ell m}$ of target fraction $p_m/(3L)$.
We use identical input powers on these $L$ copies.

Take a sufficiently small positive dyadic $T<1/(40k)$. Use
Proposition~\ref{prop:prices} with $\sqrt r,\sqrt t,\sqrt\xi$ positive
dyadics. For a vertex of target fraction $w$, let $u,v$ be the two
active signal-to-noise ratios $c_i/r,z_i$. Its contribution to the rate
and its coefficient of rank in the doubled bound are
\[
 F(w,u,v)=\tfrac12[w\log(1+u)+(1-w)\log(1+v)],\qquad
 s(u,v)=\phi(u)-\phi(v).
\]
To obtain dyadic gains, take the input powers before normalization
to be $r \sigma_i^2,r\widetilde\sigma_i^2$, with $\sigma_i,\widetilde\sigma_i$ positive
dyadics. Thus
\begin{equation}\label{eq:grid-physical}
              u=\sigma_i^2/w,\qquad v=r\widetilde\sigma_i^2/(1-w).
\end{equation}
After normalization the first receiver has gains $\sigma_i,\sqrt t\,\widetilde\sigma_i$
from its own pair and $\sqrt{t\xi}\,\sigma_j$ from each incoming
neighbor $j$. The second has gains $\sqrt r\,\sigma_i,\sqrt r\,\widetilde\sigma_i$.
All are positive dyadics.

Use the same $\sigma_i,\widetilde\sigma_i$ throughout $V_0$. By density choose $u,v$
strictly within $t^2T$ of $T$, with $0<s(u,v)<\lambda/3$,
where $\lambda$ is the coefficient of the edge loss.
Let $C_{\rm ord}$ be the rate contribution of $V_0$ and put
\[
                  C_0=C_{\rm ord}+\frac{9L}{2}\log(1+T).
\]
Every individual rate is below $3T/4$. The codes in
Section~\ref{sec:core} obey the bound on every codeword.
The coefficient of total correlation in~\eqref{eq:labels} is uniform
over the choices of active ratios at this fixed $T$. For the interference sum put
$U(C)=C$ and give the separate link its own sender and receiver.
For one message use $U$ from Proposition~\ref{prop:exact} at the
computable center $C_0$, with a common upper bound on the dependence
coefficient for this $T$. In both cases $U$ is computable near $C_0$,
with continuous strictly positive derivative. Since $U(C_0)=O(k^2T)$,
we can take $T$ small enough that $U(C_0)<A$. We now fix $T$ and
all the parameters of $U$. We only need $U'(C_0)>0$ at this one value
of $T$.

For each fixed pair $(h,j)$ we must choose the gains without knowing
the height $z_{h,j}$, which can be noncomputable. The neighborhood of supporting directions
in~\eqref{eq:grid-direction} lets us do this. We choose the gains
at the \emph{base}
$p_{h,j}(0)$ of the segment. Put $\mu_h=2^{-h}$ and
$q=(x/16,1)$. For coordinate $m$, with $w=[p_{h,j}(0)]_m/(3L)$,
choose $\sigma_i,\widetilde\sigma_i$ at $i=W_{\ell m}$ in~\eqref{eq:grid-physical}
so that
\begin{equation}\label{eq:grid-nominal}
 \left|F(w,u,v)-\tfrac12\log(1+T)\right|<2^{-8h},\qquad
 \left|s(u,v)-\mu_h q_m\right|<2^{-8h}.
\end{equation}
Require also $|u-T|,|v-T|<t^2T/2$. These choices are possible for
all sufficiently large $h$, uniformly in $j$. Indeed the Jacobian
determinant of $(F,s)$ with respect to $(u,v)$ at $(T,T)$ is
$-\phi'(T)/(2(1+T))\ne0$. Apply the inverse function theorem with
$w$ in a compact subinterval of $(0,1)$, then use density. A fixed
search over dyadic pairs and increasing precisions finds such gains
by verifying the strict inequalities. This search uses only $(h,j)$
and the fixed constants.

Keep the powers fixed and let $C_{h,j}(z)$ be the sum of the expressions
$F$ at the ranks prescribed by~\eqref{eq:grid-segments}, now for
$0\le z\le1$. Only the last coordinate changes. Its rank fractions
increase by $\varepsilon_h z/(3L)$, so~\eqref{eq:grid-physical} changes
the active ratios and their rank coefficients by $O(\varepsilon_h)$.
The ratios stay in the required intervals. After dividing the nine
coefficients by the last one, the direction differs from $q$ by
$O((2^{-8h}+\varepsilon_h)/\mu_h)=O(2^{-4h})$.
Thus at $z=z_{h,j}$ the coefficients are positive and support
$\mathcal K$ by~\eqref{eq:grid-direction}. Their sum tends to zero.
Proposition~\ref{prop:prices} therefore gives the exact interference
sum $C_{h,j}(z_{h,j})$, with the individual rates attained together
in the closed region and the bound~\eqref{eq:exact-core}. We use
$C_{h,j}(z)$ at other heights only as a computable function.

\subsection{The remaining rate}

At fixed powers the derivative of $F$ with respect to $w$ is $s/2$.
There are $L$ copies of the last coordinate, each with
$dw/dz=\varepsilon_h/(3L)$. Consequently, uniformly in $j$ and
$0\le z\le1$,
\[
 C_{h,j}(0)=C_0+O(2^{-8h}),\qquad
 C_{h,j}'(z)=\Delta_h(1+o(1)),\qquad
 \Delta_h=\varepsilon_h\mu_h/6=2^{-6h}/6.
\]
The change in $U$ is asymptotic to $U'(C_0)\Delta_h$. The rounding
error in the rate of the separate link is $O(2^{-7h})=o(\Delta_h)$.

Choose a program that on input $(h,j)$ performs the search
in~\eqref{eq:grid-nominal} and enumerates all rational $z\in[0,1]$
for which
\begin{equation}\label{eq:grid-invert}
             D(j2^{-7h})+U(C_{h,j}(z))<A .
\end{equation}
It can do so by comparing upper approximations to the left side with
the given lower bounds on $A$. Run all these comparisons in parallel, since a false strict
inequality may never be decided. The program includes the fixed
data chosen above. It needs neither its own index nor the height
of the segment. It can ignore finitely many small $h$. Let $e$ be its
index and take $h$ arbitrarily large with $\nu_2(h)=e$.

Now choose $j$ so that $g=j2^{-7h}$ is nearest to the positive solution
$g_*$ of
\[
                 D(g_*)+U(C_0+\Delta_h/2)=A .
\]
The choice of $j$ can depend on the value of $A$. This is where we
use the freedom to choose a network without a uniform procedure
for finding it from a program for $A$. The solution tends to a
finite positive limit, so $0<j<2^{8h}$ for large $h$. Since
$D'(g)\le1/2$, we have
\[
 D(g)+U(C_{h,j}(z))-A
       =\Delta_h\bigl[U'(C_0)(z-\tfrac12)+o(1)\bigr].
\]
The left side is strictly increasing and changes sign in $(0,1)$.
The supremum of the outputs in~\eqref{eq:grid-invert} is exactly its
zero. By the definition of $\mathcal K$ this supremum is $z_{h,j}$.
The resulting capacity is therefore $A$.

Only the gains change with $A$. The graph, the number of users and
the number of relay copies were fixed before choosing $T$. Multiplying
a target in bits by $\log 2$ gives the same conclusion in bits.
For zero we may set the gains across a cut to zero, or set all the
direct gains to zero in the interference channel.

\appendix
\section{Entropy bound for dependent inputs}\label{sec:heat}

We prove Lemma~\ref{lem:heat}. A Gaussian maximizes entropy at fixed
covariance, but in~\eqref{eq:score} we subtract two entropies.
For instance, a decrease in $h(N_i)$ increases the score. Each signal
in $N_i$ also occurs in another observation. The output $Y_i=B_i+W_i$
contains $B_i$, and for each $j\to i$ we have $W_j=A_j+G_1$.
We bound the increase in the score by part of the loss at these
observations. Since $h(W_j)$ itself has a minus sign, we compare
$W_j$ with $V_j$ as we vary the noise variance.

Dependence poses a second problem. A small cross covariance can change
an output entropy to first order, whereas the mutual information
between two weakly correlated Gaussians is quadratic in their correlation.
For signals on orthogonal subspaces the trace of the cross covariance
vanishes. In general we choose two complementary subspaces and use the
energy each sender puts outside its own subspace to bound the first-order
term. We also need to estimate how well we can predict one word from the
others, even for laws with rare large values.

We first compare the score with a Gaussian score at the same
covariances, allowing an error that depends on the input law.
We then bound the Gaussian score by assigning each direction to
one of the two senders. The losses from limiting large variances
and separating the two senders will cover the error in the first
comparison.

Put $\gamma=(1-r)/t$, so $.49\le\gamma\le.51$, and let $\Delta\ge1$
bound both the indegrees and the outdegrees. Throughout the appendix
$C$ and the constant in $\lesssim$ may depend only on $\Delta$.
The letter $c$ denotes a positive absolute constant which may decrease
from line to line. Choose $\varepsilon>0$ sufficiently small depending
only on $\Delta$ and take
\[
 0<\xi\le\varepsilon^2,\qquad 0<t\le\varepsilon^4,
 \qquad \sigma=\varepsilon\sqrt{tT}.
\]
All traces in the appendix are ordinary traces.

\subsection{Conditioning on a common observation}

First suppose that the input words take finitely many values.
We condition on a single observation $U$ to reduce the correlation
between each word and the other words nearby. We also have to bound
the change in the score when we remove the conditioning. Let $X_\ell$
be the word of sender $\ell$ and $X$ the tuple. Write
\[
 \mathcal I_i=\{i\}\cup\{j:j\to i\},\qquad
 \mathcal S_i=\{A_j,B_j:j\in\mathcal I_i\},
\]
where the symbols in $\mathcal S_i$ denote senders. Each sender occurs
in at most $\Delta+1$ of these sets. Thus for any finite observation
$U$ we have
\begin{equation}\label{eq:heat-local}
 \sum_i\TC(X_{\mathcal S_i})\le(\Delta+1)\TC(X),\qquad
 \sum_i I(U;X_{\mathcal S_i})
 \le(\Delta+1)\big[I(U;X)+\TC(X)\big].
\end{equation}
Indeed, order the senders once. In the chain rule for total correlation
each word contributes its mutual information with the preceding words
in the set. Enlarging to all preceding words gives the first bound.
For the second, the contribution of $X_\ell$ to $I(U;X_{\mathcal S_i})$
is at most $I(X_\ell;U,X_{<\ell})$. Summing this upper bound once per
sender gives $I(U;X)+\TC(X)$.

We can choose a finite $U$ so that
\begin{equation}\label{eq:heat-conditioning}
 \E_U\TC(X\mid U=u)+\sigma^2 I(U;X)\lesssim \TC(X),
\end{equation}
where we average the total correlations of the conditional laws.
We also require the following for every $u$ of positive probability.
For $\ell\in\mathcal S_i$ put $J_\ell=X_{\mathcal S_i\setminus\{\ell\}}$.
Under the conditional law given $U=u$, every centered function of
$X_\ell$ must satisfy
\begin{equation}\label{eq:heat-correlation}
 \E\big|\E[f(X_\ell)\mid J_\ell]\big|^2
       \le \sigma^2\E|f(X_\ell)|^2 .
\end{equation}
Thus the maximal correlation between a word and the other words in
each of its neighborhoods is at most $\sigma$.

To choose $U$, color the senders so that the members of each
$\mathcal S_i$ all have different colors. A greedy coloring uses
at most $1+(\Delta+1)(2\Delta+1)$ colors. For a law $P$ of the words put
\[
 \Psi(P)=\TC_P(X)+\sum_H I_P(X_H;X_{H^c}),
\]
where $H$ runs over the color classes. Each summand is bounded by
$\TC_P(X)$. Among all decompositions of the given law into finitely
many laws $P_u$ with weights $\Pr(U=u)$, minimize
\[
 \E_U\Psi(P_u)+\sigma^2 I(U;X).
\]
The minimum exists. Up to the constant $\sigma^2 H(X)$, the quantity
to minimize is the last coordinate of a point in the convex hull of
$(P,\Psi(P)-\sigma^2 H_P(X))$ at a fixed first coordinate.
This hull is compact by continuity on the finite simplex. Comparison
with a constant $U$ gives~\eqref{eq:heat-conditioning}.

Under the conditional law for a fixed $u$ of positive probability,
reveal a bit $R$ by a channel from $X_\ell$ alone. The total
correlation decreases in expectation by
$\sum_{m\ne\ell}I(R;X_m)$. Each color term decreases by the information
$R$ gives about the side of the partition that excludes $\ell$.
Both identities follow by the chain rule since $I(R;X)=I(R;X_\ell)$.
For the color of $\ell$ the opposite side contains all of $J_\ell$,
so the expected decrease in $\Psi$ is at least $I(R;J_\ell)$.
By minimality we must have $I(R;J_\ell)\le\sigma^2 I(R;X_\ell)$.

Take $\Pr(R=1\mid X_\ell)=(1+v f(X_\ell))/2$ and let $v\to0$.
The quadratic terms in the binary entropy expansion give
\eqref{eq:heat-correlation}. The bound holds componentwise for vectors
and matrices. It also holds for functions with independent private
randomness, by conditioning first on $X_\ell$.

Draw the channel noises independently of $(X,U)$. In each conditional
law subtract the mean of each word. These translations preserve the
four entropies in~\eqref{eq:score} and can only increase the score by
reducing the energies. We work with one such centered conditional law
until we average over $U$.

\subsection{Gaussian reference laws}

We compare each entropy with that of a Gaussian. Write $G_H$ for a
centered Gaussian of covariance $H$ and $G_s$ for one of covariance
$sI$ as before. We use the same symbol for a vector and its law in
a divergence. Put $h_0(Z)=2h(Z)-n\log(2\pi e)$. For centered $Z$
and $H\succ0$, integration of the Gaussian log density gives
\begin{equation}\label{eq:heat-reference}
 h_0(Z)=\log\det H+\tr\big[H^{-1}(\Cov Z-H)\big]
               -2\KL(Z\Vert G_H).
\end{equation}
Write $C_i,S_i,T_i$ for the covariances of $A_i,B_i,L_i$, respectively,
and put
\[
 D_i=C_i+S_i,\qquad
 d_i=\KL(Y_i\Vert G_{I+D_i}),\qquad
 e_i=\KL(W_i\Vert G_{I+C_i}).
\]
We omit the cross covariance from the reference for $Y_i$ so that we
can use the same two input covariances in both channels. The cross
covariance then occurs in the trace term of~\eqref{eq:heat-reference}.

To obtain estimates independent of the largest input variance, we
cap the eigenvalues at $q=.10$ for the inputs and $Q=.15$ for the
interference. Write
\[
 C_i^b=\min(C_i,qI),\qquad S_i^b=\min(S_i,qI),\qquad
 T_i^b=\min(T_i,QI),\qquad w_i=\tr[(D_i-qI)_+] .
\]
Since $C_i,S_i\preceq D_i$, both $\tr(C_i-C_i^b)$ and
$\tr(S_i-S_i^b)$ are at most $w_i$ by ordered eigenvalue monotonicity.
To bound the excess for $T_i$, we compare it with the covariance
$T_i^0$ for independent senders. By~\eqref{eq:heat-correlation},
\begin{equation}\label{eq:heat-covariance}
 \kappa T_i^0\preceq T_i\preceq (2-\kappa)T_i^0,\qquad
 T_i^0=S_i+\xi\sum_{j\to i}C_j,\qquad
 \kappa=1-(\Delta+1)\sigma\ge .99 .
\end{equation}
Indeed, in any direction each pair of summands of $L_i$ has covariance
bounded in absolute value by $\sigma$ times the product of their
standard deviations. Sum the pairwise bounds and use $2ab\le a^2+b^2$.
If we replace $S_i,C_j$ by $S_i^b,C_j^b$ in the upper bound, the
resulting matrix is at most $QI$ since $(2-\kappa)q(1+\Delta\xi)\le Q$.
Taking traces on the spectral subspace of $T_i$ above $Q$ therefore
gives
\begin{equation}\label{eq:heat-tail}
 \tr(T_i-T_i^b)\lesssim \sum_{j\in\mathcal I_i}w_j .
\end{equation}

Replacing $C_i,S_i$ by $C_i^b,S_i^b$ in the two Gaussian references
increases either divergence by at most $2w_i$. For example, put
$H=I+D_i$ and $H_b=I+C_i^b+S_i^b$. Since $\Cov Y_i\preceq2H$ and
$H_b^{-1}-H^{-1}\succeq0$, the increase for $Y_i$ is at most
\[
 \tfrac12\tr\big[(H_b^{-1}-H^{-1})\Cov Y_i\big]
 \le\tr\big[H_b^{-1}(H-H_b)\big]\le 2w_i .
\]
The omitted log determinant term is nonpositive.

We use two Gaussian inequalities. For $Z_*\sim\mathcal N(m,H)$
with $H\succ0$, Talagrand's transportation inequality~\cite{Talagrand}
gives a coupling with
\begin{equation}\label{eq:heat-transport}
 \E\|Z-Z_*\|^2\le 2\|H\|_{\op}\KL(Z\Vert Z_*).
\end{equation}
In particular the right side bounds the squared difference of the
means. For densities $p,p_*$, Gross's logarithmic Sobolev
inequality~\cite{Gross} gives
\begin{equation}\label{eq:heat-sobolev}
 \KL(Z\Vert Z_*)\le
 \tfrac12\|H\|_{\op}\E\|\nabla\log(p/p_*)(Z)\|^2.
\end{equation}
Both forms follow by whitening the Gaussian. We apply
\eqref{eq:heat-sobolev} to finite Gaussian mixtures with positive
noise and finite relative Fisher information.

When we add independent Gaussian noise, we can also change the
signal. For any coupled $Z,Z'$, any reference law $Z_*$ and $M\succ0$,
\begin{equation}\label{eq:heat-shift}
 \KL(Z'+G_M\Vert Z_*+G_M)
 \le \KL(Z\Vert Z_*)+\tfrac12\E\|M^{-1/2}(Z'-Z)\|^2.
\end{equation}
Indeed, compare the pairs $(Z,Z'+G_M)$ and $(Z_*,Z_*+G_M)$.
Given $Z$, convexity bounds the conditional divergence in the chain
rule by the mean divergence of two Gaussian shifts. Dropping the first
coordinate gives~\eqref{eq:heat-shift} by data processing. In particular
we can take $Z_*$ to have the law of $Z$.

\subsection{Predictable parts of the signals}

To bound the cross covariances in~\eqref{eq:heat-reference}, we first
estimate conditional means. Fix a vertex $i$ and use $A,B,L,V,N,W,Y$
for its words and observations. Write
\[
 D=\TC(X_{\mathcal S_i}),\qquad
 B_0=B_{0,i}=\sum_{j\in\mathcal I_i}(d_j+t e_j+w_j).
\]
We claim that
\begin{equation}\label{eq:heat-predict}
 \|\E[A\mid J_A]\|_{L^2}
 +\|\E[B\mid A]\|_{L^2}+\|\E[L\mid A]\|_{L^2}
 \lesssim \sigma\sqrt{B_0}+\sqrt D .
\end{equation}
Here $\|Z\|_{L^2}^2=\E\|Z\|^2$. Applying~\eqref{eq:heat-correlation}
directly to the words would give a bound in terms of their full
energies. To obtain the smaller factor $B_0$, we apply it to a
difference from a Gaussian.

Put $p_\ell=\|\E[X_\ell\mid J_\ell]\|_{L^2}$ and consider a pair
$A_j,B_j$ in the neighborhood. Since $J_{A_j}$ contains the actual
$B_j$, we draw a new $\widetilde Y_j$ from the conditional law of
$Y_j$ given $A_j$ alone, with fresh randomness.
By~\eqref{eq:heat-transport} we can couple $\widetilde Y_j$ to
$Z\sim G_{I+C_j^b+S_j^b}$ with mean squared distance $O(d_j+w_j)$.
Draw $Z$ from $\widetilde Y_j$ alone. Now $\widetilde Y_j-Z$ depends
only on $A_j$ and private randomness, so by~\eqref{eq:heat-correlation}
its conditional mean given $J_{A_j}$ has $L^2$ norm at most
$C\sigma\sqrt{d_j+w_j}$. For $Z$ the Gaussian mean bound gives
\[
 \E\|\E[Z\mid J_{A_j}]\|^2\lesssim I(Z;J_{A_j})
 \le I(A_j;J_{A_j})\le D.
\]
To recover the conditional mean of $A_j$, write
\[
 \E[\widetilde Y_j\mid J_{A_j}]
 =\E[A_j\mid J_{A_j}]
     +\E\big[\E[B_j\mid A_j]\mid J_{A_j}\big].
\]
The last term has norm at most $\sigma p_{B_j}$ by
\eqref{eq:heat-correlation} and $A_j\in J_{B_j}$. Thus
$p_{A_j}\le C(\sigma\sqrt{d_j+w_j}+\sqrt D)+\sigma p_{B_j}$.
Interchanging $A_j,B_j$ and adding, we obtain
$p_{A_j}+p_{B_j}\lesssim\sigma\sqrt{d_j+w_j}+\sqrt D$ since
$\sigma\le1/2$. For each word in $L$, the other words $J_\ell$
include $A$. Summing over these words proves~\eqref{eq:heat-predict}.

The prediction bound estimates one factor in a cross term. For the
other we use the energy of $A$ outside a subspace and of $L$ inside
it. Let $E_i=\mathbf 1_{[T/2,\infty)}(C_i)$ project onto the sum of
the eigenspaces of $C_i$ with eigenvalues at least $T/2$. Put
\begin{equation}\label{eq:heat-errors}
 F=F_i=B_0+tT\tr\big[(I-E_i)C_i+E_iT_i\big],
 \qquad F_*=F+D/\sigma^2 .
\end{equation}
In comparing the score with its Gaussian counterpart, we obtain a
loss of order $d_i+t e_i$ with an error of order $\varepsilon F_i$,
apart from the term due to dependence. Large eigenvalues and overlap
between signals reduce the Gaussian score itself. We use this decrease
to bound the remaining terms of $F_i$.

For $1/2\le s\le2$, write $M_s=(sI+C_i+tT_i^b)^{-1}$. The cross
terms we need satisfy
\begin{equation}\label{eq:heat-cross}
 \big|\E A^\top(I+D_i)^{-1}B\big|
 +\big|\E A^\top M_s L\big|
 +\big|\E A^\top M_s^2 L\big|
 \lesssim \varepsilon F_* .
\end{equation}
In each term $\E A^\top M J$ split $A$ by $E_i$. On $I-E_i$ we
predict $J$ from $A$, and on $E_i$ we predict $A$ from $J_A$.
By~\eqref{eq:heat-predict} the predicted vectors have $L^2$ norm at
most $C\sigma\sqrt{F_*}$. For the other factors we claim that
\[
 \E\|(I-E_i)A\|^2+\E\|E_i M J\|^2\lesssim F/(tT).
\]
The first term has this bound by definition. For $J=B$ use
$\tr(E_i S_i)\le\kappa^{-1}\tr(E_i T_i)$ and the identity
\[
 S_i^{1/2}(I+D_i)^{-1}
 =(I+S_i^{1/2}(I+C_i)^{-1}S_i^{1/2})^{-1}S_i^{1/2}(I+C_i)^{-1}.
\]
The leftmost factor on the right is a contraction and the rightmost
one commutes with $E_i$. Hence
$\|S_i^{1/2}(I+D_i)^{-1}E_i\|_{\fro}^2\le\tr(E_i S_i)$.
For $J=L$, the contribution of $T_i-T_i^b$ is
$O(\sum_{j\in\mathcal I_i}w_j)$ by~\eqref{eq:heat-tail} and the
operator norm bound on $M_s$. To estimate the remaining term,
compare $M_s$ with $M_0=(sI+C_i)^{-1}$. We have
\[
 (M_s-M_0)E_i=-tM_s T_i^b M_0E_i,\qquad
 M_s^2-M_0^2=M_s(M_s-M_0)+(M_s-M_0)M_0.
\]
Thus for $k=1,2$ the Frobenius norm of
$[M_s^k-M_0^k]E_i$ is at most $Ct\sqrt{\tr(E_i T_i^b)}$,
since $M_0$ commutes with $E_i$ and $T_i^b\preceq QI$.
This bounds $\|(T_i^b)^{1/2} M_s^k E_i\|_{\fro}^2$
by $C\tr(E_i T_i^b)$. Cauchy--Schwarz and
$\sigma/\sqrt{tT}=\varepsilon$ now give~\eqref{eq:heat-cross}.

\subsection{Observing the interference at low power}

Since we subtract $h(N)$, we need an upper bound on the divergence
of a noisy observation of $L$ from its Gaussian reference. We also
use this bound at other signal powers when we replace the interference
in $V$. For all sufficiently small $s>0$ depending only on $\Delta$,
\begin{equation}\label{eq:heat-faint}
 \KL(\sqrt s L+G_1\Vert G_{I+sT_i^b})
 \lesssim s\sum_{j\in\mathcal I_i}
       \big[d_j+w_j+(s+\xi)e_j\big]+D .
\end{equation}
The extra factor $s+\xi$ on $e_j$ matters because the loss in the
comparison with $W_j$ is only of order $t e_j$. Each incoming $A_j$
already has the small gain $\sqrt\xi$. For $B$ we use the fact that
$Y=B+W$ contains the same $W$ whose divergence is $e_i$.

Consider $B$ alone. A star denotes the corresponding vector formed
with independent Gaussian inputs of covariances $C_i^b,S_i^b$.
We claim that
\begin{equation}\label{eq:heat-B}
 \KL(\sqrt s B+G_1\Vert G_{I+s S_i^b})
       \lesssim s\big[d_i+w_i+s e_i+D\big].
\end{equation}
We first bound the divergence after adding Gaussian noise to $B$.
To get the second factor $s$ on $e_i$, we keep a noisy copy of $Y$
as a second observation when we reduce the power of $B$.

Conditionally on $B$, couple $W$ to $W_*\sim G_{I+C_i^b}$ independent
of $B$. The mean conditional divergence equals the marginal divergence
plus $I(B;W)\le D$, so by~\eqref{eq:heat-transport} the mean squared
distance is at most $C(e_i+w_i+D)$. In~\eqref{eq:heat-shift}
take $Z=Y$, $Z'=B+W_*$, reference $Y_*$ and $M=2I-C_i^b\succeq I$.
The covariance of $W_*$ plus the added noise covariance is $3I$, so
\[
 \KL(B+G_3\Vert G_{3I+S_i^b})\lesssim d_i+w_i+e_i+D.
\]

Now take a fresh $G_3$ independent of $(A,B,W)$, and form
\[
 B'=B+G_3,\qquad Y'=B'+W,\qquad X_s=\sqrt s B'+G_{1-3s},
\]
with the last noise independent. Thus $X_s$ has the law of
$\sqrt s B+G_1$. Since $Y'=Y+G_3$, data processing gives
$\KL(Y'\Vert Y'_*)\le d_i+2w_i$. The joint divergence for
$(B',Y')$ equals that for $(B',W)$ and is therefore at most
$C(d_i+w_i+e_i+D)$ since $I(B';W)\le D$.

For each fixed $Y'=y$, couple $B'$ to the conditional Gaussian
reference given $Y'_* = y$. Its covariance is bounded by $(3+q)I$.
After multiplication by $\sqrt s$ and addition of $G_{1-3s}$,
\eqref{eq:heat-transport} and~\eqref{eq:heat-shift} bound the
conditional divergence for $X_s$ by $Cs$ times that for $B'$.
Averaging and adding back the marginal divergence for $Y'$ gives
\[
 \KL\big((X_s,Y')\Vert(X_{s,*},Y'_*)\big)
       \lesssim d_i+w_i+s(e_i+D).
\]
Now expand the same divergence in the opposite order and apply the
Gaussian mean bound to $Y'$ given $X_s$. The reference conditional
covariance is again bounded. Thus, up to a constant, the last right
side bounds the mean squared difference of the two conditional means
of $Y'$ evaluated at the actual observation $X_s$.

Write $\mu(x)=\E[B\mid X_s=x]$ and $\mu_*(x)$ for its Gaussian counterpart.
The two observations share the noise $G_3$. Regressing it on
$\sqrt s G_3+G_{1-3s}$ gives
\[
 \E[Y'\mid X_s]=(1-3s)\mu(X_s)+3\sqrt s X_s+\E[A\mid X_s].
\]
Under the reference law the last term is zero. Under the actual law
its squared $L^2$ norm is at most $C[\sigma^2(d_i+w_i)+D]$ by the
bound on $p_{A_i}$ and the conditional independence of $A$ and $X_s$
given $B$. It follows that
\[
 \E\|\mu(X_s)-\mu_*(X_s)\|^2\lesssim d_i+w_i+s e_i+D .
\]
Differentiating the Gaussian convolution gives
$\nabla\log p_{X_s}(x)=\sqrt s\,\mu(x)-x$, and likewise for the reference.
The difference of the scores has a factor $\sqrt s$. Squaring and
applying~\eqref{eq:heat-sobolev} proves~\eqref{eq:heat-B}.

To pass from $B$ to $L$, divide the unit noise into
$m=|\mathcal I_i|$ equal independent shares. Use~\eqref{eq:heat-B}
at $ms$ for the share of $B$. For each incoming $A_j$ we have,
at $u=ms\xi$,
\[
 \KL(\sqrt u A_j+G_1\Vert G_{I+uC_j^b})\lesssim u(e_j+w_j).
\]
Indeed, couple $W_j$ to its capped reference, multiply by $\sqrt u$
and add $G_{1-u}$, using~\eqref{eq:heat-shift}. The joint divergence
of all the observations from the product reference is the sum of
these marginal divergences plus their total correlation. The latter is
at most $D$ by data processing. Summing the observations and dividing
by $\sqrt m$ gives~\eqref{eq:heat-faint} with
$S_i^b+\xi\sum_{j\to i}C_j^b$ in place of $T_i^b$.

This last matrix is at most $QI$. Among Gaussian references of
covariance between $I$ and $(1+sQ)I$, the one in~\eqref{eq:heat-faint}
minimizes the divergence. Indeed, as a function of the precision
matrix $P$, we minimize $\tr[P(I+sT_i)]-\log\det P$.
At $P=(I+sT_i^b)^{-1}$ the gradient $s(T_i-T_i^b)$ is positive
semidefinite and supported where $P$ equals its lower bound
$(1+sQ)^{-1}I$. The directional derivative toward every feasible
matrix is therefore nonnegative. Convexity proves the assertion.

\subsection{Replacing the weak interference}\label{sec:replacement}

To bound $h_0(V)-h_0(W)$ from above, we replace $\sqrt t\,L$ in
$V$ by independent Gaussian noise of covariance $tT_i^b$. We can
then compare two observations of the same $A$,
\[
 A+G_R,\qquad W=A+G_1,\qquad R=rI+tT_i^b.
\]
Since $R\preceq (1-.34t)I$, we can add some noise to $V$ before
the replacement and still obtain the law of $W$ by adding more
noise afterwards. We estimate the replacement error at an
intermediate noise level.

Set $\theta=.01$ and $s=\theta t$. For $0\le u\le s$ put
\[
 V_u=V+G_u,\qquad V_u^\circ=A+G_{\Omega_u},\qquad
 \Omega_u=R+uI,\qquad \Sigma_u=C_i+\Omega_u.
\]
To compare the entropies as we add noise, we use Fisher information.
For a centered observation $H$ with density $p$, let
$g_H=-\nabla\log p$ and $\mathcal J(H)=\E[g_H(H)g_H(H)^\top]$.
All the observations here are finite mixtures of nondegenerate
Gaussians. Integration by parts gives $\E[g_H(H)H^\top]=I$ and
$\E[\nabla g_H(H)]=\mathcal J(H)$. Thus for any symmetric $P$,
\begin{equation}\label{eq:replacement-score}
 \E[(g_H(H)-PH)(g_H(H)-PH)^\top]
     =\mathcal J(H)-2P+P\Cov(H)P.
\end{equation}
Taking $P=(\Cov H)^{-1}$ gives $\mathcal J(H)\succeq(\Cov H)^{-1}$.
For $V_u^\circ$ the excess Fisher information is
\[
 j(u)=\tr\bigl(\mathcal J(V_u^\circ)-\Sigma_u^{-1}\bigr).
\]
In the upper bound on $h_0(V)$, adding noise after the replacement
gives the term $-\int_u^s j(x)\,dx$. This is why we can allow an
error proportional to $\sqrt{j(u)}$. The coefficient must be small
enough for averaging over an interval of length $s=\theta t$.

\begin{lemma}\label{lem:replacement}
For every $u\in[0,s]$,
\begin{equation}\label{eq:replacement-bound}
 h_0(V_u)-h_0(V_u^\circ)\lesssim
 \varepsilon F_*+\sqrt{\varepsilon t F_*j(u)}.
\end{equation}
\end{lemma}

\begin{proof}
Split off noise of variance $a=t/\varepsilon$ from $V_u$ so
that we can apply~\eqref{eq:heat-faint} at $t/a=\varepsilon$. Put
\[
 X_a=\sqrt t\,L+G_a,\qquad R_g=aI+tT_i^b\preceq2aI .
\]
We use two centered Gaussians $G,G'$ of covariance $R_g$.
To resample $A$ given the other words $J_A$, we couple $X_a$ to $G$
using $X_a$ alone. Then $(X_a,G)$ is independent of $A$ given $J_A$.
For the replacement itself we couple $G$ conditionally on $A$ to
$G'$ independent of $A$. With $\delta=X_a-G$ and $\delta'=X_a-G'$,
we have
\begin{equation}\label{eq:replacement-couplings}
 \E\|\delta\|^2+\E\|\delta'\|^2\lesssim\varepsilon F_*,
 \qquad \E\|G-G'\|^2\lesssim aD .
\end{equation}
Indeed, apply~\eqref{eq:heat-transport} to $X_a/\sqrt a$ and use
\eqref{eq:heat-faint} at $\varepsilon$. After multiplication by $a$,
the bound on $\E\|\delta\|^2$ is
$C[t\sum_{j\in\mathcal I_i}(d_j+w_j+(\varepsilon+\xi)e_j)+aD]$.
For the conditional coupling, $\E\|G-G'\|^2$ is at most
$4aI(A;G)\le4aD$. If $F_*=0$, the displacement $\delta'$ vanishes
and the lemma follows.

Fix $u$ and abbreviate $\Omega=\Omega_u$, $P=\Sigma_u^{-1}$,
$g=g_{V_u^\circ}$ and $j=j(u)$. With fresh noise
$Z=G_{r+u-a}$ we can take $V_u^\circ=A+Z+G'$ and $V_u=V_u^\circ+\delta'$.
Differentiation of the Gaussian mixture gives
\[
 \nabla g(y)=\Omega^{-1}
  -\Omega^{-1}\Cov(A\mid V_u^\circ=y)\Omega^{-1}
  \preceq 2I.
\]
We bound the entropy of $V_u$ by its cross entropy at the density of
$V_u^\circ$. Taylor's inequality for the negative log density gives
\begin{equation}\label{eq:replacement-taylor}
 h_0(V_u)-h_0(V_u^\circ)\le
 2\E[(\delta')^\top g(A+Z+G')]+2\E\|\delta'\|^2.
\end{equation}
The last term is $O(\varepsilon F_*)$ by~\eqref{eq:replacement-couplings}.
For the first term, consider $f(y)=g(y)-Py$. By~\eqref{eq:replacement-score}
we have $\E\|f(V_u^\circ)\|^2=j$, so Cauchy--Schwarz alone would give
a bound of order $\sqrt{\varepsilon F_*j}$ for the contribution of
$f$. We need the extra factor $\sqrt t$ in~\eqref{eq:replacement-bound}.

Since $Z$ is independent of $(A,G',\delta')$, we can first average
$g(A+Z+G')$ over $Z$. At fixed $A$ we expand the resulting function
of $G'$ in Hermite polynomials. The constant term is
$PA+\E[f(V_u^\circ)\mid A]$. Since $\E[\delta'\mid A]=\sqrt t\,\E[L\mid A]$,
its contribution in~\eqref{eq:replacement-taylor} is bounded in
absolute value by
\[
 2\sqrt t\,|\E[A^\top PL]|+
 2\sqrt{tj}\,\bigl(\E\|\E[L\mid A]\|^2\bigr)^{1/2}
 \lesssim \varepsilon F_*+\sqrt{\varepsilon t F_*j}
\]
by~\eqref{eq:heat-cross} and~\eqref{eq:heat-predict}.

Only $f$ contributes in degrees two and higher. Averaging over $Z$
reduces the $L^2$ norm of these terms to at most $Ca\sqrt j$.
Indeed, $\Omega$ and $R_g$ are diagonal in an eigenbasis of $T_i^b$.
In this basis the standardized coordinates of $Z+G'$ and $G'$ have
correlations $\rho_\ell=\sqrt{(R_g)_{\ell\ell}/\Omega_{\ell\ell}}\le2\sqrt a$.
Conditional expectation multiplies the Hermite polynomial of
multi-index $\nu$ by $\prod_\ell\rho_\ell^{\nu_\ell}$, as follows
by conditioning its generating function $\exp(x^\top y-\|x\|^2/2)$.
For $|\nu|\ge2$ the factor is at most $4a$. Applying this bound at
each $A$ and averaging the squared norms gives the claimed estimate.
Thus the contribution in~\eqref{eq:replacement-taylor} is at most
$Ca\sqrt{\varepsilon F_*j}$, with $a\le\sqrt t$.

In degree one this argument gives only a factor of order $\sqrt a$.
By Gaussian integration by parts the linear term is $H(A)G'$, where
\[
 H(A)=\E[\nabla g(V_u^\circ)\mid A],\qquad
 J=\E H(A)=\mathcal J(V_u^\circ),\qquad M(A)=H(A)-J.
\]
For the contribution of the mean $J$, use $0\preceq J\preceq2I$
and expand $X_a=G'+\delta'$ to obtain
\[
 2\E[(\delta')^\top JG']
   =t\tr[J(T_i-T_i^b)]-\E[(\delta')^\top J\delta']
   \lesssim t B_0
\]
by~\eqref{eq:heat-tail}. For the centered part $M(A)$, we have
\begin{equation}\label{eq:replacement-bessel}
 \E\|M(A)\|_{\fro}^2\le\E\|H(A)-P\|_{\fro}^2\le 2j .
\end{equation}
Indeed, at fixed $A$ the linear coefficients of $f(A+G_\Omega)$
in the standard Gaussian coordinates $\Omega^{-1/2}G_\Omega$ form the
matrix $(H(A)-P)\Omega^{1/2}$. Apply Bessel's inequality and use
$\Omega\succeq I/2$.

If $A$ were independent of the other words, we could take $G'=G$.
Then $\E[(\delta')^\top M(A)G']$ would vanish by centering.
For dependent words we have to allow for large negative eigenvalues
of $\nabla g$. We separate the directions in which $M=M(A)$ has large
eigenvalues in absolute value. Choose the threshold so that the
expected number of these directions is at most $2F_*$. Put
\[
 h=1+\sqrt{j/F_*},\qquad
 P_h=\ind_{(h,\infty)}(|M|),\qquad M_h=P_h M ,
\]
where $P_h$ is a spectral projection.
By~\eqref{eq:replacement-bessel}, $\E\rank P_h\le2j/h^2\le2F_*$.
On this subspace we can observe $L$ with more Gaussian noise, since
the expected energy of the projected noise is proportional to the
expected rank. This improves the bound in~\eqref{eq:replacement-couplings}
to
\begin{equation}\label{eq:replacement-high}
 \E\|P_h\delta'\|^2\lesssim\varepsilon^2F_*.
\end{equation}
Indeed, take $v=\varepsilon^2$ and couple $\sqrt v\,L+G_1$
conditionally on $A$ to a Gaussian of covariance $I+vT_i^b$
independent of $A$. By~\eqref{eq:heat-transport}, \eqref{eq:heat-faint}
and $I(A;L)\le D$, the mean squared distance is at most
$C[v\sum_{j\in\mathcal I_i}(d_j+w_j+(v+\xi)e_j)+D]$. The projection
of the Gaussian has expected squared norm at most $2\E\rank P_h$.
Since $G_1$ is fresh,
\[
 \E\|P_h(\sqrt v\,L+G_1)\|^2
   =v\E\|P_hL\|^2+\E\rank P_h .
\]
Multiply the resulting bound by $t/v$ to estimate $t\E\|P_hL\|^2$.
The two noise terms $G_a,G'$ in $\delta'$ each have expected squared
norm at most $2a\E\rank P_h$ after projection. Thus
\[
 \E\|P_h\delta'\|^2
 \lesssim (a+t/v)\E\rank P_h+(t+v+\xi) B_0+(t/v)D
 \lesssim\varepsilon^2 F_* .
\]
The same estimate holds for $P_h$ evaluated at an independent copy of
$A$. Since $G'$ is independent of $A$,
$\E\|M_hG'\|^2\le 2a\E\|M_h\|_{\fro}^2\le4aj$.
Using $M_h=P_hM_h$, Cauchy--Schwarz and~\eqref{eq:replacement-high},
we obtain
\[
 \big|\E[(\delta')^\top(M_h-\E M_h)G']\big|
 \lesssim \sqrt{\varepsilon t F_*j}.
\]
Here we used the independent copy for the term $\E M_h$.

It remains to consider $M_c=M-M_h+\E M_h$. This matrix is centered,
with $\|M_c\|_{\op}\le 2h$ and $\E\|M_c\|_{\fro}^2\le 2j$.
To use the small correlation with $J_A$, we return to the first
coupling. Change $\delta'$ to $\delta$ and then $G'$ to $G$.
By~\eqref{eq:replacement-couplings} and the independence of $G'$ and $A$,
\begin{align*}
 \big|\E[(\delta')^\top M_cG']-\E[\delta^\top M_cG]\big|
 &\lesssim \sqrt{aD}\bigl(\sqrt{aj}+h\sqrt{\varepsilon F_*}\bigr)\\
 &\lesssim\varepsilon F_*+\sqrt{\varepsilon t F_*j}.
\end{align*}
We used $D\le\varepsilon^2 F_*$ and $h\sqrt{F_*}=\sqrt{F_*}+\sqrt j$.

Given $J_A$, the pair $(\delta,G)$ is independent of $A$. This
allows us to reduce the variance of $M_c$ without changing the
expectation of $\delta^\top M_cG$. Conditionally on $J_A$, draw
$m=\lceil1/\varepsilon\rceil$ independent copies $A_1',\ldots,A_m'$
of $A$, independently of $(\delta,G)$. Put
$\overline M=m^{-1}\sum_\ell M_c(A_\ell')$. Then
\[
 \E[\delta^\top M_cG]=\E[\delta^\top\overline M G],\qquad
 \E\|\overline M\|_{\fro}^2
 \le (m^{-1}+\sigma^2)\E\|M_c\|_{\fro}^2
 \lesssim\varepsilon j .
\]
For the second bound, averaging reduces the conditional variance by a
factor $m$. Applying~\eqref{eq:heat-correlation} to each entry of
$M_c(A)$ bounds the squared conditional mean.

The copies may still depend on $G$. By data processing their mutual
information with $G$ is at most
$I((A_\ell')_\ell;J_A)\le mI(A;J_A)\le mD$, where we used conditional
independence and subadditivity of entropy. Given the copies, couple
$G$ to a Gaussian $\widetilde G$ of the same law independent of them.
The mean squared distance is at most $4amD$. Thus
\[
 \E\|\overline M G\|^2
 \lesssim a\varepsilon j+h^2amD
 \lesssim t(j+F_*),
\]
using $\|\overline M\|_{\op}\le2h$ for $G-\widetilde G$ and
independence for $\widetilde G$. Cauchy--Schwarz with
\eqref{eq:replacement-couplings} now gives
$|\E[\delta^\top\overline M G]|\lesssim
\sqrt{\varepsilon t F_*j}+\varepsilon F_*$. This proves
\eqref{eq:replacement-bound}.
\end{proof}

\subsection{Choice of noise level}

We compare $V$ with $V_s^\circ$ by adding noise to $V$ up to $u$,
making the replacement at $u$ and then adding noise to $V_u^\circ$
up to $s$. We need a lower bound on the entropy increase over each
of these intervals.

For a finite-valued vector $H$ and a differentiable path of positive
noise covariances $N_x$, the derivative of $h_0(H+G_{N_x})$ is
$\tr[\mathcal J(H+G_{N_x})N'_x]$. Indeed the density satisfies
$2\partial_x p=\tr(N'_x\nabla^2 p)$, and integration by parts gives
the formula of de Bruijn. Apply it to $V_x=A+\sqrt t\,L+G_{r+x}$.
Using~\eqref{eq:replacement-score} with $P=\Sigma_x^{-1}$ gives
\begin{align*}
 \frac{d}{dx}h_0(V_x)
 &\ge\tr\Sigma_x^{-1}
   -t\tr[\Sigma_x^{-2}(T_i-T_i^b)]
   -2\sqrt t\,\E[A^\top\Sigma_x^{-2}L]\\
 &\ge \frac{d}{dx}\log\det\Sigma_x-C\varepsilon F_*
\end{align*}
by~\eqref{eq:heat-tail} and~\eqref{eq:heat-cross}. For $V_x^\circ$ the
derivative is precisely $\tr\Sigma_x^{-1}+j(x)$. Integrate the first
bound from $0$ to $u$ and the second identity from $u$ to $s$.
Using~\eqref{eq:replacement-bound} at $u$ gives
\[
 h_0(V)-\log\det\Sigma_0
 \le h_0(V_s^\circ)-\log\det\Sigma_s+C\varepsilon F_*
    +b\sqrt{j(u)}-\int_u^s j(x)\,dx ,
 \qquad b=C\sqrt{\varepsilon t F_*}.
\]
To complete the square we want a linear weight on $\sqrt j$ and a
quadratic weight on $j$. We therefore average over $u$ with density
$2u/s^2$ on $[0,s]$. By Fubini, the last two terms average to
\[
 \frac1{s^2}\int_0^s
      \bigl(2ub\sqrt{j(u)}-u^2j(u)\bigr)\,du
 \le \frac{b^2}{s}\lesssim\varepsilon F_* .
\]

It remains to compare $V_s^\circ$ with $W$. We decrease the noise
covariance from $I$ to $\Omega_s$ along the segment
$N_x=I+x(\Omega_s-I)$, $0\le x\le1$. Then
$N'_x\preceq-(.49-Q-\theta)tI=-.33tI$. Write
$H_x=A+G_{N_x}$, $K_x=C_i+N_x$ and
$j_x=\tr(\mathcal J(H_x)-K_x^{-1})$. The matrix in this trace is
positive semidefinite. Hence
\[
 \frac{d}{dx}\bigl[h_0(H_x)-\log\det K_x\bigr]\le-.33t\,j_x .
\]
To obtain a loss of order $t e_i$, we show that $e_i\le C(j_x+w_i)$
with an absolute constant. We first use the Gaussian reference of
covariance $K_b=C_i^b+N_x$, since $K_b\preceq(1+q)I$ bounds the
constant in~\eqref{eq:heat-sobolev}. By~\eqref{eq:replacement-score},
the squared relative score has mean
\[
 j_x+\tr[K_b^{-1}(C_i-C_i^b)K_b^{-1}]
     -\tr(K_b^{-1}-K_x^{-1})\le j_x+4w_i .
\]
Thus the divergence to this reference is at most $C(j_x+w_i)$.
Among Gaussian references the one with covariance $K_x$ minimizes
the divergence since $K_x=\Cov H_x$. Adding independent noise of
covariance $I-N_x$ to both laws gives $W$ and its Gaussian reference,
so data processing gives the claimed bound on $e_i$. Integrating
from $W$ to $V_s^\circ$ and using $tw_i\le\varepsilon F$ now gives,
for an absolute $c>0$,
\begin{equation}\label{eq:replacement-end}
 h_0(V)-h_0(W)
 \le \log\det(C_i+rI+tT_i^b)-\log\det(I+C_i)
     -ct e_i+C\varepsilon F_* .
\end{equation}

\subsection{Combining the entropy bounds}

We have bounded $h_0(V)-h_0(W)$ from above. It remains to bound
$h_0(N)$ from below and $h_0(Y)$ from above. Put $R_i=rI+tT_i^b$.
For $N$ the trace term in~\eqref{eq:heat-reference} is
$t\tr[R_i^{-1}(T_i-T_i^b)]\ge0$. Taking $s=t/r$ in~\eqref{eq:heat-faint}
gives
\[
 h_0(N)\ge\log\det R_i-C\big[(t+\xi)B_0+D\big].
\]
For $Y$ we use~\eqref{eq:heat-reference} and~\eqref{eq:heat-cross} to obtain
\[
 h_0(Y)=\log\det(I+D_i)-2d_i+2\E A^\top(I+D_i)^{-1}B
        \le\log\det(I+D_i)-2d_i+C\varepsilon F_*.
\]
The log determinants and the energy terms form the Gaussian score
\[
 f_i(C,S,Z)=\log\det(C+rI+tZ)-\log\det(rI+tZ)
        +\log\det(I+C+S)-\log\det(I+C)-\tr(\alpha_i C+\beta_i S).
\]
Recall that $D=\TC(X_{\mathcal S_i})$ and $F_*=F_i+D/\sigma^2$.
Since $t+\xi\le 2\varepsilon^2$, we can sum the entropy bounds,
including~\eqref{eq:replacement-end}, and use~\eqref{eq:heat-local}
to obtain
\begin{equation}\label{eq:heat-score}
 \mathcal S(X)\le
 \sum_i f_i(C_i,S_i,T_i^b)-c\sum_i(d_i+t e_i)
       +C\varepsilon\sum_i F_i+C\sigma^{-2}\TC(X).
\end{equation}
Here $X$ still has the centered conditional law for a fixed $u$.

\subsection{From covariances to projections}\label{sec:loss}

Fix the sum of the two senders' variances in one direction at
vertex~$i$. How should they divide it? We bound their contribution
to the Gaussian score by a strictly convex function of the first
sender's share. Its maximum occurs at an endpoint. The loss when
both senders use the same direction also helps bound the error
involving $F_i$ in~\eqref{eq:heat-score}.

For strict convexity it helps to have $C_i+S_i\preceq qI$.
We obtain this bound by applying the same contraction to both
covariances. Write
\[
 Z_i=h(D_i),\qquad h(s)=
 \begin{cases}
  1 & 0\le s\le q,\\
  \sqrt{q/s} & s>q,
 \end{cases}
 \qquad C_i'=Z_i C_i Z_i,\qquad S_i'=Z_i S_i Z_i .
\]
Then $C_i'+S_i'=\min(D_i,qI)$ and the trace decreases by $w_i$.
To estimate the change in each covariance separately, we show that
in the ordinary trace norm
\begin{equation}\label{eq:loss-trace}
 \|C_i-C_i'\|_*+\|S_i-S_i'\|_*\le 6w_i .
\end{equation}
Indeed, for either covariance $H$ we have $0\preceq H\preceq D_i$.
Thus $H=D_i^{1/2} U D_i^{1/2}$ with $0\preceq U\preceq I$, by
inverting on the support of $D_i$. Since $\|D_i^{1/2}Z_i\|_{\op}\le\sqrt q$,
\[
 \|(I-Z_i)H Z_i\|_*
 \le \sqrt q\,\tr\big((I-Z_i)D_i^{1/2}\big)\le w_i,
 \qquad
 \tr\big((I-Z_i)H(I-Z_i)\big)\le w_i .
\]
Both bounds follow by summing over the eigenvalues of $D_i$ above $q$.
Expanding $H$ on both sides with $I=Z_i+(I-Z_i)$ proves~\eqref{eq:loss-trace}.

We also replace the interference covariance by
$T_i'=\kappa(S_i'+\xi\sum_{j\to i}C_j')$, so $T_i'\preceq QI$.
For some absolute $c>0$ these changes give
\begin{equation}\label{eq:loss-clip}
 \sum_i f_i(C_i,S_i,T_i^b)
 \le \sum_i f_i(C_i',S_i',T_i')-c\sum_i w_i .
\end{equation}
To see this, first hold $T_i^b$ fixed. The derivative of
$\log(1+s)-s/(1+T)$ on $[q,\infty)$ is at most $1/1.10-1/1.01$.
Thus clipping increases $\log\det(I+D_i)-\tr(D_i)/(1+T)$ by at least
$(1/1.01-1/1.10)w_i$. The two energy coefficients differ from
$1/(1+T)$ by $O(t)$. Also, the gradient in $C$ of
$\log\det(C+rI+tT_i^b)-\log\det(I+C)$ is
\[
 (C+rI+tT_i^b)^{-1}-(I+C)^{-1}.
\]
By the resolvent identity its operator norm is $O(t)$ for all
$C\succeq0$. The remaining change at fixed $T_i^b$ is therefore
$O(tw_i)$ by~\eqref{eq:loss-trace}.

To change the interference covariance, we use the gradient of $f_i$
in its third argument $Z$. It is
$t[(C+rI+tZ)^{-1}-(rI+tZ)^{-1}]$, which lies between $-(t/r)I$ and
zero. Replacing $T_i^b$ by $T_i$ decreases the score by at most
$(t/r)\tr(T_i-T_i^b)$. Decreasing $T_i$ to $\kappa T_i^0$
by~\eqref{eq:heat-covariance} can only increase the score.
The last change, from $\kappa T_i^0$ to $T_i'$, can decrease the
score by at most $(t/r)\|\kappa T_i^0-T_i'\|_*$. By~\eqref{eq:heat-tail}
and~\eqref{eq:loss-trace}, the two upper bounds on the decreases sum
over the graph to $O_\Delta(t\sum_i w_i)$. This proves~\eqref{eq:loss-clip}
for sufficiently small $t$.

We now estimate separately the losses due to $B_i$ and to the
incoming signals $A_j$. For $X,Z\succeq0$, set $U=X(rI+X)^{-1}$
and $H=Z(rI+Z)^{-1}$. Adding $Z$ to the noise covariance $rI$
reduces the first channel's log determinant difference by
\[
 \log\det(I+X/r)-\log\det(rI+X+Z)+\log\det(rI+Z)
 =-\log\det(I-UH)\ge\tr(UH).
\]
Indeed, $(rI+X)(I-UH)(rI+Z)=r(rI+X+Z)$, and $UH$ has the same
eigenvalues as $U^{1/2}HU^{1/2}$. These lie in $[0,1)$, where
$-\log(1-s)\ge s$.

Take $X=C_i'$ and $Z=tT_i'$. We have $H\succeq tT_i'/(r+tQ)$.
For the terms in $\tr(UH)$ due to incoming signals we also use
$U\succeq C_i'/(r+q)$. For the term due to $S_i'$ we keep the
exact factor $U$ to prove strict convexity.

In an orthonormal eigenbasis of $C_i'$, let $x_\ell$ be its eigenvalues
and $y_\ell$ the diagonal entries of $S_i'$. Put
$s_\ell=x_\ell+y_\ell\le q$. The preceding bounds and Hadamard's
inequality for $\det(I+C_i'+S_i')$ give
\[
 f_i(C_i',S_i',T_i')\le\sum_{\ell=1}^n g(x_\ell,s_\ell)
 -\frac{\kappa t\xi}{(r+q)(r+tQ)}\sum_{j\to i}\tr(C_i'C_j'),
\]
where
\[
 g(x,s)=\log(1+s)-\beta_i s+\log(1+x/r)-\log(1+x)
       -(\alpha_i-\beta_i)x-\frac{\kappa t x(s-x)}{(r+x)(r+tQ)} .
\]
For fixed $s$ the last term makes $g$ strictly convex in $x$. Indeed,
\[
 g_{xx}(x,s)=\frac{1}{(1+x)^2}-\frac{1}{(r+x)^2}
       +\frac{2\kappa t r(r+s)}{(r+tQ)(r+x)^3}.
\]
Since $r=1-\gamma t$, the quotient $g_{xx}/t$ differs from
$2[\kappa(1+s)-\gamma]/(1+x)^3$ by $O(t)$ uniformly on
$0\le x\le s\le q$. Thus $g_{xx}\ge ct$ since $\kappa\ge .99$
and $\gamma\le .51$.

The endpoint functions
\[
 g(0,s)=\log(1+s)-\beta_i s,\qquad
 g(s,s)=\log(1+s/r)-\alpha_i s
\]
attain their maxima $b_i,a_i$ at $z_i,c_i$, respectively.
Their second derivatives are bounded above by a negative absolute
constant, so both decrease at least quadratically away from their
maxima. Put $y=s-x$, $p=x/s$ for $s>0$ and $p=0$ for $s=0$.
Applying the chord bound to the convex function $g(x,s)-ct x^2/2$
and using the two endpoint estimates gives
\begin{equation}\label{eq:loss-chord}
 g(x,s)\le (1-p)b_i+p a_i
 -c\big[(1-p)(s-z_i)^2+p(s-c_i)^2+txy\big].
\end{equation}

To obtain the rank term in~\eqref{eq:rank}, we must choose either
$a_i$ or $b_i$ for each direction. Assign the direction to the first
sender if $x\ge T/2$ and to the second otherwise. Put
$u=\mathbf 1_{\{x\ge T/2\}}$. The variance of the other sender in
this direction is $m=(1-u)x+uy=s|p-u|$. Replacing $p$ by $u$ in
the first two terms of~\eqref{eq:loss-chord} changes their sum by at
most $C t^2T^2|p-u|$, since $\phi'(v)=v/(1+v)^2$ and both $c_i/r$
and $z_i$ lie within $t^2T$ of $T$.

If $s\ge 3T/4$, the selected sender has variance at least $T/4$.
Thus $xy\ge Tm/4$ and $T^2|p-u|\le 4Tm/3$. If $s<3T/4$, both $c_i$
and $z_i$ exceed $s$ by at least $T/8$ for small $t$. The two
squared terms in the brackets then contribute at least $T^2/64$,
while $Tm\le T^2$. In either case we can subtract the rounding
error from the loss in~\eqref{eq:loss-chord} and still obtain,
after decreasing $c$,
\[
 g(x,s)\le (1-u)b_i+u a_i-ct(xy+Tm).
\]

The directions assigned to the first sender span the range of
$P_i=\mathbf 1_{[T/2,\infty)}(C_i')$. Put
\[
 L'=\sum_i\left[T\,\tr\big((I-P_i)C_i'+P_iS_i'\big)
               +\tr(C_i'S_i')\right]
     +\xi\sum_{j\to i}\tr(C_i'C_j').
\]
The sum of $xy$ over the basis is exactly $\tr(C_i'S_i')$, even
when the two covariances do not commute. The sum of $m$ is
$\tr((I-P_i)C_i'+P_iS_i')$. Adding the losses on the incoming edges
and using~\eqref{eq:loss-clip} gives
\begin{equation}\label{eq:loss-final}
 \sum_i f_i(C_i,S_i,T_i^b)
 \le \sum_i\big[a_i\tr P_i+b_i(n-\tr P_i)\big]
        -c\left(\sum_i w_i+t L'\right).
\end{equation}

The error $F_i$ involves the projection $E_i$ before clipping,
whereas $L'$ involves $P_i$ after clipping. We compare the two trace
terms in~\eqref{eq:heat-errors} with the terms in $L'$ to show that
\begin{equation}\label{eq:loss-budget}
 \sum_i F_i\le C_\Delta
       \left[\sum_i(d_i+t e_i+w_i)+t L'\right].
\end{equation}
Indeed, the ordered eigenvalues of $C_i'$ are bounded by those of
$C_i$, since $C_i'$ has the same eigenvalues as
$C_i^{1/2}Z_i^2 C_i^{1/2}\preceq C_i$. Their total decrease is at
most $w_i$ because the trace of $S_i$ also decreases. Each
eigenvalue of $C_i$ below $T/2$ corresponds to an eigenvalue of
$C_i'$ below $T/2$, so
\[
 \tr((I-E_i)C_i)\le\tr((I-P_i)C_i')+w_i .
\]
For the other term, $TE_i\preceq 2C_i^b$ and~\eqref{eq:heat-covariance}
give $T\tr(E_iT_i)\le 3\tr(C_i^b T_i^0)$. We replace one factor at
a time so that the other has bounded operator norm. First replace
$S_i,C_j$ in $T_i^0$ by $S_i',C_j'$ with $C_i^b$ fixed. Then
replace $C_i^b$ by $C_i'$. By~\eqref{eq:loss-trace} and
$\tr(C_i-C_i^b)\le w_i$, the total error is $O_\Delta(\sum_i w_i)$.
The resulting products are precisely those in $L'$. Since each
vertex belongs to at most $1+\Delta$ of the sets $\mathcal I_i$,
this proves~\eqref{eq:loss-budget}.

Finally, $L'$ also bounds the overlap of the projections on each
edge. Since $C_i'\succeq (T/2)P_i$, we have
\[
 t\xi T^2\sum_{j\to i}\tr(P_iP_j)\le 4tL'.
\]

\subsection{Averaging over the conditioning variable}

Combining~\eqref{eq:heat-score} and~\eqref{eq:loss-final} gives
a loss of at least
$c[\sum_i(d_i+t e_i+w_i)+tL']$.
By~\eqref{eq:loss-budget} the error $C\varepsilon\sum_i F_i$ is at most
half this loss if we choose $\varepsilon$ small enough depending only
on $\Delta$. The remaining multiple of $tL'$
is at least the edge penalty in~\eqref{eq:rank} for a sufficiently
small absolute $c_{\rm e}>0$. Thus for each centered conditional law
\[
 \mathcal S(X)\le\max_P\mathcal R(P)+C\sigma^{-2}\TC(X).
\]
Although the projections may depend on $u$, the maximum is the
same for every $u$.

Return to the original law. By~\eqref{eq:heat-conditioning} the mean
conditional total correlation is at most $C\TC(X)$. When we remove
the conditioning in~\eqref{eq:score}, only the two positive entropy
terms can increase the score. The increase in twice their sum is
\[
 2\sum_i\big[I(U;V_i)+I(U;Y_i)\big]
 \le 4\sum_i I(U;X_{\mathcal S_i})\lesssim \sigma^{-2}\TC(X)
\]
by data processing, \eqref{eq:heat-local} and~\eqref{eq:heat-conditioning}.
The original energy terms are at least as large as their averages
after centering. This proves~\eqref{eq:heat} for finite input laws.

For general inputs of finite second moments, truncate and quantize
each word separately so that it converges in mean square. These
operations cannot increase total correlation. Each sum before
addition of noise also converges in mean square, say $Z_m\to Z$.
By~\eqref{eq:heat-shift} the divergence of $Z_m+G_H$ from $Z+G_H$
tends to zero for every fixed $H\succ0$. The negative log density
of $Z+G_H$ is continuous and grows at most quadratically by Jensen's
inequality applied to the Gaussian mixture. The squared norms are
uniformly integrable, so the cross entropies converge. The four
entropies therefore converge as well, which proves Lemma~\ref{lem:heat}.

\section*{Formal verification}
\pdfbookmark[1]{Formal verification}{verification}
The \href{https://github.com/rwydaegh/gaussian-networks-lean}{accompanying Lean~4 development}
proves Theorems~\ref{thm:range} and~\ref{thm:gap} and the scalar
interference corollary (\texttt{Networks.Manuscript.main}).
Some intermediate arguments differ from those in the paper.
The \href{https://github.com/rwydaegh/gaussian-networks-lean/blob/2b524a2391e90187c060e441cf402e7739560eb5/networks-v2/PAPER.md}{theorem map}
explains the differences.\newpage

\section*{Contributions}
\pdfbookmark[1]{Contributions}{contributions}
Robin Wydaeghe directed the research, selected the questions and
helped develop the tools for coordinating the AI agents. He set the
editorial priorities for the paper. OpenAI Codex and Anthropic Claude
agents developed the constructions, derived the proofs and checked
the arguments. Codex agents wrote and edited the manuscript and
formalized the main results in Lean.

\end{document}